\documentclass[11pt,a4paper,notitlepage]{report}
\usepackage[T1]{fontenc}
\ifdefined\XeTeXversion\else\usepackage[utf8]{inputenc}\fi
\usepackage{lmodern}
\usepackage[expansion=false]{microtype}
\usepackage[margin=27mm]{geometry}
\usepackage{amsmath,amssymb,amsthm,mathtools,bm,mathrsfs}
\usepackage{graphicx,booktabs,array,longtable,tabularx,capt-of}
\usepackage[dvipsnames]{xcolor}
\usepackage{tikz,pgfplots}
\pgfplotsset{compat=1.18}
\usetikzlibrary{arrows.meta,calc,decorations.markings}
\definecolor{deep}{HTML}{163B57}
\definecolor{ocean}{HTML}{067781}
\definecolor{copper}{HTML}{A64B20}
\newcounter{diagram}
\newcommand{\diagramcaption}[2]{\par\smallskip\refstepcounter{diagram}\label{#1}\noindent{\small\textbf{Diagram \thediagram.} #2\par}}
\newcommand{\ch}{\operatorname{ch}}

\newcommand{\TT}{\mathbb T}

\newcommand{\ddp}{\mathrm d}
\usepackage{placeins}
\usepackage{needspace}

\usepackage{enumitem}
\usepackage{hyperref}
\hypersetup{colorlinks=true,linkcolor=MidnightBlue,citecolor=MidnightBlue,urlcolor=MidnightBlue,
 bookmarksdepth=2,
 pdftitle={Mirror Geometry and Limit Shapes: Periods, Crystals and Quivers},
 pdfauthor={Ali Zahabi}}
\usepackage[nameinlink,noabbrev]{cleveref}
\counterwithout{figure}{chapter}
\counterwithout{table}{chapter}
\newtheorem{theorem}{Theorem}[chapter]
\newtheorem{proposition}[theorem]{Proposition}

\newtheorem{corollary}[theorem]{Corollary}
\theoremstyle{definition}
\newtheorem{definition}[theorem]{Definition}
\newtheorem{assumption}[theorem]{Assumption}
\theoremstyle{remark}
\newtheorem{remark}[theorem]{Remark}
\crefname{assumption}{Assumption}{Assumptions}
\crefname{proposition}{Proposition}{Propositions}
\crefname{remark}{Remark}{Remarks}
\crefname{theorem}{Theorem}{Theorems}
\crefname{corollary}{Corollary}{Corollaries}
\crefname{definition}{Definition}{Definitions}
\Crefname{assumption}{Assumption}{Assumptions}
\newcommand{\R}{\mathbb R}
\newcommand{\C}{\mathbb C}
\newcommand{\Z}{\mathbb Z}
\newcommand{\Q}{\mathbb Q}
\newcommand{\PP}{\mathbb P}
\newcommand{\Fz}{F_0}
\newcommand{\calF}{\mathcal F}
\newcommand{\calA}{\mathcal A}
\newcommand{\calH}{\mathcal H}

\newcommand{\dd}{\,\mathrm d}
\newcommand{\CT}{\operatorname{CT}}

\newcommand{\Li}{\operatorname{Li}}

\newcommand{\MA}{\operatorname{MA}}

\DeclareMathOperator{\arcosh}{arcosh}

\setlist{nosep}
\title{\bfseries Mirror Geometry and Limit Shapes:\\[5pt]\Large Periods, Crystals and Quivers}
\author{Ali Zahabi\thanks{\href{mailto:zahabi.ali@gmail.com}{\texttt{zahabi.ali@gmail.com}}}}
\date{}
\renewcommand{\bibname}{References}
\makeatletter
\renewcommand{\chapter}{%
  \par
  \Needspace{5\baselineskip}%
  \addpenalty\@secpenalty
  \addvspace{3.5ex plus 1ex minus .2ex}%
  \@afterindentfalse\secdef\@chapter\@schapter
}
\renewcommand{\@makechapterhead}[1]{%
  {\parindent\z@\raggedright\normalfont\bfseries
   \ifnum\c@secnumdepth>\m@ne
     \noindent\@chapapp\space\thechapter\par\nobreak
     \vskip .4ex
   \fi
   \interlinepenalty\@M\noindent\Large #1\par\nobreak}%
  \vskip 2.3ex plus .2ex\relax
}
\renewcommand{\@makeschapterhead}[1]{%
  {\parindent\z@\raggedright\normalfont\Large\bfseries
   \interlinepenalty\@M\noindent #1\par\nobreak}%
  \vskip 2.3ex plus .2ex\relax
}
\renewcommand{\section}{\@startsection{section}{1}{\z@}%
  {-3.25ex plus -1ex minus -.2ex}{1.5ex plus .2ex}{\normalfont\large\bfseries}}
\renewcommand{\subsection}{\@startsection{subsection}{2}{\z@}%
  {-2.75ex plus -.8ex minus -.2ex}{1.1ex plus .2ex}{\normalfont\normalsize\bfseries}}
\makeatother

\begin{document}
\maketitle
\vspace{-\baselineskip}
\begin{abstract}
\looseness=-1
We study the limit shapes of melting crystals associated with
toric Calabi--Yau threefolds whose mirror curves have genus one.
On a real Harnack chamber the bounded component of the amoeba
complement supports a horizontal facet of the Ronkin graph.
We identify its height \(m\), the Mahler measure,
with the real mirror coordinate and its projected area \(A\)
with the dual period vanishing at the conifold. We carry out the
construction for diagonal local \(\mathbb P^1\times\mathbb P^1\)
and local \(\mathbb P^2\). Varying the interior coefficient at
fixed boundary coefficients separates the contribution of the facet from
that of the surrounding liquid. For the Ronkin volume \(V\)
relative to the nodal fibre, we obtain
\(2\,\mathrm dV=m\,\mathrm dA\). Consequently
\(\mathcal F=mA-2V\) is the unique prepotential vanishing at
the conifold with \(\mathrm d\mathcal F=A\,\mathrm dm\).

We give closed formulas for the spatial Ronkin function and
its volume in terms of Lauricella and Kamp\'e de F\'eriet
functions. We derive a modular dilogarithm series for \(A\)
and an inhomogeneous Picard--Fuchs equation for the Euler component
\(2\mathcal F-mA\). Along each real path from nodal conifold to a
tropical large-radius limit, the height, area and volume increase strictly, while
\(\mathrm d^2A/\mathrm dm^2\) decreases.

In local \(\mathbb P^1\times\mathbb P^1\), the conifold accounts for the logarithmic
specific-heat singularity on both Ising branches exchanged by
Kramers--Wannier duality. A degree-two isogeny gives the pure
four-dimensional \(SU(2)\) Seiberg--Witten coupling
\(\tau_{\rm SW}=\tfrac{i}{4\pi}\,\mathrm dA/\mathrm dm\).
For each surface, the Dirac pairing recovers the net arrow
multiplicities of the quiver, while \(m,A\) determine central
charges, masses of stable BPS states and conditions for phase
alignment. For the five-dimensional theories on a circle of
radius \(R\), the effective magnetic string tension inferred
from the wrapped charge is \(A/(8\pi^3R^2)\).
Mahler measure, mirror symmetry, Seiberg--Witten periods.

\end{abstract}

\clearpage
\pdfbookmark[0]{\contentsname}{contents}
\begingroup
  \fontsize{10}{10.85}\selectfont
  \let\savevspace\addvspace
  \renewcommand{\addvspace}[1]{\savevspace{.57em}}
  \makeatletter
  \let\l@part\l@chapter
  \makeatother
  \tableofcontents
\endgroup
\clearpage

\chapter{Introduction}\label{sec:intro}

In 1991 Candelas, de la Ossa, Green and Parkes used periods of the
mirror quintic to predict the numbers of rational curves on the
quintic threefold~\cite{COGP}. Three years later Seiberg and Witten
expressed the low-energy dynamics of four-dimensional
\(\mathcal N=2\) Yang--Mills theory
in terms of periods of an elliptic curve~\cite{SW}. Both calculations
rely on special geometry. In suitable coordinates, one period
\(t\) serves as a variable and a second
period \(t_D\) is the derivative of a prepotential with respect to \(t\).
Geometric engineering and local mirror symmetry brought these two
uses of periods together by realising gauge theories on noncompact
Calabi--Yau threefolds~\cite{KKV,CKYZ}. The mirror map identifies
a complexified K\"ahler coordinate on one side with a logarithmic
period on the other. How can this period and its conjugate be read
from the equilibrium surface of a statistical model?

The theory of random partitions supplied one answer. In 1977
Vershik and Kerov~\cite{VK77} and, independently, Logan and
Shepp~\cite{LS77} proved that a large Young diagram under Plancherel
measure approaches a deterministic profile upon rescaling.
Nekrasov's instanton sum~\cite{Nek02} gave partitions a direct role
in gauge theory. Nekrasov and Okounkov~\cite{NO} recovered the
Seiberg--Witten curve from the limiting profile. Varying the
extremal free energy with respect to the constraints on that
profile gave the dual periods. In topological string theory,
Okounkov, Reshetikhin and Vafa~\cite{ORV} realised the topological
vertex~\cite{AKMV} by melting a crystal. A plane partition describes
the removed atoms. In the thermodynamic limit its boundary
approaches a deterministic surface, the limit shape.

The bridge from this surface to a mirror curve is the dimer model.
Kenyon, Okounkov and Sheffield~\cite{KOS} identified the pressure
of a periodic bipartite dimer with the Ronkin function of its spectral
polynomial. Kenyon and Okounkov~\cite{KO} studied facet intercepts
and hole areas as coordinates on the space of Harnack curves.
Maeda and Nakatsu~\cite{MN} related a slice of the Ronkin graph to
the instanton profile of a five-dimensional gauge theory.
Ooguri and Yamazaki~\cite{OYcrystal,OY} associated melting crystals
to toric quivers and expressed the thermodynamic free energy
in terms of a regularised Ronkin integral on the mirror side.

In the closing remarks of \emph{Modular Mahler Measures I} (1999),
Rodriguez Villegas~\cite{RV} observed that his expansions of Mahler
measures resembled series in mirror symmetry.
For a real Laurent polynomial \(Q\), let \(m(k)\) be the
logarithmic Mahler measure of \(k-Q\). When
\(k>\max_{|z|=|w|=1}|Q(z,w)|\), differentiating the torus average
selects the constant Laurent coefficients,
\[
 k\,m'(k)=\sum_{n\geq0}\frac{[z^0w^0]Q^n}{k^n}.
\]
For several elliptic pencils, Stienstra~\cite[Eqs.~(8)--(10)]{StienstraVariations}
used residues to identify this logarithmic derivative with the
holomorphic period normalised to one at infinity. By inverting
the series relating the elliptic nome to the exponentiated Mahler
coordinate, he connected Eisenstein series with instanton
expansions~\cite[Eq.~(3)]{StienstraVariations}. He also constructed
dimer models for three of these pencils~\cite{Stienstra}.

Integration in \(\log k\) recovers the logarithmic period.
Mohri, Onjo and Yang~\cite[\S\,4.4]{MOY} identified Mahler measures
with real K\"ahler coordinates in local mirror symmetry. For the
square and triangle below, set \(v=k^{-d}\) with \(d=2,3\), respectively.
In \(t=d\,m\), italic \(d\) is this integer and upright \(\ddp\)
denotes differentiation. The mirror map satisfies \(-v\,\partial_v t=k\,m'(k)\),
and \(m-\log k\to0\) fixes the integration constant. Doran and
Kerr~\cite[Corollary~4.8]{DK} interpreted the Mahler measure as
the real part of a regulator period and subsequently studied the
integral structure of local quantum cohomology~\cite{DK2}.
For the D-brane description on del Pezzo surfaces see Mohri,
Ohtake and Yang~\cite{MOhY}. In two earlier papers with Bao and
He~\cite{BHZ1,BHZ2} we followed the Mahler measure from the critical
point of a toric quiver towards the tropical regime.

In a square dimer with transverse flux, Semenyakin~\cite[\S\,3.2]{Semenyakin}
identified the action around the bounded oval with the magnetic
period and derived a regularised Seiberg--Witten prepotential with
boundary corrections.

\smallskip
\noindent\textit{The reconstruction problem.}
Given a family of equilibrium surfaces, we seek to identify the
electric and magnetic periods \(t,t_D\) directly on the surface and to
construct a finite functional \(\calF\) satisfying \mbox{\(\partial_t\calF=t_D\)}.
Even when the dimer spectral curve coincides with the mirror curve,
the normalisations still require a separate calculation.
Multiplying the polynomial by a constant leaves the curve fixed
but shifts the height. Changing the fundamental cell can rescale
a projected area. A subtraction at infinity can change the finite
part of the free energy.

We solve this problem for two real families of genus-one mirror curves,
using the same crystal units for the cycles and the subtraction at
infinity. Following Okounkov~\cite{Ok}, we interpret
the emergence of the spectral curve from the limit shape as mirror
symmetry \mbox{\((\mathrm{LS}=\mathrm{MS})\)}. The crystal model, through its
dimer description, determines the mirror curve. Its thermodynamic limit
determines the mirror geometry. More explicitly, \emph{the normalised
Ronkin graph determines the periods and special geometry along each
real path.} We separate the facet and liquid contributions to the volume
variation. Dilation eliminates the liquid integral and fixes the
prepotential relative to the node.

\medskip
\noindent\textit{From the crystal to the periods.}
We study the total spaces of the canonical bundles of
\(F_0=\PP^1\times\PP^1\) and \(\PP^2\), taking equal K\"ahler parameters
for the two rulings of \(F_0\). The mirror curves are the zero
sets of the following Laurent polynomials in nonzero complex
coordinates \(z,w\). The real coefficient \(k\) starts at the
nodal value \(k_c\).
\begin{equation}\label{eq:curves}
 \begin{aligned}
 P_{F_0,k}&=k-z-z^{-1}-w-w^{-1}, & k&\geq k_c=4,\\
 P_{\PP^2,k}&=k-z-w-(zw)^{-1}, & k&\geq k_c=3.
 \end{aligned}
\end{equation}
A quiver is a directed graph. In our crystal, atoms are
represented by equivalence classes of paths from a fixed vertex. An atom
can be removed only after all its predecessors have been removed.
Projecting the exposed faces gives a dimer configuration on the
dual bipartite graph, whose edges join black and white vertices.
Each vertex belongs to exactly one selected edge, so the
configuration is a perfect matching. We construct
positive edge weights for which the determinant of the signed, weighted adjacency matrix (the Kasteleyn matrix) is \(P_k\).
We couple fields \(x,y\) to the two winding numbers. In the
thermodynamic limit the pressure per cell is
\begin{equation}\label{eq:earlymahler}
 N_k(x,y)=\int_{\TT^2}\log|P_k(e^xz,e^yw)|\,\ddp\mu,
 \qquad m=N_k(0,0),
\end{equation}
where \(z=e^{i\theta}\), \(w=e^{i\phi}\) on the unit torus
\(\TT^2\) and \(\ddp\mu=\ddp\theta\,\ddp\phi/(2\pi)^2\) is its
uniform probability measure. At zero field, \eqref{eq:earlymahler}
is the logarithmic Mahler measure \(m\). The Legendre transform
\(\sigma=N_k^*\) is the surface tension, the free energy at fixed
mean height gradient \(\mathbf{s}\). The Wulff profile is a translated, reflected
and rescaled Ronkin graph. It minimises the integrated surface
tension for its prescribed boundary values and volume.

For \(k>k_c\) the graph has a flat facet of height \(m\) above
the bounded hole \(\calH_k\) in the logarithmic image of the curve. Let \(A\)
denote its projected area. Jensen's formula reduces the average over \(w\) to
the branch \(|w|>1\) above the positively oriented unit \(z\)-circle, giving the
exterior cycle \(\gamma_e\). Green's formula expresses the area
as an integral over the positive real oval \(\gamma_o\), oriented
counterclockwise in logarithmic coordinates. With
\(\lambda=\log w\,\ddp\log z\) we find
\begin{equation}\label{eq:introperiod}
 m=\frac{1}{2\pi i}\oint_{\gamma_e}\lambda,\qquad
 A=-\oint_{\gamma_o}\lambda,\qquad \gamma_e\cdot\gamma_o=1 .
\end{equation}
The dot denotes oriented intersection. The cycle labels A and B
refer to \(\gamma_e\) and \(\gamma_o\), respectively. Thus \(m\)
is the logarithmic A-period and the area \(A\) is the vanishing
B-period. In conjugate units \(t=d\,m\) and \(t_D=A/d\).

\medskip
\noindent\textit{Main results.}
To compare surfaces at fixed boundary coefficients we use the relative
volume \(V=\int_{\R^2}(N_k-N_{k_c})\,\ddp x\,\ddp y\).
The entire facet has one slope, so changing variables from fields to
slopes concentrates its area in a point mass. Separating this mass
from the liquid contribution and controlling the boundary term under
dilation give the conifold-normalised prepotential
\begin{equation}\label{eq:intro-main}
 2\,\ddp V=m\,\ddp A,\qquad
 \calF=mA-2V,\qquad \ddp\calF=A\,\ddp m=t_D\,\ddp t .
\end{equation}
We express both periods in hypergeometric functions. At the conifold
\(k=k_c\) the oval contracts to a point. Its area vanishes, whereas
the height tends to a positive value. For \(F_0\) and \(\PP^2\)
the respective limiting heights \(m_c=m(k_c)\) are \(4G/\pi\)
and \(9\sqrt3 L(\chi_{-3},2)/(4\pi)\). Here \(G\) is Catalan's
constant and \(L(\chi_{-3},2)=\sum_{n\ge1}\chi_{-3}(n)/n^2\)
uses the quadratic
character modulo three. In both families
\(m-m_c\sim A\log(1/A)/(4\pi^2)\).

We give exact closed formulas for the Ronkin function at an
arbitrary point of the magnetic plane and for its regularised
volume. The two calculations use different features of
\eqref{eq:earlymahler}. At fixed fields the first angular average
selects arcs of algebraic roots. On each arc we evaluate a
logarithmic primitive at its endpoints using parameter derivatives
of Lauricella functions, the multivariable generalisations of
Gauss's hypergeometric function (Section~\ref{sec:lauricella}).
For the integral over the whole plane, \eqref{eq:intro-main}
reduces the problem to integrating one period against the other.
A single Kamp\'e de F\'eriet function of two variables generates
the answer by differentiation in its parameters. Subtracting its
value at the conifold before differentiation fixes the integration
constant (Section~\ref{sec:genkernel}).

The volume identity \eqref{eq:intro-main} has a geometric interpretation.
Along the real path the height and area increase strictly, so we
may use either as a coordinate. With both primitives set to zero
at the node, we obtain
\[
 \calF(m)=\int_{m_c}^{m} A(u)\,\dd u,\qquad
 2V(A)=\int_0^A m(a)\,\dd a .
\]
These are the two regions into which the period curve divides the
rectangle of area \(mA\). In particular \(2V\) is the Legendre
transform of \(\calF\) in the height variable. As the facet first
opens, \(2V\sim m_c A\). This linear term cancels in \(mA-2V\),
leaving \(\calF\sim A^2\log(1/A)/(8\pi^2)\).

To compare the conifold and large-radius limits, we keep track of
the constant removed by the nodal subtraction. Let \(V_{\rm abs}\) denote the volume between the Ronkin
graph and its asymptotic frozen planes, and put
\(V_c=V_{\rm abs}(k_c)\), so \(V=V_{\rm abs}-V_c\).
For \(F_0\) and \(\PP^2\), respectively, the nodal values are
\(7\zeta(3)/2\) and \(9\zeta(3)/4\), where \(\zeta\) denotes the
Riemann zeta function. Write \(\Delta\) for the convex hull of the
exponents of the mirror polynomial and
\(\Delta^\circ=\{X:\mathbf{s}\cdot X\leq1\text{ for all }\mathbf{s}\in\Delta\}\)
for its polar. Their Euclidean areas are \(D\) and \(\alpha\),
respectively. Write \(U=-\int_\Delta\sigma(\mathbf{s})\,\ddp^2\mathbf{s}\)
for the integral of the negative surface tension over the slope
polygon. In the tropical limit \(L=\log k\to\infty\), we obtain
\begin{equation}\label{eq:intro-hierarchy}
 m\sim L,\quad A\sim\alpha L^2,\quad U\sim DL/3,\qquad
 V_{\rm abs}\sim\calF\sim\alpha L^3/3.
\end{equation}
\smallskip
\noindent\textit{Flow from the conifold to the tropical limit.}
We follow the family by increasing \(k\) at fixed boundary
coefficients. The flat facet, called the gas facet in the dimer model, expands while the surrounding liquid changes
shape at constant area \(\pi^2D\). How rapidly does the facet grow
as it rises? Write \(M=\partial_Lm\) and \(B=\partial_LA\).
The ratio \(B/M=\ddp A/\ddp m\) increases from zero to infinity.
Its derivative \(\mathcal Y=\ddp^2A/\ddp m^2\), the real Yukawa coupling
in height units, decreases strictly from infinity to \(2\alpha\).
In particular the quadratic law in \eqref{eq:intro-hierarchy}
has a controlled error throughout the chamber. The deficit
\(\alpha m^2-A\) is strictly increasing and concave in \(m\)
and tends to \(\pi^2D/3\), one third of the liquid area.

The volumes \(V,V_{\rm abs}\), the prepotential \(\calF\) and the
slope integral \(U\) increase, with \(M\) decreasing to one and
\(B\) increasing without bound. The Euler component \(2\calF-mA\)
and the excess volume \(V_{\rm abs}-\alpha m^3/3\) decrease.
The latter tends to \(D\zeta(3)/2\), the contribution of the
tropical corners. Section~\ref{sec:flows} derives these signs
and follows both ovals on a common compactified interval.

\Needspace{10\baselineskip}
\smallskip
\noindent\textit{Modularity, arithmetic and special functions.}
The derivatives \(M,B\) solve the same Gauss hypergeometric
equation. Integrating the solution regular at large radius gives
a \({}_4F_3\) formula for \(m\), and integrating the one regular
at the conifold gives a Meijer \(G\) formula for \(A\).
At the node the constants \(m_c\) are Dirichlet \(L\)-values
up to elementary factors. At two smooth fibres the formulas of Rogers and
Zudilin~\cite[Theorems~2 and~5]{RZ} give
\(m_{F_0}(8)=4L'(E_{24},0)\) and
\(m_{\PP^2}(\sqrt[3]{32})=\tfrac83L'(E_{20},0)\).
Here \(L'(E_N,0)\) is the derivative at zero of the Hasse--Weil
\(L\)-function of the corresponding elliptic curve of conductor
\(N\). These evaluations fix the electric period in the same
normalisation as the facet height.
In Section~\ref{sec:arithmetic} we integrate the modular series
for the height to obtain a dilogarithmic series for the oval area.
Interchanging the two Gauss solutions singles out a smooth fibre
with complex multiplication in each family. The corresponding
period ratios are \(2i\) and \(i\sqrt3\), respectively.

\smallskip
\noindent\textit{Ising phases.}
For the square Ising model at zero field, each phase traces the
real moduli interval of local \(F_0\). Dual temperatures give the
same height and area. The two branches meet at the conifold,
where the logarithmic divergence of \(M=k\,m'(k)\) produces the
specific-heat singularity and the area vanishes quadratically
in the temperature deviation.

\smallskip
\noindent\textit{Gauge theory.}
For \(k>4\), a degree-two isogeny relates the diagonal \(F_0\) mirror curve
to the Seiberg--Witten curve of pure four-dimensional \(\mathcal N=2\)
\(SU(2)\) gauge theory. In units \(\Lambda=1\) the Coulomb modulus is
\(u_{\rm SW}=k^2/8-1\). The electric and magnetic periods then satisfy
\(\partial_{u_{\rm SW}}a=2m'(k)\) and
\(\partial_{u_{\rm SW}}a_D=iA'(k)/(2\pi)\). The slope of the period
curve fixes \(\tau_{\rm SW}=\tfrac{i}{4\pi}\,\ddp A/\ddp m\).
At the monopole point \(u_{\rm SW}=1\) the facet collapses and
\(a_D\) vanishes.

For a compact brane of rank \(r\) and electric degree \(b\)
on either surface, the central charge in the conifold frame is
\(Z_\gamma=rA/(4\pi^2)-\ch_2+i\,b\,d\,m/(2\pi)\), where
\(\ch_2\) is the integrated second Chern character.
This fixes the masses of stable states and gives conditions for phase
alignment. For the structure sheaf \(Z_{\mathcal O_S}=A/(4\pi^2)\).
On a circle of radius \(R\) this wrapped charge gives the effective
five-dimensional string tension \(A/(8\pi^3R^2)\), with a sharp
bound on the tropical approximation error.

\smallskip
\noindent\textit{Organisation.} Table~\ref{tab:dictionary} summarises the correspondence.
Chapter~\ref{chap:foundations} introduces the mirror cycles and the crystal.
Chapter~\ref{chap:ronkin} derives the period and volume identities and compares the
square with pure four-dimensional \(SU(2)\) theory (Section~\ref{sec:ellipticcurves}).
Chapter~\ref{chap:physics} treats the Ising phases, compact charges and circle
compactification (Section~\ref{sec:quivers}). Chapter~\ref{chap:outlook} outlines future work.
Appendices~A--C give estimates and integrals, and Appendix~\ref{sec:notation} collects the notation.

\begin{table}[!htb]
\centering\small
\renewcommand{\arraystretch}{1.14}
\setlength{\tabcolsep}{4pt}
\begin{tabularx}{\linewidth}{@{}>{\raggedright\arraybackslash}p{.235\linewidth}>{\raggedright\arraybackslash}p{.307\linewidth}>{\raggedright\arraybackslash}X@{}}
\toprule
Observable & Limit shape & Mirror geometry\\
\midrule
\(N_k,\ \sigma_k=N_k^*\) & Height and surface tension &
Liquid coordinates \(\mathbf{s}=\nabla N_k\), \(\mathbf x=\nabla\sigma_k\)\\
\(m=N_k|_{\calH}\) & Facet height &
Jensen period \(m\), mirror map \(t=d\,m\)\\
\(A=|\calH|\) & Facet area, atom of \(\MA_\sigma\) &
Dual period \(t_D=A/d\), vanishing action \(A\)\\
\(M=\partial_Lm,\ B=\partial_LA\) & Height and area derivatives &
\(k\omega_k\) has periods \(2\pi i M,\,-B\)\\
\(B/M\) & Response of area to height & \(2\pi\Im\tau_E\)\\
\(\mathcal Y=\partial_m^2 A\) & Change of \(B/M\) with height & Yukawa coupling \(C_{ttt}=\mathcal Y/d^3\)\\
\(V-\pi^2(U-U_c)\) & Volume with liquid correction &
Prepotential, \(\ddp\calF=A\,\ddp m\)\\
\(mA-4V\) & Facet prism minus \(4V\) &
Euler component \(2\calF-t\,t_D\)\\
\bottomrule
\end{tabularx}
\caption{From the real limit shape to special geometry.
Here \(\calH=\calH_k\), \(U_c=U(k_c)\) and \(\tau_E\) is the elliptic
period ratio. The Alexandrov measure \(\MA_\sigma\) assigns to a set
of slopes the area of their supporting fields. Its atom at zero
has mass \(A\). Section~\ref{sec:physics} fixes the compact charge units.}
\label{tab:dictionary}
\end{table}
\FloatBarrier

\clearpage
\begingroup
\setlength{\abovedisplayskip}{7pt plus 2pt minus 2pt}
\setlength{\belowdisplayskip}{7pt plus 2pt minus 2pt}
\chapter{Mirror symmetry, toric quivers and crystal melting}\label{chap:foundations}

For \(S=F_0,\PP^2\) let \(X=\operatorname{Tot}(K_S)\).
Its mirror and the corresponding dimer share the curve
\(\Sigma_k=\{P_k=0\}\subset(\C^*)^2\) of \eqref{eq:curves}.
\section{Local mirror geometry and periods}\label{sec:background}
Each Newton polygon in Fig.~\ref{fig:bg-polygons} has one
interior lattice point. Hence the smooth compactified curve has
genus one~\cite{Khovanskii}. The interior point represents the
compact divisor in the toric resolution~\cite{HV,CKYZ}.

\begin{figure}[!htb]
\centering
\begin{minipage}{.44\linewidth}\centering
\begin{tikzpicture}[scale=.88]
 \draw[->,gray] (-1.65,0)--(1.70,0) node[right] {$u$};
 \draw[->,gray] (0,-1.48)--(0,1.56) node[above] {$v$};
 \filldraw[fill=orange!16,draw=orange!80!black,thick]
    (1,0)--(0,1)--(-1,0)--(0,-1)--cycle;
 \foreach \x/\y in {1/0,0/1,-1/0,0/-1}{
   \fill[orange!70!black] (\x,\y) circle (2pt);}
 \fill[blue!70!black] (0,0) circle (2.5pt);
\end{tikzpicture}\par\smallskip
{\footnotesize (a) $\Delta_{F_0}$ for local $\PP^1\times\PP^1$.}
\end{minipage}\hfill
\begin{minipage}{.44\linewidth}\centering
\begin{tikzpicture}[scale=.88]
 \draw[->,gray] (-1.65,0)--(1.70,0) node[right] {$u$};
 \draw[->,gray] (0,-1.48)--(0,1.56) node[above] {$v$};
 \filldraw[fill=orange!16,draw=orange!80!black,thick]
    (1,0)--(0,1)--(-1,-1)--cycle;
 \foreach \x/\y in {1/0,0/1,-1/-1}{
   \fill[orange!70!black] (\x,\y) circle (2pt);}
 \fill[blue!70!black] (0,0) circle (2.5pt);
\end{tikzpicture}\par\smallskip
{\footnotesize (b) $\Delta_{\PP^2}$ for local $\PP^2$.}
\end{minipage}
\caption{Newton polygons of \eqref{eq:curves} in the exponent lattice.
Blue marks the interior point. Boundary points fix the asymptotic slopes.}
\label{fig:bg-polygons}
\end{figure}

\subsection{The mirror coordinate and the logarithmic differential}
The real flat coordinate measures the area of a ruling of \(F_0\)
or a line in \(\PP^2\) in dimensionless units. Its large-radius
normalisation follows from the toric charge relations~\cite{KKV,CKYZ}.
For an exponent \(v_i\) write \(\widetilde v_i=(1,v_i)\), listing the
origin first. For the square, order the remaining points as
\((1,0),(-1,0),(0,1),(0,-1)\). For the triangle use \((1,0),(0,1),(-1,-1)\). The integer kernels of the two configurations
of columns \(\widetilde v_i\) have generators
\[
\begin{array}{c|c|c}
 S&\ell&\prod_i a_i^{\ell_i}\\ \hline
 F_0&(-2,1,1,0,0),\ (-2,0,0,1,1)& k^{-2},\ k^{-2}\\
 \PP^2&(-3,1,1,1)&-k^{-3}
\end{array}
\]
For coefficients \(a_i\) of \(P_k\), the relation
\(\sum_i\ell_i\widetilde v_i=0\) makes the indicated product
invariant under rescaling \(P_k,z,w\). The negative logarithm of its modulus
is \(d\log k\), with \(d=2,3\), respectively. For the triangle we fix the
phase of the flat coordinate in Section~\ref{sec:physics}.
The mirror is a conic fibration over \((\C^*)^2\) degenerating over
\(\Sigma_k\). Here \(u,v\) are fibre coordinates, distinct from the
moduli in Section~\ref{sec:master}. On \(u\ne0\) the equation and residue form are~\cite{HV,CKYZ}
\begin{equation}\label{eq:mirrorCY}
 \check X_k=\{uv=P_k(z,w)\},\qquad
 \Omega=\frac{\dd u}{u}\wedge\frac{\dd z}{z}\wedge\frac{\dd w}{w}.
\end{equation}
For an oriented compact real two-chain \(D_2\) meeting \(\Sigma_k\)
only at its boundary, let \(\Gamma(D_2)\) be the closure of the
circle fibration
\begin{equation}\label{eq:lift-circle}
 u=|P_k(z,w)|^{1/2}e^{i\theta},\qquad
 v=P_k(z,w)/u,\qquad 0\leq\theta<2\pi .
\end{equation}
The circle collapses over \(\Sigma_k\). When the entire boundary
lies there, \(\Gamma(D_2)\) is a cycle. Otherwise we retain the
lift of the remaining boundary as a reference. Orienting the
circle first and taking a single-valued \(\log w\) on \(D_2\),
fibre integration in \eqref{eq:mirrorCY} and Stokes' theorem give
\begin{equation}\label{eq:lift-period}
 \int_{\Gamma(D_2)}\Omega
   =2\pi i\int_{D_2}\frac{\dd z}{z}\wedge\frac{\dd w}{w}
   =-2\pi i\int_{\partial D_2}\log w\,\frac{\dd z}{z}.
\end{equation}
The disk bounded by the positive oval has such a logarithm.
For the exterior cycle, which winds once in \(z\), we give a
relative chain in Section~\ref{sec:logs}.

\subsection{Cycles and special coordinates}\label{sec:torus}
The period torus in Diagram~\ref{diag:cycles} is the compactification
\(\overline\Sigma_k\) of the mirror curve. The two angles averaged
in \eqref{eq:earlymahler} parametrise a torus in the ambient space.
For cycles \(\gamma_e,\gamma_o\) with \(\gamma_e\cdot\gamma_o=1\), write
\(\Pi_A(\omega)\) and \(\Pi_B(\omega)\) for the integrals of a nonzero
holomorphic one-form \(\omega\) over these cycles.
The area \(A\) belongs to the B-cycle. The period ratio
\(\tau_E=\Pi_B(\omega)/\Pi_A(\omega)\) identifies \(\overline\Sigma_k\) with
\(\C/(\Z+\tau_E\Z)\).

\begin{center}
\begin{minipage}{.99\linewidth}\centering
\begin{tikzpicture}[x=1cm,y=1cm,>=Stealth,font=\small]
\begin{scope}[shift={(3.1,0)}]
 \path[fill=blue!6!white,draw=deep,line width=.7pt,even odd rule]
 (0,0) ellipse (2.7 and 1.37) (0,.13) ellipse (1.36 and .40);
 \draw[deep!40,line width=.45pt] (-2.66,.23) .. controls (-2.0,-1.38) and (2,-1.38) .. (2.66,.23);
 \draw[deep!50] (-1.63,.38) .. controls (-1.0,-.55) and (1,-.55) .. (1.63,.38);
 \draw[ocean,very thick,densely dashed] (-2.06,0) arc(180:0:2.06 and .93);
 \draw[ocean,very thick,decoration={markings,mark=at position .32 with {\arrow{Stealth}}},postaction=decorate] (-2.06,0) arc(180:360:2.06 and .93);
 \draw[copper,very thick,densely dashed] (0,-.27) .. controls (-.48,-.49) and (-.48,-1.17) .. (0,-1.37);
 \draw[copper,very thick,decoration={markings,mark=at position .73 with {\arrow{Stealth}}},postaction=decorate] (0,-1.37) .. controls (.48,-1.17) and (.48,-.49) .. (0,-.27);
 \fill[deep] (.355,-.916) circle(1.65pt);

 \node[ocean] at (-1.3,-1.57) {\(\gamma_e\) (A)};
 \node[copper] at (1.15,-1.57) {\(\gamma_o\) (B)};
\end{scope}
\draw[->,deep!75] (6.13,0)--(7.28,0) node[midway,above]{cut};
\begin{scope}[shift={(8.26,-1.13)}]
 \fill[blue!4] (0,0) rectangle (3.63,2.26);
 \foreach \y in {0,2.26}{\draw[ocean,very thick,decoration={markings,mark=at position .5 with {\arrow{Stealth}}},postaction=decorate] (0,\y)--(3.63,\y);}
 \foreach \x in {0,3.63}{\draw[copper,very thick,decoration={markings,mark=at position .5 with {\arrow{Stealth}}},postaction=decorate] (\x,0)--(\x,2.26);}
 \foreach \x in {0,3.63}\foreach \y in {0,2.26}{\fill[deep] (\x,\y) circle(1.65pt);}
 \node[below left] at (0,0) {\(0\)};
 \node[below right] at (3.63,0) {\(1\)};
 \node[above left] at (0,2.26) {\(\tau_E\)};
 \node[above right] at (3.63,2.26) {\(1+\tau_E\)};
 \node[ocean,below] at (1.82,0) {\(\gamma_e\)};
 \node[copper,right] at (3.63,1.13) {\(\gamma_o\)};
 \node[deep] at (1.815,1.13) {\(\gamma_e\cdot\gamma_o=1\)};
\end{scope}
\end{tikzpicture}
\diagramcaption{diag:cycles}{The compact mirror torus and its period
rectangle on the real path. Opposite sides are identified by translation.
The four marked corners represent the same intersection. The punctures
and the cuts of the logarithm have been suppressed.}
\end{minipage}
\end{center}

For the threefold we integrate \(\lambda=\log w\,\ddp\log z\)
as in \eqref{eq:lift-period}. Varying \(k\) recovers the
holomorphic periods (Section~\ref{sec:logs}). In the units
\(t=d\,m,\ t_D=A/d\), the prepotential
\(F_{\rm flat}(t)=\calF(t/d)\) and the Yukawa coupling
\(C_{ttt}\) satisfy
\begin{equation}\label{eq:flat-derivatives}
 t_D=\partial_t F_{\rm flat},\qquad
 \partial_t t_D=\frac{\partial_k t_D}{\partial_k t},\qquad
 C_{ttt}=\partial_t^2t_D .
\end{equation}

Write \(t=X^1/X^0\) in homogeneous coordinates, with \(X^0\ne0\) and \(\partial_j=\partial/\partial X^j\). The degree-two function
\(\mathfrak F(X)=(X^0)^2F_{\rm flat}(X^1/X^0)\) gives, at \(X^0=1\),
\begin{equation}\label{eq:eulerhom}
 (\partial_1\mathfrak F,\partial_0\mathfrak F)
       =(t_D,\,2F_{\rm flat}-t\,t_D).
\end{equation}
Section~\ref{sec:extended} derives the differential equation for the
Euler component \(2F_{\rm flat}-t\,t_D\). We next construct the dimers
whose limit shapes realise the two special coordinates \(t,t_D\).

\section{Dimers, quivers and the thermodynamic limit}\label{chap:dimers}

\subsection{Periodic dimers and the characteristic polynomial}\label{sec:dimer-polynomial}
Fix a fundamental cell and a reference perfect matching. Here \(K(z,w)\)
is the Kasteleyn matrix, while \(K\) in Section~\ref{chap:ising} is the Ising
coupling. Rows index white vertices and columns black ones. An edge
\(e\) of weight \(\omega_e>0\) and displacement \((n_1(e),n_2(e))\in\Z^2\)
contributes \(\pm\omega_e z^{n_1(e)}w^{n_2(e)}\). Around a face of length
\(2r\) the signs multiply to \((-1)^{r+1}\)~\cite{Kasteleyn61,TF61,KOS}.
Write \(P=\det K\).

The fields \(\mathbf x=(x,y)\) replace \((z,w)\) by
\((e^xz,e^yw)\). On a periodic \(n\times n\) array of cells
let \(\mathcal M_{n,n}\) denote the perfect matchings. The
partition function uses the unsigned weights,
\begin{equation}\label{eq:periodicZ}
 Z^{\rm per}_{n,n}(x,y)
   =\sum_{\mathfrak m\in\mathcal M_{n,n}}\;
       \prod_{e\in\mathfrak m}
          \bigl[\omega_e\,\exp\!\bigl(xn_1(e)+yn_2(e)\bigr)\bigr].
\end{equation}
Let \(D_{ab}\) be the Kasteleyn determinant with twists
\((-1)^a,(-1)^b\), \(a,b\in\{0,1\}\). In the convention of
\cite[\S3.1.2]{KOS},
\(Z^{\rm per}_{n,n}=\tfrac12(-D_{00}+D_{10}+D_{01}+D_{11})\).
Fourier decomposition samples \(P\) on grids that can meet the curve.
\begin{proposition}[Bulk pressure and slope {\cite[Thms.~3.3 and~3.6]{KOS}}]\label[proposition]{prop:pressure}
For a periodic bipartite dimer with positive weights, the pressure
per cell in the gauge of the reference matching is the Ronkin
function \eqref{eq:earlymahler}. The pressure and the surface
tension at slope \(\mathbf{s}\in\Delta\) obey
\begin{equation}\label{eq:pressure}
 N_k(\mathbf x)=\lim_{n\to\infty}n^{-2}\log Z^{\rm per}_{n,n}(x,y),
 \qquad \sigma_k(\mathbf{s})=\sup_{\mathbf x\in\R^2}
          \{\mathbf x\cdot \mathbf{s}-N_k(\mathbf x)\}.
\end{equation}
At a differentiability point of \(N_k\), the mean slope is
\(\mathbf{s}=\nabla N_k(\mathbf x)\).
\end{proposition}
The \emph{amoeba} of the spectral curve is~\cite{GKZ}
\begin{equation}\label{eq:amoeba}
 \calA_k=\{(\log|z|,\log|w|):(z,w)\in(\C^*)^2,\ P_k(z,w)=0\}.
\end{equation}
On each complementary component \(N_k\) is affine, with integral
gradient called its order~\cite{FPT,Ronkin}. For our two
pencils with \(k>k_c\), the three dimer phases appear on the Ronkin
graph~\cite[\S4]{KOS}. The \emph{liquid} is the curved region over
\(\operatorname{int}\calA_k\). Its slope varies and the variance of
microscopic height differences grows logarithmically with distance.
The \emph{gas} is the horizontal facet over the bounded hole.
Its slope is zero and height differences have bounded variance.
The \emph{solid} (frozen) regions are the outer facets over the unbounded
components. Their slopes are vertices of \(\Delta\) and their matchings are forced.

\subsection{The square and honeycomb cells}
The square and honeycomb cells in Fig.~\ref{fig:bg-models} have two and
three vertices of each colour, respectively. Here \(a\) is an edge weight,
whereas in Section~\ref{sec:ellipticcurves} it is the electric period.
With weights \(a,b,c,d_0>0\) take
\begin{equation}\label{eq:Kpair}
 K_{F_0}=\begin{pmatrix}a-bz&c-d_0 w\\-c+d_0/w&a-b/z\end{pmatrix},
 \qquad K_{\PP^2}=\begin{pmatrix}
 a&b&c/(zw)\\ cz&a&b\\ b&cw&a
 \end{pmatrix}.
\end{equation}
The square and hexagon signs obey the face rule. Expanding
\eqref{eq:Kpair} gives
\begin{align*}
 \det K_{F_0}&=a^2+b^2+c^2+d_0^2-ab(z+z^{-1})-cd_0(w+w^{-1}),\\
 \det K_{\PP^2}&=a^3+b^3+c^3-abc(z+w+(zw)^{-1}).
\end{align*}
For \(\ell\ge0\), set \(a=e^\ell,\ b=e^{-\ell},\ c=d_0=1\).
The determinants give \eqref{eq:curves} with
\begin{equation}\label{eq:onepath}
 k_{F_0}=2+2\cosh(2\ell),\qquad k_{\PP^2}=1+2\cosh(3\ell).
\end{equation}
Positive weights give Harnack curves~\cite{KOS}.
An affine singularity requires \(z^2=w^2=1\) or \(z=w=(zw)^{-1}\),
respectively, hence \(\ell=0\) on our paths. Simple edge roots
exclude singularities at infinity.
\begin{figure}[htbp]
 \centering\includegraphics[width=.88\linewidth]{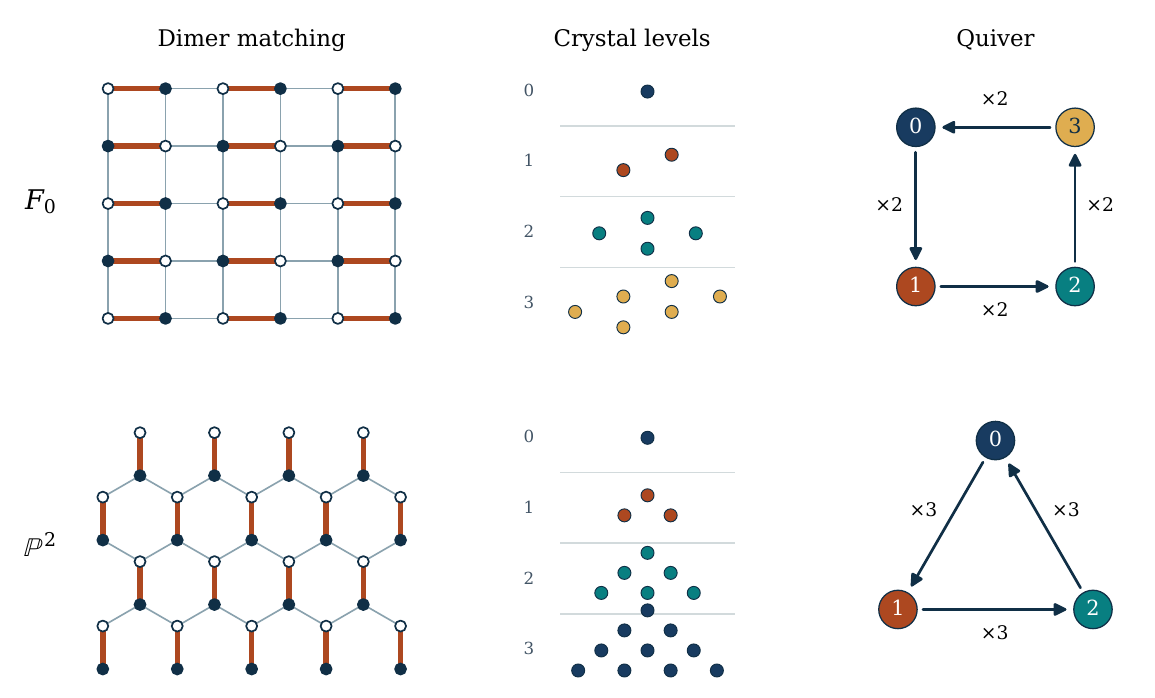}
 \caption{Periodic matchings (thick edges), the first four
 levels of the crystal based at node \(0\), and the dual
 quivers. Colours label nodes and numbers give arrow
 multiplicities.}\label{fig:bg-models}
\end{figure}

\FloatBarrier
\subsection{From the quiver crystal to the limit shape}\label{sec:passage}\label{sec:wulff}
The dual quiver has one node per face and one arrow across each
edge~\cite{Franco,Kennaway,Yamazaki}. Here \(W\) is the quiver potential. Its terms are cycles around
black and white vertices with opposite signs. On the mirror curve
\(W\) denotes a coordinate. The relations
\(\partial_a W=0\) identify the two paths left by deleting each arrow
\(a\). An atom is a path class from a fixed lift of node zero on the
universal cover. The removed atoms form a finite set closed under
predecessors~\cite{OYcrystal}.

The exposed matching differs from a reference matching by a divergence-free
flow. It fixes the integer height up to a constant, with each face flip
changing the height by one. At mesh size \(\epsilon\), a volume multiplier
of order \(\epsilon\) balances the surface cost of order \(\epsilon^{-2}\)
against an atom count of order \(\epsilon^{-3}\).
Let \(\mathcal D\subset\R^2\) be a bounded Lipschitz domain. For Lipschitz
heights with \(\nabla h\in\Delta\) almost everywhere, the functional
at volume multiplier \(2\rho\) is~\cite{KOS,KOshapes}
\begin{equation}\label{eq:variational}
 I_\rho[h]=\int_{\mathcal D}
 \{\sigma(\nabla h)-2\rho h\}\,\ddp^2x,\qquad \rho>0 .
\end{equation}
Set \(h_W(x)=h_0-\rho^{-1}N_k(-\rho x)\), with vertical offset \(h_0\).
Since \(\nabla h_W=\nabla N_k(-\rho x)\) almost everywhere,
\eqref{eq:pressure} gives \(-\rho x\in\partial\sigma(\nabla h_W)\)
even on the facet. Here \(p\in\partial\sigma(\mathbf{s})\) means
\(\sigma(t)\ge\sigma(\mathbf{s})+p\cdot(t-\mathbf{s})\) for every \(t\).
For admissible perturbations \(\varphi\) of zero trace,
integration by parts gives
\[
 I_\rho[h_W+\varphi]-I_\rho[h_W]\ge
 \int_{\mathcal D}(-\rho x\cdot\nabla\varphi-2\rho\varphi)\,\ddp^2x=0.
\]
Thus \(h_W\) minimises the functional for its own trace and the
surface cost at fixed volume. In fields \(-\rho x\) its normalised
height is \(\rho(h_0-h_W)\). If \(\mathcal D\) contains the full gas facet
\(G\), then \(m=\rho(h_0-h_W|_G)\) and \(A=\rho^2|G|\).
Microscopic convergence to this minimiser requires compatible boundary
data and a separate limit shape theorem.
\clearpage
\endgroup
\chapter{From the Ronkin function to periods and special geometry}\label{chap:ronkin}

\section{Harnack curves, amoebas and facets}\label{sec:general}
\subsection{The real chamber and the central facet}
The field \((x,y)\) varies on a fixed fibre, whereas \(k\)
deforms the fibre. For a smooth Harnack curve the logarithmic
map in \eqref{eq:amoeba} has at most two preimages over each
point. Over the liquid they form a conjugate pair and the real
locus maps to the amoeba boundary~\cite{KO,MRarea}.
\begin{assumption}[One interior modulus in a Harnack chamber]\label[assumption]{ass:general}
Let \(P_k\) be a real Laurent polynomial with two-dimensional Newton polygon
\(\Delta\), whose unique interior lattice point has been translated to \(0\).
The coefficients on \(\partial\Delta\) are fixed, while the interior
coefficient varies smoothly on \(k>k_c\) and continuously down to
\(k_c\). For \(k>k_c\) each compactified fibre is a smooth genus-one Harnack curve. The amoeba complement has one bounded component
\(\calH_k\) of order \(0\), which contracts to an ordinary real node
at \(k_c\). We fix the affine normalisation throughout the family.
\end{assumption}

For the weights in \eqref{eq:onepath}, put \(Q=k-P_k\).
We centre the fields at the minimum of \(Q(e^x,e^y)\),
the origin in both families. In vector formulas \(x=(x_1,x_2)\)
stands for the pair \((x,y)\).

\begin{definition}[Centred facet data]\label[definition]{def:ronkin}
For \(N_k\) and \(\sigma_k\) in \eqref{eq:earlymahler} and
\eqref{eq:pressure}, write
\[
 m_k=N_k|_{\calH_k}=-\sigma_k(0),\qquad
 A_k=|\calH_k|.
\]
The order is zero, so this restriction is constant and is the
global minimum of \(N_k\). In a centred gauge with
\(0\in\overline{\calH_k}\), it equals the logarithmic Mahler
measure \(N_k(0)\)~\cite{Mahler62}. At the node we take one-sided
limits, so the limiting closed facet is \(\{0\}\) for both pencils.
\end{definition}

\begin{remark}[Monomial covers, cf.~{\cite[Thm.~2.1]{BHZ1}}]\label[remark]{rem:gauge}
In this remark \(C,H\) denote a scalar and a matrix.
Section~\ref{sec:master} uses them for the nodal rate and the area response.
Multiplying \(P\) by \(Cz^pw^q\) adds
\(\log|C|+px+qy\) to \(N\). A nonsingular integer matrix
\(H\) acts on fields by \(x\mapsto Hx\) and on angles by a
surjective torus homomorphism of degree \(|\det H|\).
The pushforward of Haar probability is Haar probability.
Thus the pullback has Ronkin function \(N(Hx)\) and its
logarithmic areas scale by \(1/|\det H|\).
\end{remark}

\begin{figure}[htbp]\centering
\includegraphics[width=.98\linewidth]{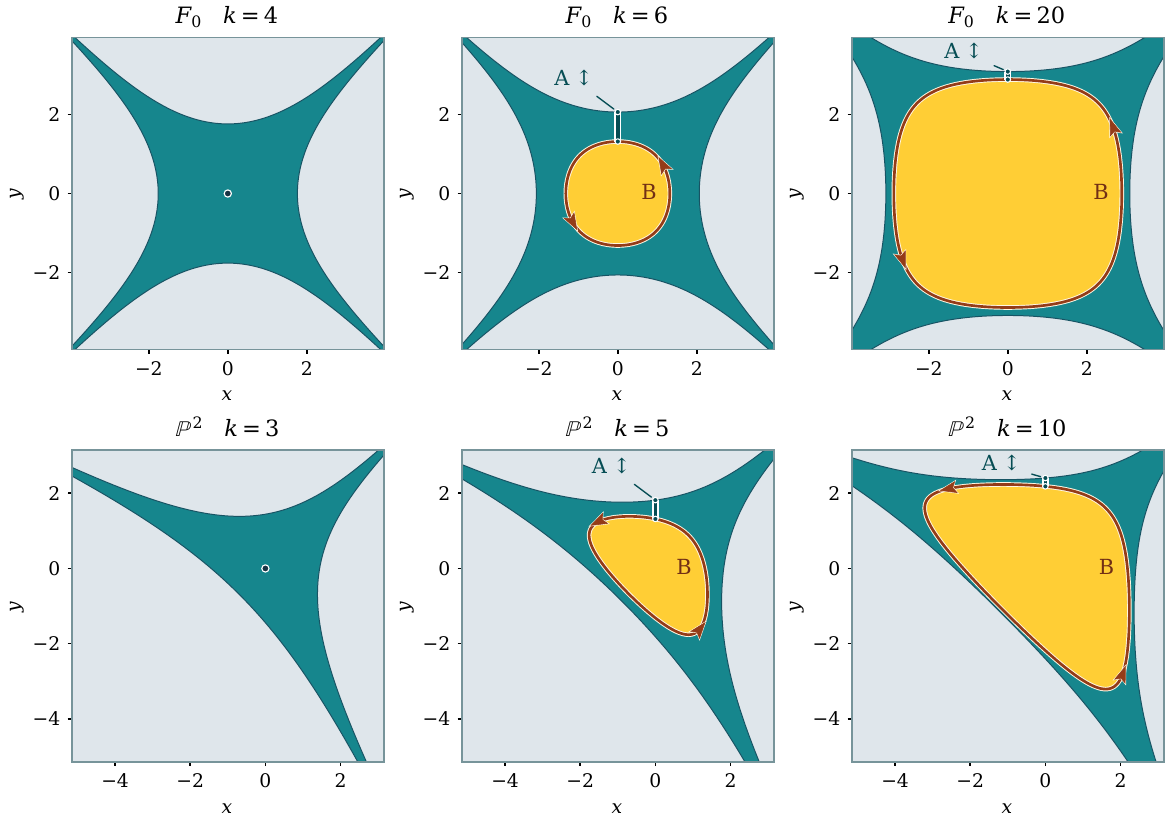}
\caption{Magnetic phases and projected torus cycles (Diagram~\ref{diag:cycles}).
Liquid, gas and frozen regions are teal, yellow and grey, respectively.
For \(k>k_c\), the A-cycle \(\gamma_e\) runs along \(x=0\) from the hole to
the outer boundary and returns on the conjugate sheet. The B-cycle
\(\gamma_o\) traces the inner boundary once counterclockwise and shrinks
to the marked node at \(k_c\).}\label{fig:phases}
\end{figure}

In \(Q(e^x,e^y)<k\) the central term dominates on every
angular torus. The constant Fourier mode in the expansion
of \(\log(1-Q/k)\) is independent of the radii. Thus \(N_k\)
is constant there. For \(k>k_c\) the level set \(Q(e^x,e^y)=k\) is a strictly
convex oval in the amoeba. The enclosed region is therefore
the entire bounded component,
\begin{align}
 \calH_{F_0,k}&=\{(x,y):2\cosh x+2\cosh y<k\},\label{eq:F-hole}\\
 \calH_{\PP^2,k}&=\{(x,y):e^x+e^y+e^{-x-y}<k\}.\label{eq:P-hole}
\end{align}
The minima are \(4\) and \(3\) at the origin. Hence \(A=0\)
precisely at \(k=k_c\) on either closed chamber. The other
real sign choices for \(z,w\) give the outer boundaries
in Fig.~\ref{fig:phases}.

\subsection{Area in the slope plane}
The slope map \(\nabla N\) sends the facet to \(0\). Its set-valued
inverse there records the hole area \(A=|\calH_k|\), distinct from the
liquid area \(|\calA_k|\).
\begin{definition}[Alexandrov measure {\cite[Ch.~1]{Gutierrez}}]\label[definition]{def:alexandrov}
Let \(f\) be convex on an open convex set \(D_f\subset\R^2\).
Using the subgradients of Section~\ref{sec:wulff}, its real
Monge--Amp\`ere measure is
\[
 \MA_f(E)=|\partial f(E)|,\qquad
 \partial f(E)=\bigcup_{\mathbf{s}\in E}\partial f(\mathbf{s})
\]
for Borel sets \(E\subset D_f\), with planar Lebesgue measure on the
right. The notation \(\MA_\sigma\) means
that \(f\) is the surface tension, with \(D_f=\operatorname{int}\Delta\).
\end{definition}

In the liquid, \(\mathbf{s}=\nabla N(x)\) and \(x=\nabla\sigma(\mathbf{s})\)
give inverse Hessians. The Harnack determinant identity then
gives the density of \(\MA_\sigma\) by change of variables.
For \(\mathbf{s}=0\) the equality case of \eqref{eq:pressure} is
\(N(x)=-\sigma(0)=m\). The supporting fields fill
\(\overline{\calH}\), of area \(A\). Writing \(\delta_0\)
for the unit mass at zero gives the following decomposition.
\begin{proposition}[Harnack metric {\cite[Thm.~5.5]{KOS}}, area {\cite{MRarea}} and gas atom]\label[proposition]{prop:MA}
Under \cref{ass:general}, for \(k>k_c\), the Ronkin function is convex, affine on each component of the amoeba
complement and strictly convex in the liquid.
On the liquid region and its dual slope region,
\begin{equation}\label{eq:MA}
 \det D^2N=\pi^{-2},\qquad \det D^2\sigma=\pi^2.
\end{equation}
The gradient map identifies the liquid region with
\(\operatorname{int}\Delta\setminus\{0\}\), up to sets of measure zero.
In the interior of the slope polygon the Alexandrov measure is
\begin{equation}\label{eq:MA-atom}
 \MA_\sigma=\pi^2\dd^2\mathbf{s}+A\,\delta_0,\qquad
 \partial\sigma(0)=\overline{\calH}.
\end{equation}
In particular, the total liquid amoeba area is
\begin{equation}\label{eq:amoeba-area}
 |\calA|=\pi^2|\Delta|.
\end{equation}
\end{proposition}

We now identify the height \(m\) and the mass \(A\) of this atom
with the periods in \eqref{eq:introperiod}.
\section{The two logarithmic periods}\label{sec:logs}
\subsection{Jensen's lemma and the mirror map}
To identify the electric cycle, integrate first over the
\(w\)-circle in \eqref{eq:earlymahler}.
For a polynomial \(p(W)=a\prod_j(W-r_j)\), angular averaging on a
circle gives
\[
 \frac1{2\pi}\int_0^{2\pi}\log |p(e^{y+i\phi})|\dd\phi
 =\log|a|+\sum_j\max(y,\log|r_j|).
\]
Indeed one factors out the larger modulus from each term and averages
the convergent logarithmic series. For a root on the circle, the logarithmic singularity is integrable
and the identity follows by continuity. A Laurent monomial
contributes its exponent times \(y\).

In two variables write
\(w^jP(z,w)=a_\ell(z)\prod_{i=1}^{\ell}(w-w_i(z))\),
where \(j\in\Z\) clears the Laurent power of \(w\).
Assume the extreme coefficients do not vanish on \(|z|=1\), that
the projection is unramified there and that the curve misses \(\TT^2\).
Let \(\Gamma_J\) be the union of the exterior lifts \(|w_i|>1\),
each followed with increasing \(\arg z\). Permutations of the sheets
are allowed. Applying the circle identity first in \(w\), then using
\(\ddp z/z=i\,\ddp\theta\), gives
\begin{equation}\label{eq:extJ}
 m(P)=m(a_\ell)+
 \Re\left\{\frac1{2\pi i}\int_{\Gamma_J}\log w\,\frac{\ddp z}{z}\right\}.
\end{equation}
Here \(m(a_\ell)\) is the circle mean of \(\log|a_\ell|\).
The real part is independent of the branch of \(\log w\). Section~\ref{sec:pointwise}
treats tori meeting the curve.
To fix the exterior cycle explicitly, clear \(w^{-1}\) in each of
the two polynomials in \eqref{eq:curves}. For the square, \(S\) denotes a Laurent
polynomial here and the compact surface in Chapter~\ref{chap:foundations}. On \(|z|=1\) the exterior roots are
\begin{equation}\label{eq:main-jensen-roots}
 w_+^{F_0}=\frac{S+\sqrt{S^2-4}}2,\quad S=k-z-z^{-1},
 \qquad
 w_+^{\PP^2}=\frac{k-z+\sqrt{(k-z)^2-4/z}}2 .
\end{equation}
For \(k>k_c\) the square has \(S>2\) on \(|z|=1\).
For the triangle, \(|(k-z)w|>2\ge|w^2+z^{-1}|\) on \(\TT^2\),
so Rouch\'e's theorem~\cite[p.~153]{Ahlfors} gives exactly one interior root.
In both cases the product of the roots has modulus one.
Choose the exterior branch by \(w_+/k\to1\) at infinity.
Its winding number remains zero. Choose \(\log w_+\) real at \(z=1\).
Conjugation then makes its average real.
Thus \eqref{eq:extJ} becomes
\[
 m(k)=\frac1{2\pi i}\oint_{|z|=1}\log w_+(z;k)\frac{\dd z}{z}.
\]
This is the exterior lift \(\gamma_e\) with increasing \(\arg z\).

To fix the mirror coordinate, let
\(\CT R=[z^0w^0]R\) denote the constant Laurent coefficient.
On the unit torus \(|Q|\le k_c<k\). Averaging the uniformly
convergent expansion of \(\log(1-Q/k)\) and differentiating
with respect to \(L=\log k\) gives
\begin{equation}\label{eq:CT}
 m(P_k)=\log k-\sum_{n\geq1}\frac{\CT(Q^n)}{n k^n},
 \qquad
 k\partial_km=\sum_{n\geq0}\frac{\CT(Q^n)}{k^n}.
\end{equation}
A constant monomial in \(Q^n\) requires paired opposite
steps on the square or equal numbers of all three steps on the
triangle. Thus only \(n=dj\) contribute. For \(v=k^{-d}\),
\[
 d\,m=-\log v-\sum_{j\ge1}\frac{\CT(Q^{dj})}{j}v^j .
\]
Its negative logarithmic derivative in \(v\) is the regular
period normalised to one at \(v=0\) (Section~\ref{sec:master}).
The logarithmic coefficient and zero constant term fix the
large-radius solution~\cite{MOY,DK}. Thus \(t=d\,m\) is the
real mirror map. Near complex infinity the Mahler measure is
the real part of the holomorphic series for \(m\).
\subsection{The regulator form and the arithmetic of the logarithmic period}\label{sec:arithheight}
On the smooth affine curve \(\Sigma_k\), the nonzero coordinate
functions \(z,w\) define a symbol \(\{z,w\}\) in the second
algebraic \(K\)-group of the function field~\cite{Deninger,DK}.
We denote the regulator one-form by \(\eta(z,w)\), reserving
\(\eta(\tau)\) for the Dedekind function in Section~\ref{sec:arithmetic}.
In the convention of Lal\'in and Ramamonjisoa~\cite[\S2]{LRreg},
\begin{equation}\label{eq:regform}
 \eta(z,w)=\log|z|\,\ddp\arg w-\log|w|\,\ddp\arg z,\qquad
 \ddp\arg f=\Im\!\left(\frac{\ddp f}{f}\right).
\end{equation}
The form is single-valued and closed, since
\(\ddp\eta=\Im(\ddp\log z\wedge\ddp\log w)=0\) on a complex curve.
Its integral depends only on the homology class of the cycle in \(\Sigma_k\).

On the exterior lifts \(\Gamma_J\) in \eqref{eq:extJ} we have
\(\log|z|=0\) and \(\ddp\arg z=\ddp\theta\). Thus
\(\eta=-\log|w|\,\ddp\theta\), and Jensen's formula reads
\[
 m(P)-m(a_\ell)=-\frac1{2\pi}\int_{\Gamma_J}\eta(z,w).
\]
In both pencils \(|a_\ell|=1\) and \(\Gamma_J=\gamma_e\).
With the orientation of increasing \(\theta\),
\begin{equation}\label{eq:regmahler}
 \boxed{\displaystyle
 m(P_k)=-\frac1{2\pi}\oint_{\gamma_e}\eta(z,w)
       =\frac1{2\pi i}\oint_{\gamma_e}\log w\,\frac{\ddp z}{z}.}
\end{equation}
The last equality uses the branch fixed in \eqref{eq:main-jensen-roots}.
On the positive real oval both arguments are constant, so
\(\eta\) vanishes there. The oval area comes from the real
logarithms in \eqref{eq:oval-period}.

Rescaling \(P\) by a nonzero constant shifts \(m(a_\ell)\) and
leaves the regulator integral unchanged. For the special
values~\cite{Boyd98} we keep the normalisation of \eqref{eq:curves}
and take the nodal limit in \eqref{eq:regmahler}.
For the square, \eqref{eq:main-jensen-roots} at \(k=4\)
and \(\arcosh(1+2s^2)=2\operatorname{arsinh}s\) for \(s\geq0\) give
\[
 m_{F_0}(4)=\frac4\pi\int_0^{\pi/2}\operatorname{arsinh}(\sin u)\dd u .
\]
Replacing \(\sin u\) by \(t\sin u\) in the integral and using
\(v=\cos u\) gives the derivative \(\arctan(t)/t\). Integration
from zero to one recovers \cite[Eq.~(6)]{IsingMahler}, with \(G=\sum_{j\ge0}(-1)^j/(2j+1)^2\).
For the triangular pencil the degree-three covering
\begin{equation}\label{eq:Hesse-cover}
 z=X^2/Y,\qquad w=Y^2/X,\qquad
 XY P_{\PP^2,k}=kXY-X^3-Y^3-1
\end{equation}
preserves Haar probability by \cref{rem:gauge}. At \(k=3\)
the Hesse polynomial \(1+X^3+Y^3-3XY\) factors into
\(\prod_{j=0}^2(1+\omega^j X+\omega^{-j}Y)\), \(\omega=e^{2\pi i/3}\).
Each factor contributes the same value. By Jensen's lemma,
\[
 m(1+X+Y)=\frac2\pi\int_0^{\pi/3}\log(2\cos u)\dd u
 =\frac{3\sqrt3}{4\pi}L(\chi_{-3},2),
\]
where the Fourier expansion of the logarithm gives the last equality,
also known as Smyth's evaluation \cite{Smyth}. For \(f=3,4\),
let \(\chi_{-f}\) be the periodic character equal to \(1,-1\) on
\(1,-1\bmod f\) respectively, and zero on nonunits. In \(L(\chi,s)\) and \(L(E,s)\), \(s\) is a complex argument.
Unadorned \(L\) still means \(\log k\). We use
\(L(\chi,s)=\sum_{n\geq1}\chi(n)n^{-s}\) for \(\Re s>1\)
and analytic continuation elsewhere. Thus
\(G=L(\chi_{-4},2)\). Consequently
\begin{equation}\label{eq:nodalheights}
 m_{F_0}(4)=\frac{4G}{\pi},\qquad
 m_{\PP^2}(3)=\frac{9\sqrt3}{4\pi}L(\chi_{-3},2).
\end{equation}

For smooth fibres we use Rogers and Zudilin~\cite[Thms.~2 and~5]{RZ}.
Primes on \(L\)-functions denote differentiation in \(s\).
After \((z,w)\mapsto(-z,-w)\) their square measures obey
\mbox{\(m(8)=4m(2)\)}. By \eqref{eq:Hesse-cover} their \(n(k)\) equals
\(m_{\PP^2}(k)\), and their Eq.~(72) evaluates \(\tfrac34 n(\sqrt[3]{32})\).
For the curves \(E_N\) of conductor \(N\) specified in
Section~\ref{sec:ellipticcurves}, the positive root number gives
\(L'(E_N,0)=N L(E_N,2)/(4\pi^2)\). Hence
\begin{align}
 m_{F_0}(8)&=\frac{24}{\pi^2}L(E_{24},2)
=4L'(E_{24},0)=2.0456962682\ldots,\label{eq:reg24}\\
 m_{\PP^2}(\sqrt[3]{32})&=\frac{40}{3\pi^2}L(E_{20},2)
=\frac83L'(E_{20},0)=1.0655123728\ldots .\label{eq:reg20}
\end{align}
\subsection{The vanishing action and the primitive cycles}
On \(\gamma_o\) the logarithms \(x=\log z,\ y=\log w\)
are real. Orienting the oval counterclockwise in the
\((x,y)\)-plane, Green's theorem gives
\begin{equation}\label{eq:oval-period}
 A=\oint_{\gamma_o}x\,\ddp y
   =-\oint_{\gamma_o}y\,\ddp x
   =\oint_{\gamma_o}\log z\,\ddp\log w
   =-\oint_{\gamma_o}\lambda .
\end{equation}
The lifts in \eqref{eq:lift-circle}--\eqref{eq:lift-period} fix the relative signs.
The disk \(\exp(\overline{\calH}_k)\) in the positive real quadrant gives
\(\int_{\Gamma}\Omega=2\pi i A\). For \(\gamma_e\) take
\(z=e^{i\theta}\), \(w=\exp(r\log w_+(z;k))\), \(0\le r\le1\),
oriented by \(\ddp r\wedge\ddp\theta\). The interior lies
strictly between the two root moduli. The reference circle at
\(r=0\) has \(\log w=0\), so this lift gives \(4\pi^2m\).

Differentiating \(P_k=0\) at fixed \(z\) gives
\begin{equation}\label{eq:holomorphic-period}
 \omega_k:=\left.\partial_k\lambda\right|_z
 =-\frac{\partial_kP_k}{w\,\partial_wP_k}\frac{\dd z}{z}.
\end{equation}
On the exterior sheets of \eqref{eq:main-jensen-roots} this is
\(\dd z/(z\sqrt{S^2-4})\) or \(\dd z/(z\sqrt{(k-z)^2-4/z})\).
Square-root coordinates remove the singularities at simple
branch points. At infinity each form is \(O(z^{-2})\dd z\).
At zero the first is regular and the second is regular in
\(\sqrt z\). Thus \eqref{eq:holomorphic-period} extends
holomorphically to the compactification.

Transport the cycles locally in the smooth family, keeping the
logarithmic branches fixed. To see why the moving contour gives
the same derivative, parametrise it by \(s\). The chain rule gives
\[
 \partial_k\bigl(\log w\,\partial_s\log z\bigr)
 =\omega_k(\partial_s)+\partial_s\bigl(\log w\,\partial_k\log z\bigr).
\]
The last term integrates to zero since \(\log w\) is single-valued
along either cycle. This computes the Gauss--Manin derivative of
the logarithmic periods.

The two cycles can meet only over \(z=1\), where precisely
one of the two positive roots lies outside the unit circle.
In the coordinate \(\log z\), the tangent to \(\gamma_e\)
points up and that to the upper arc of \(\gamma_o\) points
left. The intersection number is \(+1\), so the cycles form
a primitive basis on the compactified curve.
With primes denoting \(k\)-derivatives we obtain
\begin{equation}\label{eq:electricmagnetic}
 \oint_{\gamma_e}\omega_k=2\pi i\,m'(k),\qquad
 \oint_{\gamma_o}\omega_k=-A'(k),\qquad
 \frac{\oint_{\gamma_o}\omega_k}{\oint_{\gamma_e}\omega_k}
       =\frac{i}{2\pi}\frac{A'}{m'} .
\end{equation}
\begin{proposition}[Logarithmic coordinates, cf.~{\cite{MOY,DK,Semenyakin}}]\label[proposition]{prop:coordinates}
For \eqref{eq:curves} the facet height is the Jensen
\(A\)-period with \(m-\log k\to0\) at infinity. The area
is the vanishing \(B\)-period with \(A(k_c)=0\).
Their derivatives give the periods of the same holomorphic
differential in the units of \eqref{eq:electricmagnetic}.
\end{proposition}

On the threefold \(\Gamma_o\) is closed. The reference circle
\(\{|z|=1,w=1\}\) for \(\Gamma_e\) is fixed in the base.
Its lifted torus varies in \(D_k^{\rm ref}=\check X_k\cap\{w=1\}\),
where \(\Omega\) restricts to zero. Thus \(\Gamma_e\) represents a
relative class in \(H_3(\check X_k,D_k^{\rm ref})\). Differentiating
\eqref{eq:lift-period} with this reference gives, in our units
\cite[Eqs.~(2.78)--(2.80)]{CM},
\begin{equation}\label{eq:CY-holomorphic}
 \frac{\ddp}{\ddp k}\int_{\Gamma_j}\Omega
 =-2\pi i\oint_{\gamma_j}\omega_k
 =\begin{cases}
  4\pi^2 m'(k),&j=e,\\
  2\pi i A'(k),&j=o .
 \end{cases}
\end{equation}
Thus one derivative of the threefold periods gives the two
periods of a holomorphic one-form on the compact mirror curve.
It removes the additive constant in each logarithmic integral.
This accounts for the rightmost derivative in the third-order
Picard--Fuchs operator~\eqref{eq:PF}. In the coordinate \(L=\log k\)
the form is \(k\omega_k\) and its periods are \(2\pi i M\) and
\(-B\), where \(M=k m'\) and \(B=k A'\).

\Needspace{15\baselineskip}
\subsection{The oval area from its boundary}\label{sec:oval-boundary}
Writing the two arcs as \(y_\pm(x)\) gives
\(A=\int_{x_-}^{x_+}(y_+-y_-)\,\ddp x\) by \eqref{eq:oval-period}.
The gap vanishes as a square root at each endpoint, so its
\(k\)-derivative is integrable and the endpoint terms vanish.
For \(\Fz\) put \(b=\arcosh(k/2-1)\). For \(\PP^2\) set \(Z=e^x\), so
\(2\cosh(y+x/2)=\sqrt Z(k-Z)\). Of the three roots
\(0<r_1<r_2<k<r_3\) of \(Z(k-Z)^2=4\), the first two bound the oval.
Put \(Y=\sqrt{Z[Z(k-Z)^2-4]}\). For \(\Fz\) use \(t=2\cosh x\)
as an integration variable, distinct from the flat coordinate. Then
\begin{align}
 A_{\Fz}&=4\int_0^b\arcosh\!\left(\frac k2-\cosh x\right)\dd x,
 & A'_{\Fz}&=4\int_2^{k-2}
       \frac{\dd t}{\sqrt{(t^2-4)((k-t)^2-4)}},\label{eq:oval-F-direct}\\
 A_{\PP^2}&=2\int_{r_1}^{r_2}
    \arcosh\!\left(\frac{\sqrt Z(k-Z)}2\right)\frac{\dd Z}{Z},
 & A'_{\PP^2}&=2\int_{r_1}^{r_2}\frac{\dd Z}{Y}.
 \label{eq:oval-P-direct}
\end{align}
The quartics have ordered roots \((e_1,e_2,e_3,e_4)\) equal to
\((-2,2,k-2,k+2)\) and \((0,r_1,r_2,r_3)\), respectively.
For \(s=t\) or \(Z\), the substitution
\(\sin^2\vartheta=\frac{(e_3-e_1)(s-e_2)}{(e_3-e_2)(s-e_1)}\)
reduces the integral between the middle roots to
\(2\mathbf K(p)/\sqrt{(e_3-e_1)(e_4-e_2)}\).
Here \(p\) is the squared modulus~\cite[Eq.~19.5.1]{DLMF},
\[
 p=\frac{(e_3-e_2)(e_4-e_1)}{(e_3-e_1)(e_4-e_2)},\qquad
 \mathbf K(p)=\int_0^{\pi/2}\frac{\dd\vartheta}{\sqrt{1-p\sin^2\vartheta}}
 =\frac\pi2\,{}_2F_1\!\left(\tfrac12,\tfrac12;1;p\right).
\]
For \(\PP^2\), direct differentiation at fixed \(Z\) gives
\[
 \bigl[(k^3-27)\partial_k^2+3k^2\partial_k+k\bigr]\frac{\dd Z}{Y}
 =\ddp_Z\!\left(\frac{Z^2[kZ^2(k-Z)+18Z-8k]}{Y^3}\right).
\]
Take a closed lift of a contour enclosing just \(r_1,r_2\).
Its projection can be held fixed locally in \(k\), away from the
branch points. The exact term integrates to zero on this lift.
With \(\xi=1-27/k^3\) and \(f(\xi)=kA'_{\PP^2}(k)\) this gives
\(\xi(1-\xi)f''+(1-2\xi)f'-\tfrac29f=0\).
As \(k\downarrow3\) the roots tend to \(1,1,4\), so \(\mathbf K(0)=\pi/2\)
fixes the regular solution by \(f(0)=2\pi\sqrt3\).

\begin{proposition}[Elliptic integrals for the oval]\label[proposition]{prop:oval-boundary}
For \(k>k_c\) the boundary integrals give
\begin{align}
 A'_{\Fz}(k)&=\frac8k\,\mathbf K\!\left(1-\frac{16}{k^2}\right)
 =\frac{4\pi}{k}\,{}_2F_1\!\left(\tfrac12,\tfrac12;1;1-\tfrac{16}{k^2}\right),
 \label{eq:oval-F-K}\\
 A'_{\PP^2}(k)&=\frac{4}{\sqrt{r_2(r_3-r_1)}}\,
 \mathbf K\!\left(\frac{r_3(r_2-r_1)}{r_2(r_3-r_1)}\right)
 =\frac{2\pi\sqrt3}{k}\,{}_2F_1\!\left(\tfrac13,\tfrac23;1;1-\tfrac{27}{k^3}\right).
 \label{eq:oval-P-K}
\end{align}
The initial condition \(A(k_c)=0\) fixes the area, with
\(A'_{\Fz}(4^+)=\pi\) and \(A'_{\PP^2}(3^+)=2\pi/\sqrt3\).
\end{proposition}

\section{The Ronkin volume and the prepotential}
\label{sec:volumes}
\subsection{A general variational identity}
We separate the facet and liquid contributions. For the two pencils \(V_{\rm abs}\)
uses the frozen planes \(h_\Delta(x)=\max_{p\in\Delta}p\cdot x\)
as reference, whereas \(V\) uses the nodal graph. Thus \(V_c\)
denotes \(V_{\rm abs}(k_c)\), while \(V(k_c)=0\). Define
\begin{equation}\label{eq:dictionary-volumes}
 \begin{aligned}
 V_{\rm abs}(k)&=\int_{\R^2}(N_k-h_\Delta)\,\ddp^2\mathbf x,
       & V(k)&=V_{\rm abs}(k)-V_c,\\
 U(k)&=-\int_\Delta\sigma_k(\mathbf{s})\,\ddp^2\mathbf{s},
       & (V_c,U_c)&=(V_{\rm abs}(k_c),U(k_c)).
 \end{aligned}
\end{equation}

\begin{assumption}[Integrable fixed-boundary variation]\label[assumption]{ass:integrable}
Along the chamber of \cref{ass:general}, the affine Ronkin functions
on unbounded complement components are independent of \(k\).
The relative height \(N_k-N_{k_c}\) varies continuously in
\(L^1(\R^2)\) down to \(k_c\) and is continuously differentiable
as an \(L^1\)-valued function for \(k>k_c\). The facet height and
area are \(C^1\) on the open chamber. For each \(k>k_c\),
\(\mathbf1_{\calA_l}\to\mathbf1_{\calA_k}\) almost everywhere
as \(l\to k\).
\end{assumption}

Appendix~\ref{app:boundary} verifies these conditions for both pencils.
In general, \(V=\int_{\R^2}(N_k-N_{k_c})\,\ddp^2x\) suffices even
when the absolute volumes diverge. For two smooth fibres \(k,l\)
put \(\delta N=N_l-N_k\). At almost every slope \(\mathbf{s}\), write
\(x_k(\mathbf{s})\) for the unique maximiser in \eqref{eq:pressure}.
Testing each supremum at the other maximiser gives
\begin{equation}\label{eq:fixed-slope}
 \delta N(x_l(\mathbf{s}))\le \sigma_k(\mathbf{s})-\sigma_l(\mathbf{s})\le\delta N(x_k(\mathbf{s})).
\end{equation}
The exceptional slope \(0\) has zero Lebesgue measure. By
\eqref{eq:MA} the integrated bounds are
\[
 \int_{\calA_l}\delta N\,\ddp^2x\ \le\
 \pi^2\bigl(U(l)-U(k)\bigr)\ \le\
 \int_{\calA_k}\delta N\,\ddp^2x .
\]
Divide by \(l-k\), reversing the inequalities for \(l<k\).
As \(l\to k\), the quotient \(\delta N/(l-k)\) converges in \(L^1\).
Dominated convergence applied to the indicators against the fixed
function \(\partial_k N_k\) gives the same limit on both sides.
Thus \(\pi^2U'(k)=\int_{\calA_k}\partial_k N_k\,\ddp^2x\).
The facet contributes \(A m'(k)\) to \(V'(k)\) and the frozen pieces
contribute zero. At the node, continuity in the coefficients~\cite{BoydContinuity}
gives locally uniform convergence of \(N_k\). For an interior slope the
fixed vertex planes make \(N_k(x)-\mathbf{s}\cdot x\) uniformly coercive,
so \(\sigma_k(\mathbf{s})\) converges. Those planes bound \(\sigma_k\)
above on \(\Delta\), and \(-N_k(0)\) bounds it below. Thus \(U\to U_c\).

\begin{theorem}[Relative Ronkin volume, cf.~{\cite[Props.~8--10]{KO}}]\label{thm:general-volume}
Under \cref{ass:general,ass:integrable}, the relative volume
and the slope integral satisfy
\begin{equation}\label{eq:general-volume}
 \dd V=A\dd m+\pi^2\dd U .
\end{equation}
In particular,
\begin{equation}\label{eq:F-ren}
 \calF=V-\pi^2(U-U_c),\qquad \calF(k_c)=0,
 \qquad \dd\calF=A\dd m .
\end{equation}
\end{theorem}

In the crystal integral of \cite{OY} the exterior planes
specify the subtraction. For a square dimer with transverse
flux, Semenyakin~\cite[\S3.2]{Semenyakin} regularises at the
punctures. For our two pencils the boundary coefficients have unit
modulus, so dilation eliminates the liquid term.
\subsection{Homogeneous frozen boundary and the Schläfli identity}

\begin{assumption}[Canonical homogeneous boundary]\label[assumption]{ass:homogeneous}
The frozen Ronkin pieces equal the homogeneous support function
\(h_\Delta\), all boundary values of \(\sigma\) are zero, and
\(N-h_\Delta\) is integrable. Integration by parts for both the
slope integral and the dilation vector field has no boundary
remainder after the common cutoff is removed.
\end{assumption}
For the two pencils see Appendix~\ref{app:boundary}.
In \(L_N=\int_{\calA_k}N_k(x)\,\ddp^2x\) substitute
\(x=\nabla\sigma(\mathbf{s})\) using \eqref{eq:MA}. Integrating
\(\operatorname{div}_{\mathbf{s}}(\mathbf{s}\sigma)\) gives
\[
 L_N=\pi^2\int_\Delta(\mathbf{s}\cdot\nabla\sigma-\sigma)\dd^2\mathbf{s}
     =-3\pi^2\int_\Delta\sigma\dd^2\mathbf{s}.
\]
The boundary trace vanishes and a circle of radius
\(\epsilon\) about \(\mathbf{s}=0\) contributes \(O(\epsilon^2)\).
For \(S_{\rm int}=-\int_{\R^2}\sigma(\nabla N)\dd^2x\),
\eqref{eq:MA-atom} adds \(mA\) to the liquid term \(\pi^2U\).
On the other hand, setting \(f=N-h_\Delta\) and using
\(x\cdot\nabla h_\Delta=h_\Delta\) gives
\[
 S_{\rm int}=\int_{\R^2}(N-x\cdot\nabla N)\dd^2x
    =\int_{\R^2}(f-x\cdot\nabla f)\dd^2x=3V_{\rm abs}.
\]
The last equality uses integration by parts with the cutoff
of Appendix~\ref{app:boundary}.
Differentiating \(3V_{\rm abs}=\pi^2U+mA\) and subtracting
\eqref{eq:general-volume} eliminates the liquid variation,
leaving \(2\,\dd V=m\,\dd A\). By the product rule
\(\dd(mA-2V)=A\,\dd m\). The nodal normalisation in
\eqref{eq:F-ren} fixes the integration constant.

\begin{theorem}[Three integrated identities from the Harnack metric]\label{thm:three}
Under \cref{ass:general,ass:integrable,ass:homogeneous},
the liquid height integral \(L_N\), the integrated negative
tension \(S_{\rm int}\) and the relative volume satisfy
\begin{align}
 L_N&=3\pi^2U,\label{eq:liquid}\\
 S_{\rm int}&=\pi^2U+mA=3V_{\rm abs},\label{eq:action}\\
 2\dd V&=m\dd A,\qquad
 \calF=mA-2V=V-\pi^2(U-U_c),\qquad \dd\calF=A\dd m,
 \label{eq:schlafli}
\end{align}
where \(V=V_{\rm abs}-V_c\), and \(A_c=0\).
In particular, \(3V_c=\pi^2U_c\).
\end{theorem}

For the two pencils \(A\) is strictly increasing by
\eqref{eq:F-hole}--\eqref{eq:P-hole} and \(\partial_k m>0\)
by \eqref{eq:CT}. Integrating from the node and using
\(t\,t_D=mA\) in \eqref{eq:eulerhom} gives
\begin{align}
 V&=\frac12\int_0^A m(a)\dd a,&
 \calF&=\int_{m_c}^{m}A(u)\dd u,\label{eq:integrals}\\
 U&=U_c+\frac{mA-3\calF}{2\pi^2},&
 \Psi&:=2\calF-mA=mA-4V.\label{eq:Psi}
\end{align}
In the Wulff coordinates of Section~\ref{sec:wulff},
\cref{prop:coordinates,thm:three} now give the main result.

\begin{theorem}[Realisation of LS=MS on the two real paths]\label{thm:mainLS}
For \eqref{eq:curves} take the Wulff profile of
\eqref{eq:variational} with its prescribed trace and full gas
facet. In the normalised coordinates of Section~\ref{sec:wulff}
the height and area give the periods \((t,t_D)=(d\,m,A/d)\)
of the intersecting cycles \eqref{eq:introperiod}. The volume
\(V\) is taken over the whole field plane. The real prepotential
\(\calF=mA-2V\) is the unique primitive of \(t_D\,\ddp t\)
vanishing at the conifold.
\end{theorem}

\par\medskip
\noindent\begin{minipage}{\linewidth}
\begin{minipage}[c]{.48\linewidth}
\centering\begin{tikzpicture}[x=.918cm,y=1.04cm,font=\small,>=Stealth,
    line cap=round,line join=round]
 \def\mcx{2.92675}
 \def\periodpath{(2.92675,0.00000) (2.92782,0.00026) (2.93054,0.00103) (2.93465,0.00231) (2.93999,0.00411)
(2.94646,0.00643) (2.95398,0.00926) (2.96250,0.01261) (2.97196,0.01647) (2.98232,0.02086)
(2.99353,0.02576) (3.00557,0.03119) (3.01840,0.03714) (3.03200,0.04362) (3.04633,0.05063)
(3.06139,0.05817) (3.07714,0.06624) (3.09357,0.07484) (3.11065,0.08399) (3.12839,0.09367)
(3.14675,0.10391) (3.16573,0.11468) (3.18531,0.12601) (3.20548,0.13790) (3.22623,0.15034)
(3.24755,0.16335) (3.26943,0.17693) (3.29186,0.19108) (3.31483,0.20580) (3.33833,0.22111)
(3.36237,0.23700) (3.38692,0.25348) (3.41198,0.27056) (3.43755,0.28825) (3.46362,0.30654)
(3.49019,0.32544) (3.51725,0.34497) (3.54479,0.36512) (3.57282,0.38591) (3.60132,0.40734)
(3.63030,0.42941) (3.65976,0.45214) (3.68967,0.47553) (3.72006,0.49959) (3.75090,0.52432)
(3.78221,0.54974) (3.81397,0.57585) (3.84619,0.60267) (3.87887,0.63019) (3.91199,0.65843)
(3.94557,0.68740) (3.97960,0.71711) (4.01407,0.74756) (4.04899,0.77877) (4.08436,0.81075)
(4.12018,0.84350) (4.15643,0.87703) (4.19314,0.91137) (4.23029,0.94651) (4.26788,0.98247)
(4.30592,1.01926) (4.34440,1.05689) (4.38332,1.09538) (4.42269,1.13473) (4.46251,1.17495)
(4.50277,1.21607) (4.54347,1.25809) (4.58463,1.30102) (4.62622,1.34488) (4.66827,1.38969)
(4.71077,1.43545) (4.75371,1.48218) (4.79711,1.52989) (4.84095,1.57860) (4.88525,1.62832)
(4.93000,1.67906) (4.97521,1.73085) (5.02087,1.78370) (5.06699,1.83762) (5.11356,1.89263)
(5.16060,1.94874) (5.20809,2.00598) (5.25605,2.06435) (5.30448,2.12388) (5.35336,2.18457)
(5.40272,2.24646) (5.45254,2.30956) (5.50283,2.37387) (5.55359,2.43943) (5.60482,2.50625)
(5.65653,2.57436) (5.70871,2.64375) (5.76137,2.71447) (5.81451,2.78652) (5.86813,2.85993)
(5.92222,2.93472) (5.97681,3.01090) (6.03187,3.08850) (6.08743,3.16753) (6.14347,3.24803)
(6.20000,3.33000)}
 \begin{scope}
  \clip plot coordinates {\periodpath} -- (0,3.33) -- (0,0) -- cycle;
  \foreach \i in {-15,...,22}{
   \draw[black!52,line width=.4pt,dash pattern=on 3.3pt off 1.65pt,line cap=butt]
    ({.30*\i},-.1) -- ++(4.15,3.68);}
 \end{scope}
 \begin{scope}
  \clip plot coordinates {\periodpath} -- (6.2,0) -- cycle;
  \foreach \i in {10,...,44}{
   \draw[black!68,line width=.42pt,dash pattern=on 1.45pt off 1.3pt,line cap=butt]
    ({.24*\i},-.1) -- ++(-4.15,3.68);}
 \end{scope}
 \draw[dash pattern=on 3pt off 2.4pt,line width=.42pt] (0,3.33) -| (6.2,0);
 \draw[->,line width=.55pt] (0,0) -- (6.85,0) node[right,inner sep=2pt] {\(m\)};
 \draw[->,line width=.55pt] (0,0) -- (0,3.9) node[above,inner sep=2pt] {\(A\)};
 \draw[line width=.88pt] plot coordinates {\periodpath};
 \node[below left,inner sep=2.1pt] at (0,0) {\(0\)};
 \draw (0,3.33) -- ++(-.08,0) node[left,inner sep=2pt] {\(A_*\)};
 \draw (6.2,0) -- ++(0,-.08) node[below,inner sep=2pt] {\(m_*\)};
 \node[below,inner sep=3pt] at (\mcx,0) {\(m_c\)};
 \fill (6.2,3.33) circle (1.38pt);
 \fill (\mcx,0) circle (1.38pt);
 \node[font=\normalsize,fill=white,inner sep=2.5pt] at (2.13,1.76) {\(2V\)};
 \node[font=\normalsize,fill=white,inner sep=2.5pt] at (5.34,.74) {\(\calF\)};
 \node[fill=white,inner sep=1.6pt] at (4.53,2.59) {\(A(m)\)};
\end{tikzpicture}

\end{minipage}\hfill
\begin{minipage}[c]{.485\linewidth}
For diagonal \(F_0\) the curve runs from the node \(k=4\) to
\(k_*=12\), where \(m_*\simeq 2.4706\) and \(A_*\simeq 17.8930\).
By \eqref{eq:integrals}, the two areas are
\[
 \begin{aligned}
 \calF&=\int_{m_c}^{m_*} A(u)\,\ddp u,\\[2pt]
 2V&=\int_0^{A_*}m(a)\,\ddp a .
 \end{aligned}
\]
\end{minipage}
\par\smallskip
{\small\noindent\textbf{Areas in the \((m,A)\)-plane.}
Short descending dashes mark \(\calF\) and long rising dashes mark its
Legendre transform \(2V\), including the strip \(0\le m\le m_c\).
Together they fill the rectangle of area \(m_*A_*\).\par}
\end{minipage}
\par\medskip

\paragraph{The moving reference.}
For comparison with the tropical limit let
\(\Delta^\circ=\{x:h_\Delta(x)\leq1\}\) and
\(\alpha=|\Delta^\circ|\). The envelope
\(N_{\rm env}=\max\{m,h_\Delta\}\) adds
\(\int_0^m\alpha r^2\dd r\) to the frozen support function
in integrated height. Its excess under the graph is
\begin{equation}\label{eq:roof-volume}
 E_{\rm exc}=\int_{\R^2}(N-N_{\rm env})\,\ddp^2x
      =V_{\rm abs}-\frac{\alpha}{3}m^3.
\end{equation}
Differentiating and using \eqref{eq:schlafli} yields
\begin{equation}\label{eq:roof-variation}
 \ddp E_{\rm exc}=\frac12m\,\ddp A-\alpha m^2\,\ddp m
     =-\frac m2\,\ddp(\alpha m^2-A).
\end{equation}

\section{Exact periods and regularised volumes}\label{sec:master}

Here \(z\) is the modulus, \(Z,W\) are curve coordinates and \(a\)
is the Gauss parameter. In Section~\ref{sec:ellipticcurves} the same
letter denotes the electric period.
For both pencils set
\[
 z=\frac{c}{k^d},\qquad u=1-z,\qquad L=\log k,\qquad
 \phi_a(z)={}_2F_1(a,1-a;1;z),\qquad
 \gamma_n=\frac{(a)_n(1-a)_n}{(n!)^2}.
\]
The rising factorial is \((a)_0=1\) and
\((a)_n=\prod_{j=0}^{n-1}(a+j)\). Thus
\(\phi_a(z)=\sum_{n\ge0}\gamma_n z^n\) near zero. In
Table~\ref{tab:parameters}, \(c=k_c^d\) fixes the discriminant at
one and \(C\) is the nodal value of \(k\partial_k A\).
We use \(\nu=2\alpha/d\). The chamber \(0<z<1\) runs
from \(z=1\) at the conifold to \(z=0\) in the tropical
limit. We follow \cite[\S16.2]{DLMF} for the functions
\({}_pF_q\) and write \(\Gamma\) for Euler's gamma function.

\begin{table}[ht]
\centering
\begin{tabular}{lcccccccc}
\toprule
Curve & \(a\)&\(d\)&\(c\)&\(k_c\)&\(C\)&\(D\)&\(\alpha\)&\(\nu\)\\
\midrule
Local \(\Fz\)&\(1/2\)&2&16&4&\(4\pi\)&2&4&4\\
Local \(\PP^2\)&\(1/3\)&3&27&3&\(2\pi\sqrt3\)&\(3/2\)&\(9/2\)&3\\
\bottomrule
\end{tabular}
\caption{Here \(D=|\Delta|\), \(\alpha=|\Delta^\circ|\),
\(\nu=C\sin(\pi a)/\pi\), and \(\nu d=2\alpha\).}
\label{tab:parameters}
\end{table}

\subsection{Mahler height, oval area and Picard--Fuchs equation}
We evaluate the electric period by counting closed walks in
\eqref{eq:CT}. A Mellin transform recovers the magnetic period of
\cref{prop:oval-boundary} independently and gives a common
Picard--Fuchs equation for the two periods. In the square model, choosing \(2j\) of the
\(2n\) steps in the first direction gives
\[
 \CT Q^{2n}=\sum_{j=0}^n\frac{(2n)!}{j!^2(n-j)!^2}
            =\binom{2n}{n}^2 .
\]
For the triangle the three step multiplicities coincide, so
\(\CT Q^{3n}=(3n)!/(n!)^3\). Substitution in \eqref{eq:CT}
gives \eqref{eq:m-master}. In both cases the scaled coefficients satisfy
\[
 (n+1)^2\gamma_{n+1}=(n+a)(n+1-a)\gamma_n .
\]
Indeed \(\gamma_n=c^{-n}\CT(Q^{dn})\), so the second formula
in \eqref{eq:CT} becomes \(M=\sum_{n\ge0}\gamma_n z^n\).
Here \(\theta=z\partial_z\) is the Euler operator, distinct from
the torus angle. Multiplying by \(z^{n+1}\) and summing gives
\[
 [\theta^2-z(\theta+a)(\theta+1-a)]M=0.
\]
This Gauss equation gives the Picard--Fuchs operator after
one integration. In the Mellin transform \(s\) is a complex variable
and \(B(z)\) means \(k\partial_k A\) expressed in \(z\). In particular
\(B(1)\) is the conifold limit. By Appendix~\ref{app:mellin},
\[
 \int_0^1 z^{s-1}B(z)\dd z
 =C\,\frac{\Gamma(s)^2}{\Gamma(s+a)\Gamma(s+1-a)}
 =C\int_0^1 z^{s-1}\phi_a(1-z)\dd z,\quad \Re s>0.
\]
The last equality follows by integrating termwise and applying
Gauss summation at unity~\cite[Eq.~15.4.20]{DLMF}. Uniqueness of the Mellin transform gives
\(B=C\phi_a(1-z)\), the solution regular at \(z=1\). The cycle
factor \(B(1)=C\) agrees with the local calculation
\eqref{eq:morse}. Since \(k\partial_k=-d\theta\), integration
from the node \(z=1\) gives
\[
 A(z)=\frac Cd\int_0^{1-z}\frac{\phi_a(t)}{1-t}\,\ddp t .
\]
The power series of \(\phi_a(t)\) and the geometric series for
\((1-t)^{-1}\) give the indices \(n,r\) of \eqref{eq:H-series}.
Here \(\calH_a(u)\) is a scalar primitive, distinct from the region
\(\calH_k\) in the field plane. Appendix~\ref{app:mellin} specifies
the inverse Mellin integral defining the Meijer--\(G\) in
\eqref{eq:A-Meijer}. The Gauss equation is invariant under
\(z\mapsto1-z\), so it annihilates \(B\) as well as \(M\).
Applying it to \(\theta m=-M/d\) and \(\theta A=-B/d\)
proves \eqref{eq:PF}.

\begin{proposition}[Period formulas, cf.~{\cite{MOY,HW}}]\label[proposition]{prop:master}
With the parameters of Table~\ref{tab:parameters} and the area units fixed in \eqref{eq:oval-period},
\begin{align}
 m&=L-\frac1d\sum_{n\geq1}\frac{\gamma_n}{n}z^n,
 & k\partial_km&=\phi_a(z)=:M,\label{eq:m-master}\\
 A&=\frac Cd\calH_a(1-z),
 & k\partial_kA&=C\phi_a(1-z)=:B,\label{eq:A-master}\\
 \calH_a(u)&=\sum_{n,r\geq0}\frac{\gamma_n}{n+r+1}u^{n+r+1}.
 \label{eq:H-series}
\end{align}
The area also has the single Meijer--\(G\) representation
\begin{equation}\label{eq:A-Meijer}
 A=\frac Cd\,G_{3,3}^{\,3,0}
 \left(z\;\middle|\begin{matrix}1,a,1-a\\0,0,0\end{matrix}\right),
 \qquad 0<z<1,
\end{equation}
on its real Mellin--Barnes branch~\cite[Eq.~16.17.1]{DLMF}. The functions \(1,m,A\) solve
\begin{equation}\label{eq:PF}
 \bigl[\theta^2-z(\theta+a)(\theta+1-a)\bigr]\theta f=0,
 \qquad \theta=z\partial_z.
\end{equation}
\end{proposition}

For the square set \(\rho=(k-4)/(k+4)\). The descending Landen
transformation~\cite[Eq.~19.8.12]{DLMF} gives
\(A'_{\Fz}(k)=8\pi\,\phi_{1/2}(\rho^2)/(k+4)\) from \eqref{eq:oval-F-K}.
Shifting the index in \eqref{eq:m-master} gives the two
hypergeometric forms of the height. For the square see
\cite{RV}, \cite[App.~A]{BHZ1}
and \cite[Eq.~(8)]{IsingMahler}. The triangle uses the Hesse
cover \eqref{eq:Hesse-cover}~\cite{RZ,MOY}.
\begin{align}
 m_{\Fz}(k)&=\log k-\frac{2}{k^2}
 {}_4F_3\left(\begin{matrix}1,1,\frac32,\frac32\\2,2,2\end{matrix};
                         \frac{16}{k^2}\right),\label{eq:mF4}\\
 m_{\PP^2}(k)&=\log k-\frac{2}{k^3}
 {}_4F_3\left(\begin{matrix}1,1,\frac43,\frac53\\2,2,2\end{matrix};
                         \frac{27}{k^3}\right).\label{eq:mP4}
\end{align}
These series converge at the conifold as well.

\Needspace{7\baselineskip}
\subsection{Wronskian, coupling and Yukawa function}
\label{sec:wronskian}
Write \(W=M\,D_kB-B\,D_kM\) for the Wronskian.
In Section~\ref{sec:spatial}, \(W\) is a curve coordinate. The operator
\(D_k=k\partial_k=\partial_L\) differentiates in \(\log k\),
whereas primes on \(m,A\) denote \(k\)-derivatives.
Write the second-order factor of \eqref{eq:PF} in terms of
\(D_k=-d\theta\). Substituting the resulting expressions for
\(D_k^2B\) and \(D_k^2M\) into \(D_kW=M D_k^2B-BD_k^2M\) gives
\(D_k W=-(d\cdot z)W/(1-z)\). Since \(D_k(1-z)=d\cdot z\), the derivative of
\((1-z)W\) vanishes. Also
\(\partial_m(B/M)=W/M^3\), because \(\partial_m=M^{-1}D_k\).

The series \eqref{eq:coefm}--\eqref{eq:coefA} below give
\(M\to1\), \(B=2\alpha L+o(1)\), \(D_k B\to2\alpha\)
and \(B D_k M\to0\) at large radius. Thus the constant
\((1-z)W\) is \(2\alpha\). The quotient rule above gives
\eqref{eq:yukawa}. Substituting \(A'/m'=B/M\) into
\eqref{eq:electricmagnetic} fixes the sign and the factor
\(2\pi\) in \eqref{eq:tauE}.

\begin{proposition}[Exact response functions, cf.~{\cite{DendroF,DendroP}}]\label[proposition]{prop:yukawa}
For the derivatives in \cref{prop:master}, the Wronskian is
\begin{equation}\label{eq:Wronskian}
 M D_kB-BD_kM=\frac{2\alpha}{1-z}.
\end{equation}
Consequently
\begin{equation}\label{eq:yukawa}
 H:=\frac{\dd A}{\dd m}=\frac BM,\qquad
 \mathcal Y:=\frac{\dd^2A}{\dd m^2}
     =\frac{2\alpha}{(1-z)M^3}>0.
\end{equation}
The elliptic modulus of the Laurent curve in our cycle basis is
\begin{equation}\label{eq:tauE}
 \tau_E=\frac{i}{2\pi}\frac BM
 =\begin{cases}
 2i\,\phi_{1/2}(1-z)/\phi_{1/2}(z),&\Fz,\\
 i\sqrt3\,\phi_{1/3}(1-z)/\phi_{1/3}(z),&\PP^2.
 \end{cases}
\end{equation}
It moves along the positive imaginary axis from \(0\) to \(i\infty\).
\end{proposition}

The subscript in \(C_{ttt}\) distinguishes the flat Yukawa coupling
from the constant \(C\). Since \(t_D=A/d\) and
\(\partial_t=d^{-1}\partial_m\), \eqref{eq:flat-derivatives} gives
\(C_{ttt}=\mathcal Y/d^3\).
Thus \(C_{ttt}\to1\) for \(F_0\) and \(C_{ttt}\to1/3\) for \(\PP^2\) at large radius.
\subsection{The Euler component}\label{sec:extended}
To test whether \(\Psi\) solves \eqref{eq:PF}, apply the Gauss
operator to its derivative. Put \(r=a(1-a)\) and write
\[
 \mathscr G=(1-z)D_k^2+d\,zD_k-d^2r z,\qquad
 \mathscr P=\mathscr G D_k .
\]
Indeed \(D_k=-d\theta\), so \(\mathscr P\) differs by a constant
from the operator in \eqref{eq:PF}. In particular
\(\mathscr G M=\mathscr G B=0\). From \eqref{eq:Psi}
and \eqref{eq:schlafli}, \(D_k\Psi=AM-mB\).
The product rule cancels the two terms in \(d zMB\), so
\[
 \mathscr P\Psi=\mathscr G(AM-mB)
 =(1-z)(B D_kM-M D_kB)=-2\alpha
\]
by \eqref{eq:Wronskian}.
The nonzero Wronskian makes \(m,A\) independent modulo constants.
Since \(\mathscr P\Psi\) is a nonzero constant, \(\Psi\) lies
outside \(\ker\mathscr P\) and supplies the fourth independent
solution of the differentiated equation \(D_k\mathscr P f=0\).

\begin{proposition}[Extension by the Euler component]\label[proposition]{prop:extended}
On either open chamber, in the real normalisation of
\eqref{eq:dictionary-volumes}, the Euler component of \eqref{eq:Psi} obeys
\begin{equation}\label{eq:extpf}
 \mathscr P\Psi=-2\alpha,\qquad
 D_k\mathscr P\Psi=0,\qquad
 \ker(D_k\mathscr P)=\langle 1,m,A,\Psi\rangle .
\end{equation}
The three components \(1,m,A\) span \(\ker\mathscr P\).

\end{proposition}

\subsection{Connection at the two endpoints}
The logarithmic continuation of the Gauss function fixes both
the conifold singularity and the polynomial part of the area
at large radius.
\label{sec:allorders}
Set
\[
 h_n=2\psi(n+1)-\psi(n+a)-\psi(n+1-a),\quad
 b_j=\sum_{n=0}^j\gamma_n,\quad e_j=\sum_{n=0}^j\gamma_n h_n .
\]
Here \(\psi=\Gamma'/\Gamma\) is the digamma function and
\(h_0=\log c\). The Gauss series is zero-balanced, meaning that
the two upper parameters sum to the lower one. Setting the
parameter excess to zero in \cite[Eq.~15.8.10]{DLMF} gives its
logarithmic continuation at \(z=1\),
\[
 \phi_a(1-u)=\frac{\sin(\pi a)}{\pi}
       \sum_{n\ge0}\gamma_n(h_n-\log u)u^n .
\]
Use this series for \(M\) and the regular series \(C\phi_a(u)\)
for \(B\). Since \(\ddp L=\ddp u/[d(1-u)]\), multiplication by
the geometric series in \(u\) produces the partial sums \(b_j,e_j\).
Integrating \eqref{eq:m-master} and \eqref{eq:A-master} from \(u=0\)
with initial values \(m_c,0\) gives
\begin{align}
 A&=\frac Cd\sum_{j\geq0}
      \frac{b_j u^{j+1}}{j+1},\label{eq:A-con-series}\\
 m&=m_c+\frac{\sin(\pi a)}{d\pi}\sum_{j\geq0}
 \frac{u^{j+1}}{j+1}
 \left(e_j-b_j\log u+\frac{b_j}{j+1}\right).
 \label{eq:m-con-series}
\end{align}
These formulas hold throughout the interval \(0<u<1\).

At the opposite endpoint put \(v=k^{-d}\), \(c_n=c^n\gamma_n\)
and \(\delta_S=\nu/d\). The coefficients of the logarithmic
solution are expressed in harmonic numbers by
\[
 \eta_n=\begin{cases}4(H_{2n}-H_n),&F_0,\\
 3(H_{3n}-H_n),&\PP^2,\end{cases}\qquad c_0=1,\quad\eta_0=0.
\]
Here \(H_n=\sum_{j=1}^n j^{-1}\) is a harmonic number, with \(H_0=0\),
whereas \(H=B/M\) is the response. Digamma multiplication gives
\(h_n=\log c-\eta_n\).
Substitute \(z=cv\) into \eqref{eq:m-master}. For \(B\) use the
same logarithmic connection formula with \(u\) replaced by \(z\).
Then \(h_n-\log z=dL-\eta_n\). Integrating each term of \(B\)
in \(L\) gives the area series, with its constant fixed by the
residue at zero in Appendix~\ref{app:mellin}. We obtain
\begin{align}
 m&=L-\frac1d\sum_{n\ge1}\frac{c_n v^n}{n},\label{eq:coefm}\\
 A&=\alpha L^2-\frac{\nu\pi^2}{6}
 -\delta_S\sum_{n\ge1}\frac{c_nv^n}{n}
       \left(dL-\eta_n+\frac1n\right),\label{eq:coefA}\\
 M&=\sum_{n\ge0}c_nv^n,\qquad
 B=\nu\sum_{n\ge0}c_nv^n(dL-\eta_n).
\end{align}
On compact subintervals of \(0<cv<1\) geometric decay dominates
all powers of \(n\), allowing termwise differentiation.
\subsection{A bivariate formula for the Ronkin volume}\label{sec:genkernel}
In the volume kernel \(\rho,\tau\) are auxiliary parameters and
\(\ell=\rho+\tau\). Distinguish them from the modular quantities
\(\tau_E,\ell=-\log q_\tau\) of Section~\ref{sec:arithmetic}.
To generate the logarithms in \eqref{eq:integrals} we differentiate
after subtracting at \(z=1\).

Set \(b=1-a\) and
\(\gamma_j(\rho)=(a+\rho)_j(b+\rho)_j/(1+\rho)_j^2\), so \(\gamma_j(0)=\gamma_j\). For a parameter
\(\rho\) near zero define
\[
 \Phi_\rho(z)=
 (z/c)^\rho\,{}_4F_3\!\left(
 \begin{matrix}1,\rho,a+\rho,b+\rho\\
 1+\rho,1+\rho,1+\rho\end{matrix};z\right).
\]
The \(j\)-th coefficient after the initial power is
\((\rho)_j \gamma_j(\rho)/(1+\rho)_j\). For \(j\ge1\),
\((\rho)_j/(1+\rho)_j=\rho/(\rho+j)\). Since
\(\gamma'_j(0)/\gamma_j=h_0-h_j=\eta_j\), the first two derivatives of
\(\Phi_\rho\) at \(\rho=0\) reproduce \eqref{eq:coefm}--\eqref{eq:coefA}.
In particular,
\begin{equation}\label{eq:frobjet}
 m=-\frac1d\left.\partial_\rho\Phi_\rho\right|_0,\qquad
 A=\frac{\delta_S}{2}\left.\partial_\rho^2\Phi_\rho\right|_0
            -\frac{\nu\pi^2}{6}.
\end{equation}
The Mellin transform fixes the additive constant in \(A\)
so that the period vanishes at the node.

The required endpoint difference is
\begin{align}
 \mathscr D(\rho,\tau;z)
 &=\tau c^{-\ell}\sum_{j,n\ge0}
  \frac{(\rho)_j}{(1+\rho)_j}\gamma_j(\rho)\gamma_n(\tau)
  \frac{z^{j+n+\ell}-1}{j+n+\ell}\label{eq:kerdiff}\\
 &=\mathscr K(\rho,\tau;z)-\mathscr K(\rho,\tau;1),\notag\\
 \mathscr K(\rho,\tau;z)
 &=\frac{\tau}{\ell}(z/c)^\ell
 F^{1:4;3}_{1:3;2}\!\left[
 \begin{matrix}
 \ell:1,\rho,a+\rho,b+\rho\,;\ 1,a+\tau,b+\tau\\
 1+\ell:1+\rho,1+\rho,1+\rho\,;\ 1+\tau,1+\tau
 \end{matrix};z,z\right].\notag
\end{align}
In the Kamp\'e de F\'eriet function the three parameter groups
refer to \(j+n,j,n\). The numerator entries \(1\) cancel \(j!\)
and \(n!\) in the denominator. At \(j=n=0\) the quotient in
\eqref{eq:kerdiff} is continued by \(\log z\) when \(\ell=0\).
This continuation removes the apparent pole at
\((\rho,\tau)=(0,0)\). Indeed \(\gamma_n(\tau)=O((n+1)^{-1})\) locally uniformly
by the gamma ratio estimate. The extra factors
\(O((j+1)^{-1})\) and \(O((j+n)^{-1})\) make the nonconstant
terms normally summable up to the subtracted endpoint.

Differentiating the power series in \(z\) gives
\(\ddp_z\mathscr D=\Phi_\rho\,\ddp_z\Phi_\tau\). By
\eqref{eq:frobjet}, applying \(\partial_\rho\partial_\tau^2\)
to this equation at zero gives \(-2d\,m\,\ddp A/\delta_S\).
The endpoint difference is zero at \(z=1\), so the primitive is unique. In fact, \eqref{eq:schlafli}
changes the right-hand side to \(-4d\,\ddp V/\delta_S\).
This fixes the prefactor as well as the additive constant in the
closed formula.

\begin{proposition}[Closed volume formula]\label[proposition]{prop:closedvolume}
With the kernel in \eqref{eq:kerdiff}, for \(0<z<1\) the conifold-subtracted volume is
\[
 \boxed{\displaystyle
 V=-\frac{\delta_S}{4d}
 \left.\partial_\rho\partial_\tau^2
       \mathscr D(\rho,\tau;z)\right|_{\rho=\tau=0}.}
\]
The remaining primitives follow from \eqref{eq:schlafli}
and \eqref{eq:Psi}, with \(V_{\rm abs}=V_c+V\).
\end{proposition}

\section{The spatial Ronkin function and surface tension}\label{sec:spatial}

\subsection{Jensen's formula and the logarithmic primitives}
\label{sec:pointwise}\label{sec:lauricella}
We return to the curve coordinate \(z=e^{x+i\theta}\) and
the angle \(\theta\). In Section~\ref{sec:master} the same symbols
denote the modulus and the Euler operator. When the torus meets
the curve, only arcs of the root sheets contribute.
Write \(r_j(z)\) for the roots of \(wP_k(z,w)\) and
\(t_+=\max(t,0)\). Each root
contributes \(\max(y,\log|r_j|)\) to the circle average.
The leading coefficient has modulus one and division by \(w\)
subtracts \(y\) once. Thus the circle argument of
Section~\ref{sec:logs} gives
\begin{equation}\label{eq:jensen-point}
 N_k(x,y)=y+\frac{1}{2\pi}\sum_{j=1}^2
 \int_0^{2\pi}\bigl(\log|r_j(e^{x+i\theta})|-y\bigr)_+\dd\theta .
\end{equation}
The roots are specified by
\begin{equation}\label{eq:roots}
 w^2-(k-z-z^{-1})w+1=0\quad(\Fz),\qquad
 w^2-(k-z)w+z^{-1}=0\quad(\PP^2).
\end{equation}
For the primitive on a root sheet use coordinates \(Z,W\)
and set \(Z=-u\). Here \(u\) is a curve coordinate, distinct
from \(1-z\) in Section~\ref{sec:allorders}. Starting on \(u>0\),
define

\begin{align*}
 R_{F_0}(u)^2&=(u^2+ku+1)^2-4u^2, &
 W_{F_0}(u)&=\frac{k+u+u^{-1}+R_{F_0}(u)/u}{2},\\
 R_{\PP^2}(u)^2&=1+\frac{u(k+u)^2}{4}, &
 W_{\PP^2}(u)&=\frac{k+u+2R_{\PP^2}(u)/\sqrt u}{2}.
\end{align*}
Choose the positive square roots on this axis. For \(k>k_c\) the four numbers
$\rho_j$ for $F_0$ are the positive solutions of
$\rho+\rho^{-1}=k\pm2$. The three numbers for $\PP^2$
solve $\rho(k-\rho)^2=4$. In each case
$R(u)=\prod_j(1+u/\rho_j)^{1/2}$.

In \(I_s,J_s\), \(s\) is a complex parameter, distinct from the slope
\(\mathbf{s}\) in \(\sigma_k(\mathbf{s})\). For \(\Re s>0\) define
\begin{equation}\label{eq:lauricella-I}
 I_s(u)=\int_0^u\frac{t^{s-1}}{R(t)}\,\mathrm dt
 =\frac{u^s}{s}F_D^{(r)}\left(s;\tfrac12,\ldots,\tfrac12;
                   s+1;-u/\rho_1,\ldots,-u/\rho_r\right),
 \qquad J_s=\partial_s I_s,
\end{equation}
where $r=4$ or $3$. This equation fixes the convention for the
Lauricella function. Its initial convergent series is
\[
 I_s(u)=\sum_{\mathbf n\ge0}
 \left[\prod_{j=1}^r\frac{(1/2)_{n_j}}{n_j!}
                     (-\rho_j^{-1})^{n_j}\right]
 \frac{u^{s+|\mathbf n|}}{s+|\mathbf n|},
 \qquad |u|<\min_j\rho_j.
\]
Here \(\mathbf n=(n_1,\ldots,n_r)\) has nonnegative integer entries
and \(|\mathbf n|=\sum_j n_j\). Superscripts \([4]\) and \([3]\)
on \(I_s,J_s\) specify the four or three factors in \(R\).
Continue the series from there on a specified root sheet. At $s=0$ use the
finite part $J_0=\lim_{s\to0}(J_s+s^{-2})$. Its first term is
$\tfrac12\log^2u$. Direct differentiation of the quadratic root
equations gives
\[
 \ddp\log W_{F_0}=\frac{u^2-1}{uR_{F_0}(u)}\,\mathrm du,
 \qquad
 \ddp\log W_{\PP^2}=\left(-\frac1{2u}+\frac{k+3u}{4\sqrt u R_{\PP^2}(u)}\right)\dd u.
\]
Since \(\ddp J_s=u^{s-1}\log u\,\ddp u/R(u)\), integration by
parts in \(\log W\,\ddp\log u\) gives the following primitives.

\begin{proposition}[Explicit incomplete logarithmic primitives]\label[proposition]{prop:primitives}
Fix the indicated branches on a simply connected sheet. With
\(J_s\) from \eqref{eq:lauricella-I}, the functions
\begin{align}
 \Phi_{F_0}(u)&=\log u\log W_{F_0}(u)+J_0^{[4]}(u)-J_2^{[4]}(u),\\
 \Phi_{\PP^2}(u)&=\log u\log W_{\PP^2}(u)+\tfrac14\log^2u
             -\tfrac14\bigl(kJ_{1/2}^{[3]}(u)+3J_{3/2}^{[3]}(u)\bigr)
\end{align}
satisfy $\ddp\Phi=\log W\,\mathrm d\log u$.
\end{proposition}

\subsection{A single endpoint and inversion of the slope map}\label{sec:endpoint}
The product of the roots and the Harnack property reduce
the spatial average to one endpoint.
Use the primitives \(\Phi_{F_0},\Phi_{\PP^2}\) of
Section~\ref{sec:lauricella} and continue from \(u>0\) through the
lower half-plane, taking boundary values on the negative axis from
below. Set
\[
 u_\theta=e^{x+i(\theta-\pi)},\qquad
 l(\theta)=\log|W(u_\theta)|,\qquad
 b_*=\begin{cases}|y|,&F_0,\\ \max(y,-x-y),&\PP^2.\end{cases}
\]
On \(0<\theta<\pi\) the branch chosen at \(\pi\) has the larger
modulus. For the square a tie would require \(k-Z-Z^{-1}\in[-2,2]\),
which is impossible there. For the triangle a tie would require
\((k-Z)\sqrt Z\in[-2,2]\). Its imaginary part would force
\(k=e^x(1+2\cos\theta)\), and the real part would then have modulus
\(2e^{3x/2}\cos(\theta/2)>2\). Indeed \(e^x>1\) and
\(4e^{3x}\cos^2(\theta/2)=e^{2x}(k+e^x)>4\).
The Harnack property excludes two distinct interior angles with the
same \(l\), since their conjugates would give four preimages.
The real endpoint values give \(l(\pi)>l(0)\). For the square
this follows from \(k+2\cosh x>|k-2\cosh x|\).
For the triangle use \(|W|\le k+e^x+e^{-x}/|W|\), with
equality at \(\theta=\pi\) only. Thus \(l\) is increasing.
The smaller logarithmic modulus is \(-l\) or \(-x-l\). The two
Jensen maxima reduce to a single \(\max\{b_*,l(\theta)\}\).

Define \(\theta_*=0\) if \(b_*\le l(0)\), \(\theta_*=\pi\) if
\(b_*\ge l(\pi)\), and otherwise take the unique angle with
\(l(\theta_*)=b_*\). Pairing conjugate arcs in
\eqref{eq:jensen-point} reduces the average to
\[
 \pi N_k=b_*\theta_*+\int_{\theta_*}^{\pi}l(\theta)\,\ddp\theta.
\]
In the second term \(\ddp\log u_\theta=i\,\ddp\theta\), so the
integrand equals \(\partial_\theta\Im\Phi(u_\theta)\).
Normalise \(\Im\Phi(e^x)=0\) at the upper endpoint. Writing
\(N_y=\partial_yN_k\) and \(\operatorname{sgn}\) for the sign
function gives
\begin{equation}\label{eq:onedpoint}
 N_k(x,y)=\frac{b_*\theta_*-\Im\Phi(u_{\theta_*})}{\pi},\qquad
 N_y=\frac{\theta_*}{\pi}
 \begin{cases}\operatorname{sgn} y,&F_0,\\
 \operatorname{sgn}(2y+x),&\PP^2.\end{cases}
\end{equation}
At a moving endpoint the boundary terms cancel since
\(l(\theta_*)=b_*\). A fixed endpoint contributes no derivative.
On the symmetry axes take continuous limits.

For an interior endpoint put \(c_*=\cos\theta_*\) and
\(r=e^x,\ s=e^y\). We now use \(s\) for a radius and
\(\mathbf{s}=(p,q)\) for the slope. In the square case put
\(a_\pm=r\pm r^{-1}\), \(b_\pm=s\pm s^{-1}\).
Eliminating the phase of \(W\) between the real and imaginary
parts of \eqref{eq:roots} gives
\[
 b_-^2(k-a_+c_*)^2+b_+^2a_-^2(1-c_*^2)=b_+^2b_-^2.
\]
For the triangle put \(t_*=(rs)^{-1}\). Multiplication of
\(W+1/(ZW)=k-Z\) by \(e^{i\theta_*/2}\) before eliminating
the phase gives
\[
 \begin{aligned}
 &(s-t_*)^2(1+c_*)(k+r-2rc_*)^2\\
 &\quad +(s+t_*)^2(1-c_*)(k-r-2rc_*)^2
       =2(s^2-t_*^2)^2 .
 \end{aligned}
\]
The modulus condition \(l(\theta_*)=b_*\) selects the root
in \((-1,1)\), with degenerate cases taken by continuity.

\paragraph{Recovering the field from the slope.}
Write \((p,q)=\nabla N_k\) with \(p,q>0,\ p+q<1\).
Since \(q>0\), \eqref{eq:onedpoint} gives \(b_*=y\) and
\(\theta_*=\pi q\). In the \(x\)-derivative the endpoint
terms cancel as well. At fixed \(\theta\),
\(\partial_x\Phi(u_\theta)=\log W(u_\theta)\), so
\(\pi p=-\arg W(u_{\theta_*})\), with the argument continued
from \(0\) at \(\theta=\pi\). Thus on the upper \(Z\)-sheet
\((\arg Z,\arg W)=(b_q,-a_p)\) for \(a_p=\pi p,\ b_q=\pi q\),
as in \cite[Eq.~(15)]{KOshapes}.

For the square the two parts of the curve equation give
\(\cosh x\cos b_q+\cosh y\cos a_p=k/2\) and
\(\sinh x\sin b_q=\sinh y\sin a_p\).
Squaring the latter and using the former to eliminate one variable
gives, with \(K_0=k/2,\ D_0=\cos^2 a_p-\cos^2 b_q\) and
\(H_0=(D_0^2+K_0^2\sin^2 a_p\sin^2 b_q)^{1/2}\),
\begin{align*}
 \cosh x&=(\cos a_p H_0-K_0\cos b_q\sin^2 a_p)/D_0,\\
 \cosh y&=(K_0\cos a_p\sin^2 b_q-\cos b_q H_0)/D_0 .
\end{align*}
Choose \(x,y\ge0\). On \(p=q\) the common value is
\(x=y=\arcosh(k/(4\cos\pi p))\).

For the triangle use the same \(r,s,t_*\) and put \(S_0=\sin(a_p+b_q)\),
\(U_0=\sin(2a_p-b_q)\) and \(V_0=\sin(2b_q-a_p)\).
The imaginary parts after rotations by \(a_p\) and \(-b_q\) give
\(r=(k\sin a_p-t_*U_0)/S_0\) and \(s=(k\sin b_q-t_*V_0)/S_0\).
The identity \(rst_*=1\) therefore gives
\[
 t_*(k\sin a_p-t_*U_0)(k\sin b_q-t_*V_0)=S_0^2 .
\]
We need \(r,s>t_*\) by \eqref{eq:onedpoint} and its image
under \(x\leftrightarrow y\). Select the positive root satisfying
these inequalities and the prescribed arguments. Strict convexity
in the liquid gives uniqueness. Then \(x=\log r,\ y=\log s\).
On a symmetry axis take the continuous limit. If \(p=0\) and
\(0<q<1\), then \(W=s>0\), \(\arg Z=\pi q\). For the square
\(x=0\) and \(y=\arcosh(k/2-\cos\pi q)\). For the triangle the
imaginary part gives \(r=t_*=s^{-1/2}\), so the real part gives
\[
 k=s+2s^{-1/2}\cos(\pi q),\qquad s>1,\qquad x=-y/2 .
\]
The right-hand side increases from \(1+2\cos(\pi q)<k\) to infinity.
For \(q=0\) exchange the two coordinates.
In \(\sigma_k=px+qy-N_k\) the term \(qy\) cancels
\(b_*\theta_*/\pi\). The product \(\log u\log W\) in \(\Phi\)
cancels \(px\), leaving the following expressions.

\begin{proposition}[Explicit tension, cf.~{\cite[Eq.~(15)]{KOshapes}}]\label[proposition]{prop:invsig}
At the preceding inverse fields put \(u=e^{x+i(b_q-\pi)}\). In either
family \eqref{eq:onedpoint} gives \(\sigma_k=px+\Im\Phi(u)/\pi\). More explicitly,
\begin{align*}
 \sigma_{F_0,k}&=(q-1)y+\pi^{-1}\Im(J^{[4]}_0-J^{[4]}_2),\\
 \sigma_{\PP^2,k}&=(q-1)(y+x/2)
       -(4\pi)^{-1}\Im\big(kJ^{[3]}_{1/2}+3J^{[3]}_{3/2}\big).
\end{align*}
The arguments of the \(J\)'s are \(u\). The square extends by replacing
\(p,q\) by their absolute values. For the triangle permute
\[
 (\lambda_1,\lambda_2,\lambda_3)=
 \tfrac13(1+2p-q,1-p+2q,1-p-q)
\]
so that the smallest coordinate is last. Evaluate at
\((\lambda_1-\lambda_3,\lambda_2-\lambda_3)\) in that order.
A tie for the minimum uses the axis limit above.
The centre has value \(-m\), the boundary has value zero and the
extended convex function is \(+\infty\) outside \(\Delta\).
\end{proposition}

\begin{figure}[htbp]\centering
\includegraphics[width=.91\linewidth]{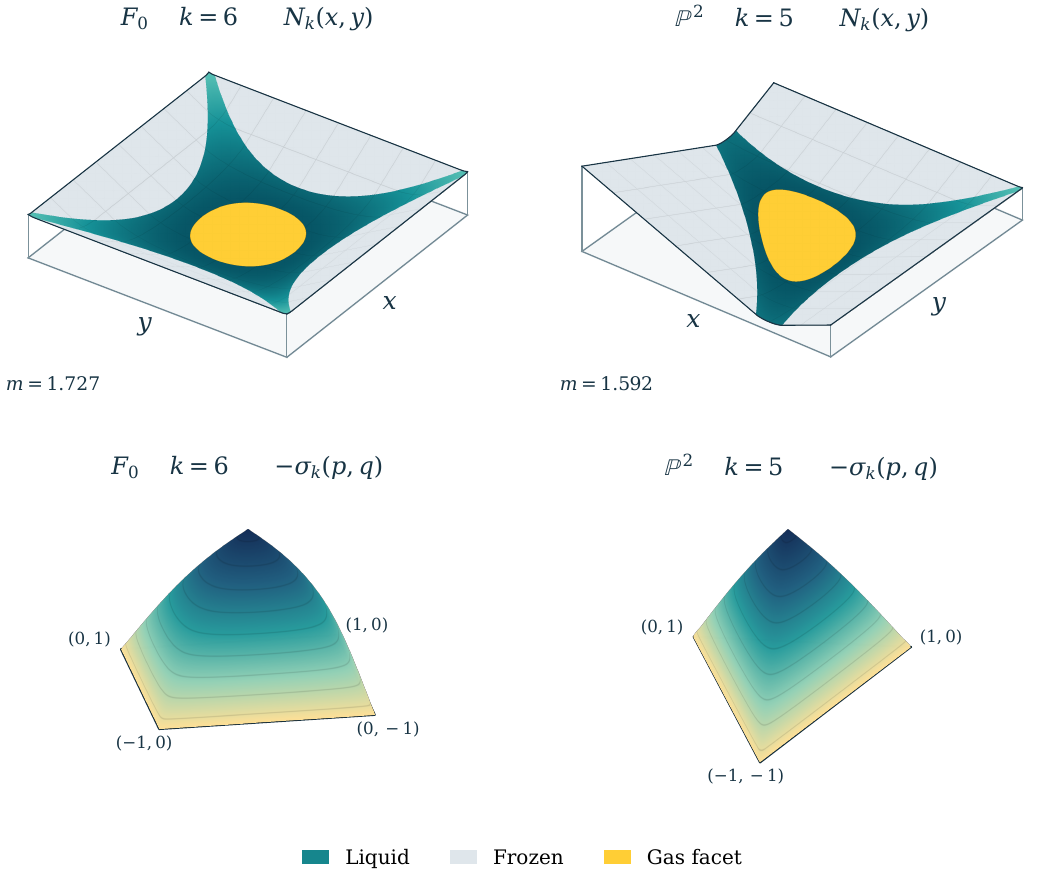}
\caption{Generic profiles on \([-3.7,3.7]^2\) and the corresponding
negative surface tensions. Yellow in the upper row marks the gas
facet in both families. The lower row shows \(-\sigma_k\) over the
slope polygons. Its summit lies at zero slope and has height \(m\).
The colour bands there indicate height.}

\label{fig:generic}\end{figure}

\FloatBarrier
\Needspace{13\baselineskip}
\section{The conifold and the critical profiles}\label{sec:general-endpoints}

\subsection{Nodal birth of the facet}
We return to \(u=1-(k_c/k)^d\), the conifold parameter.
The opening of the facet is controlled by the positive definite
Hessian \(H_Q\) of \(Q(e^x,e^y)\) at its minimum.
The subscript distinguishes this matrix from the scalar \(H=B/M\).
In Morse coordinates
\(Q-k_c=|\xi|^2/2\) the inverse Jacobian there is
\(1/\sqrt{\det H_Q}\). Its linear part integrates to zero
on \(|\xi|^2<2(k-k_c)\), so
\begin{equation}\label{eq:morse}
 A(k)=\frac{2\pi}{\sqrt{\det H_Q}}(k-k_c)+O((k-k_c)^2).
\end{equation}
For \eqref{eq:F-hole} and \eqref{eq:P-hole} the Hessians are
\(2I_2\) and \(\left(\begin{smallmatrix}2&1\\1&2\end{smallmatrix}\right)\).
The leading terms in \eqref{eq:A-con-series} and
\eqref{eq:m-con-series} are \(A=Cu/d+O(u^2)\) and
\(m-m_c=u\sin(\pi a)(1+\log(c/u))/(d\pi)+O(u^2|\log u|)\).
Eliminating \(u\) gives
\begin{equation}\label{eq:area-nodal-height}
 m-m_c=\frac{A}{4\pi^2}\left(\log\frac{\Lambda_A}{A}+1\right)
      +O(A^2|\log A|),\qquad
 \Lambda_A=\begin{cases}
 32\pi,&F_0,\\
 18\sqrt3\,\pi,&\PP^2.
 \end{cases}
\end{equation}
Integrate \eqref{eq:area-nodal-height} in \(A\) and use
\eqref{eq:integrals} and \eqref{eq:schlafli}. The term \(m_cA\)
in \(2V\) cancels the linear term of \(mA\), giving
\begin{align}
 2V&=m_c A+\frac{A^2}{8\pi^2}
       \left(\log\frac{\Lambda_A}{A}+\frac32\right)
       +O(A^3|\log A|),\label{eq:conV}\\
 \calF&=\frac{A^2}{8\pi^2}
       \left(\log\frac{\Lambda_A}{A}+\frac12\right)
       +O(A^3|\log A|).\label{eq:conF}
\end{align}
In \(\Psi=2\calF-mA\) even the quadratic logarithm cancels,
leaving \(-m_cA-A^2/(8\pi^2)+O(A^3|\log A|)\).
\subsection{Critical profiles and the volume constants}\label{sec:critical-tension}
At the node both pencils factor on monomial covers. The square
reduces to the domino \(1+Z+W-ZW\) with Ronkin function \(N_D\),
and the triangle to the honeycomb \(1+Z+W\) with Ronkin function \(N_H\).
The model labels \(H,D\) in subscripts are distinct from
the response \(H=B/M\) and area \(D=|\Delta|\).
We give the dilogarithm formulas in field coordinates, following
Maillot~\cite[Prop.~7.3.1]{Maillot} and Vandervelde~\cite[Thm.~6]{Vandervelde}.

\paragraph{The two elementary profiles.}
Put \(r=e^x,\ s=e^y\) and let \(\epsilon=0,1\) for \(H,D\),
respectively. The scalar \(s\) here is a radius. Below,
\(\mathbf{s}=(s_1,s_2)\) denotes a slope. At \(Z=r e^{i\theta}\) the Jensen average in \(W\)
is the larger of \(\log|1+Z|\) and \(y+\log|1-\epsilon Z|\).
On \([0,\pi]\) the first term decreases and the second is
nondecreasing. Equating their exponentials and squaring gives
the endpoint of the first arc,
\[
 \theta_\epsilon=\arccos\left[
 \frac{s^2(1+\epsilon r^2)-1-r^2}{2r(1+\epsilon s^2)}
 \right]_{-1}^{1},\qquad
 \xi_\epsilon=e^{-|x|+i\theta_\epsilon},
\]
where \([v]_{-1}^{1}=\min(1,\max(-1,v))\).
Write \(x_+=\max(x,0)\). Since
\(\log|1\pm Z|=x_++\log|1\pm e^{-|x|+i\theta}|\), both arcs
can be integrated in the closed unit disc. Indeed
\(\Li_2(w)=\sum_{n\ge1}w^n/n^2\) satisfies
\(\partial_\theta\Im\Li_2(w)=-\log|1-w|\) for
\(w=\pm e^{-|x|+i\theta}\) on the open arc. Pairing the conjugate
arcs gives
\begin{align}
 \pi N_H(x,y)&=\theta_0 x_++(\pi-\theta_0)y
                       -\Im\Li_2(-\xi_0),\label{eq:NH-dilog}\\
 \pi N_D(x,y)&=\pi x_++(\pi-\theta_1)y
            +\Im\bigl[\Li_2(\xi_1)-\Li_2(-\xi_1)\bigr].\label{eq:ND-dilog}
\end{align}
Equivalently, use the Bloch--Wigner function
\(\mathcal D(w)=\Im\Li_2(w)+\log|w|\arg(1-w)\)
with the principal argument and continuous endpoint values.
At zero field \(\theta_0=2\pi/3\) and \(\theta_1=\pi/2\), so
\(\pi N_H(0,0)=\mathcal D(e^{i\pi/3})\) and
\(\pi N_D(0,0)=2G\).

\paragraph{Square.}
Put \(D_0(u,v)=1+u+v-uv\), with Newton square \([0,1]^2\),
and \(\sigma_D=N_D^*\). Set \(z=uv,\ w=-u/v\).
Expanding \(D_0(u,v)D_0(-u,-v)=-uv\,P_{\Fz,4}(z,w)\)
and averaging the logarithm on this degree-two cover gives
\begin{equation}\label{eq:F-criticalN}
 N_{\Fz,4}(X,Y)=
 2N_D\left(\frac{X+Y}{2},\frac{X-Y}{2}\right)-X.
\end{equation}
Consequently, for \(\mathbf{s}=(s_1,s_2)\in\Delta_{\Fz}\),
\begin{equation}\label{eq:F-criticalsigma}
 \sigma_{\Fz,4}(\mathbf{s})=2\sigma_D(p,q),\qquad
 p=\frac{1+s_1+s_2}{2},\quad
 q=\frac{1+s_1-s_2}{2}.
\end{equation}
Write \(\Lambda(t)=-\int_0^t\log|2\sin u|\,\dd u\)
for the Lobachevsky function. In the four domino frequencies
\(v,p-v,q-v,1-p-q+v\), \(v\) now denotes a probability.
In \(D_0(u,v)\) it was a curve coordinate. For the
entropy-maximising measure the opposite pairs satisfy the sine
relation of Cohn, Kenyon and Propp~\cite[Eqs.~(1.2)--(1.7)]{CKP},
\[
 \sin(\pi v)\sin(\pi(1-p-q+v))
 =\sin(\pi(p-v))\sin(\pi(q-v)).
\]
Equivalently \(\cos(\pi(p+q-2v))=\cos(\pi p)\cos(\pi q)\).
For \(0<p,q<1\) the left side increases strictly on
\([\max(0,p+q-1),\min(p,q)]\) from \(\cos(\pi(p+q))\)
to \(\cos(\pi(p-q))\). The right side is their mean. Substituting
the unique solution into the entropy formula gives
\begin{equation}\label{eq:domino-tension}
 \sigma_D(p,q)=-\frac1\pi
  \bigl[\Lambda(\alpha_1)+\Lambda(\alpha_2)
       +\Lambda(\alpha_3)+\Lambda(\alpha_4)\bigr],
\end{equation}
where, for \(a_0=\pi p\), \(b_0=\pi q\) and
\(c_0=\arccos(\cos a_0\cos b_0)\),
\[
 \alpha_1=\frac{a_0+b_0-c_0}{2},\quad
 \alpha_2=\frac{a_0-b_0+c_0}{2},\quad
 \alpha_3=\frac{-a_0+b_0+c_0}{2},\quad
 \alpha_4=\pi-\frac{a_0+b_0+c_0}{2}.
\]
\paragraph{Triangle.}
For the honeycomb the surface tension is
\[
 \sigma_H(p,q)
 =-\frac1\pi\bigl[\Lambda(\pi p)+\Lambda(\pi q)
                          +\Lambda(\pi(1-p-q))\bigr],
 \quad p,q\geq0,\quad p+q\leq1.
\]
The angles opposite \(e^X,e^Y\) in a triangle of sides
\(e^X,e^Y,1\) are \(\pi p,\pi q\)~\cite{KOS}. The sine law gives
\(\nabla\sigma_H=(X,Y)\) and the vertex values fix the constant.
By \eqref{eq:Hesse-cover} and Legendre duality,
\begin{align}
 N_{\PP^2,3}(X,Y)
 &=3N_H\left(\frac{2X+Y}{3},\frac{X+2Y}{3}\right)-(X+Y),
 \label{eq:P-criticalN}\\
 \sigma_{\PP^2,3}(\mathbf{s})&=3\sigma_H(p,q),\label{eq:P-criticalsigma}\\
 p&=\frac{2s_1-s_2+1}{3},\qquad
 q=\frac{-s_1+2s_2+1}{3},\qquad
 1-p-q=\frac{1-s_1-s_2}{3}.\notag
\end{align}
The maps in \eqref{eq:F-criticalN} and \eqref{eq:P-criticalN}
have absolute determinants \(1/2,1/3\). The affine terms cancel
against the support functions. Including the height factors gives
\(V_c=4V_D,9V_H\), respectively. Use Appendix~\ref{app:critical}
and \(3V_c=\pi^2 U_c\) from \eqref{eq:action}.

\begin{proposition}[Conifold volumes]\label[proposition]{prop:critical}
In \eqref{eq:dictionary-volumes}, with \(\zeta(3)=\sum_{n\ge1}n^{-3}\),
\begin{align}
 F_0:\quad &V_c=\tfrac72\zeta(3),&
 U_c&=\tfrac{21}{2\pi^2}\zeta(3),\label{eq:F-volcrit}\\
 \PP^2:\quad &V_c=\tfrac94\zeta(3),&
 U_c&=\tfrac{27}{4\pi^2}\zeta(3).\label{eq:P-volcrit}
\end{align}
\end{proposition}
\begin{figure}[!htbp]\centering
\includegraphics[width=.86\linewidth]{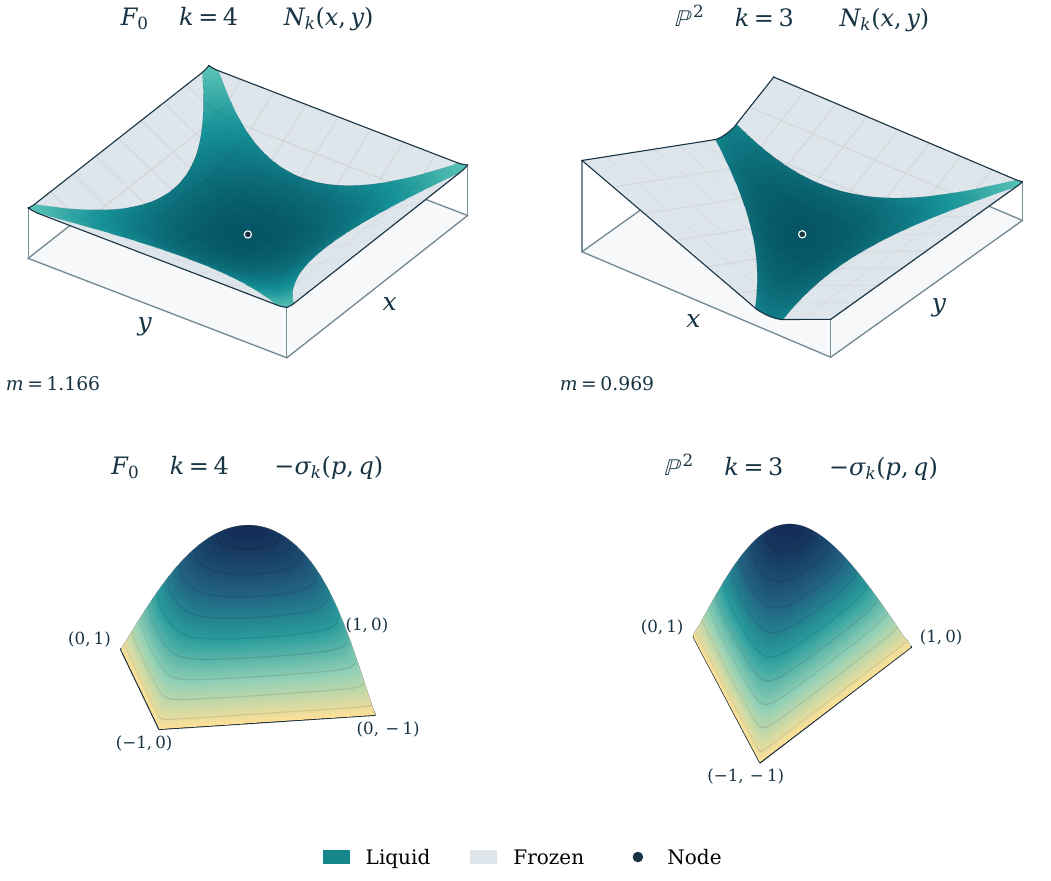}
\caption{At the node the facet shrinks to a point on each Ronkin
graph over \([-3,3]^2\). Below, \(-\sigma_k\) has a smooth maximum
at the origin. Compare Fig.~\ref{fig:generic}.}

\label{fig:nodal}\end{figure}

\FloatBarrier\section{The tropical geometry of the observables}\label{sec:tropical}
\subsection{A pair of dual polyhedra}
We divide fields and heights by \(L=\log k\) and write \(X=x/L\)
in vector notation. For the Newton polygon \(\Delta\) we distinguish its polar
\(\Delta^\circ\), the limiting facet, from its interior
\(\operatorname{int}\Delta\).

\begin{figure}[htbp]
\centering\includegraphics[width=.96\linewidth]{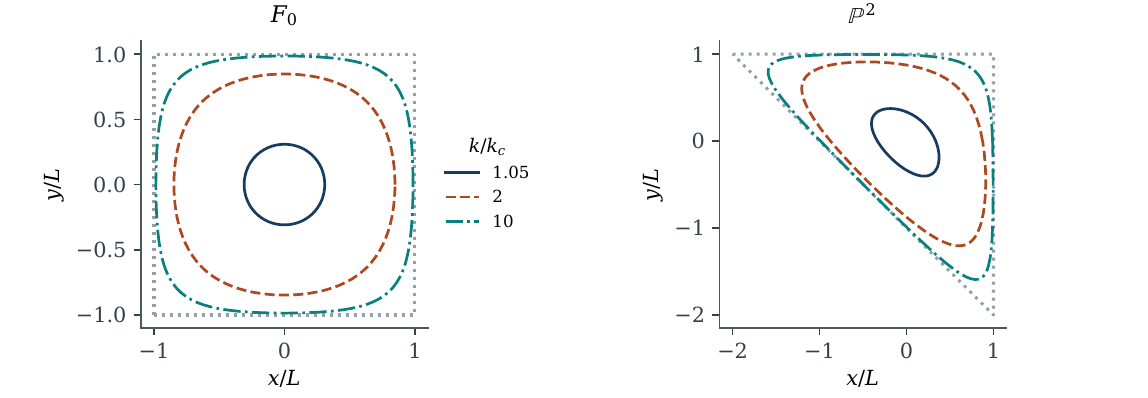}
\caption{The real ovals at three values of \(k/k_c\) in coordinates
rescaled by \(L=\log k\). The dotted limits are the polars of the
Newton polygons in Fig.~\ref{fig:bg-polygons}.}\label{fig:holes}
\end{figure}

Let \(b_\Delta\) be the number of vertices and take \(k>k_c\). The positive
level equation for the ovals in Fig.~\ref{fig:holes} implies
\[
 e^{h_\Delta(x)}\le Q(e^x)\le b_\Delta e^{h_\Delta(x)},\qquad
 (L-\log b_\Delta)\Delta^\circ\subseteq\overline{\calH}_k
          \subseteq L\Delta^\circ .
\]
At the level of heights, the vertex supporting planes and the central
supporting plane bound \(N\) from below. The triangle inequality
bounds it from above. In particular
\[
 \max\{m,h_\Delta(x)\}\le N_k(x)\le
 \max\{L,h_\Delta(x)\}+\log(1+b_\Delta).
\]
Since \(m=L+O(k^{-d})\), these inequalities give a Hausdorff limit
and a uniform height limit,
\begin{equation}\label{eq:tropical-limits}
 L^{-1}\overline{\calH}_k\longrightarrow\Delta^\circ,\qquad
 L^{-1}N_k(LX)\longrightarrow\max(1,h_\Delta(X)).
\end{equation}

\begin{figure}[!htbp]
\centering
\includegraphics[width=.92\linewidth]{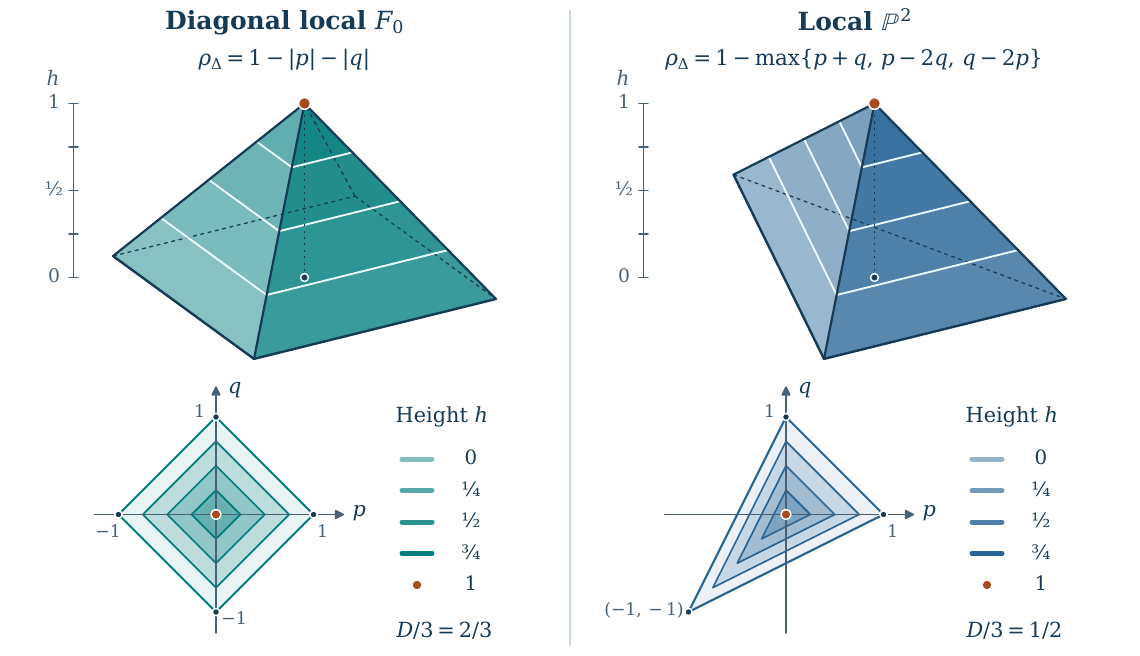}
\caption{Limit of \(-\sigma_k/L\) in slope coordinates, given by \eqref{eq:tent}.
Dashed lines mark hidden edges. Sections at heights
\(h=0,1/4,1/2,3/4,1\) enclose areas \(D(1-h)^2\), giving
integrals \(2/3\) and \(1/2\).}
\label{fig:tensiontents}
\end{figure}

For a slope \(\mathbf{s}=(p,q)\) let
\(\|\mathbf{s}\|_\Delta=\inf\{t\ge0:\mathbf{s}\in t\Delta\}\). This is the gauge
of \(\Delta\), which need not be symmetric. In \eqref{eq:pressure}
put \(x=LX\) and divide by \(L\). By \eqref{eq:tropical-limits}
the limiting maximand is \(\mathbf{s}\cdot X-\max(1,h_\Delta(X))\).
At fixed \(h_\Delta(X)=t\ge0\) the largest value of \(\mathbf{s}\cdot X\)
is \(t\|\mathbf{s}\|_\Delta\), by polarity. For \(\mathbf{s}\in\Delta\) the maximum
over \(t\) is attained at \(t=1\), so
\begin{equation}\label{eq:tent}
 \lim_{L\to\infty}\frac{-\sigma_k(\mathbf{s})}L
  =\rho_\Delta(\mathbf{s}),\qquad \rho_\Delta(\mathbf{s})=1-\|\mathbf{s}\|_\Delta .
\end{equation}
The same uniform bound holds for the transforms.
The superlevel set at height \(0\le h\le1\) in
Fig.~\ref{fig:tensiontents} is \((1-h)\Delta\).
Integrating its area gives
\(\int_\Delta\rho_\Delta\,\dd^2\mathbf{s}=D/3\), the coefficient
of \(L\) in \(U\).

\FloatBarrier
\subsection{Finite contributions from the corners}
The volume constant comes from the honeycomb limit at each rounded corner of \(L\Delta^\circ\).

Join the origin to successive boundary vertices \(v_1,v_2\) of
\(\Delta\). On each resulting triangle \(|\det(v_1,v_2)|=1\).
Let \(X_*\) solve \(v_i\cdot X_*=1\), \(i=1,2\). Translate
\(x=LX_*+y\), divide \(P_k\) by \(k\), and use the monomial
coordinates given by \(v_1,v_2\). The remaining monomials decay exponentially on compact sets,
leaving \(1-Z-W\), the honeycomb polynomial up to a phase shift.

\begin{figure}[!htbp]
\centering
\includegraphics[width=.795\linewidth]{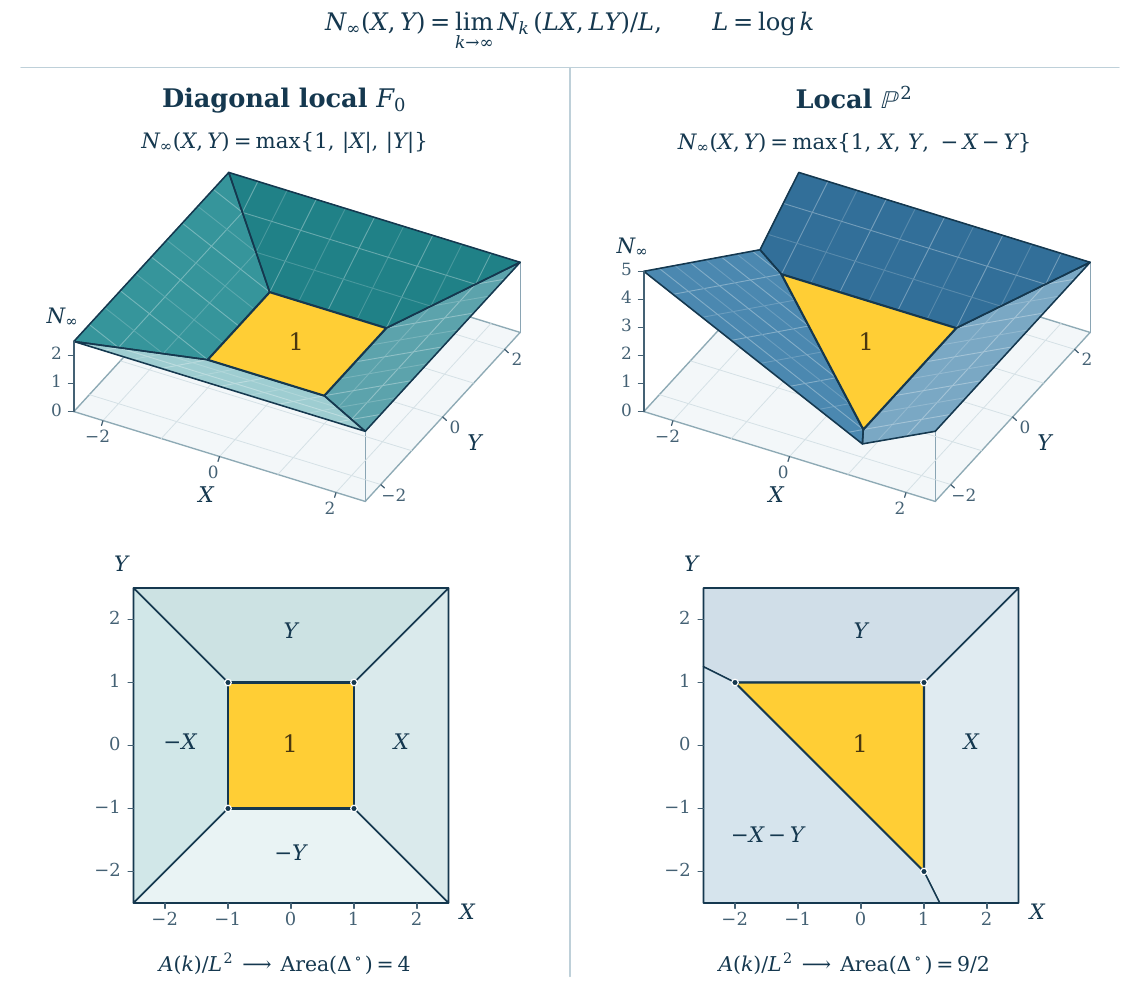}
\caption{Tropical Ronkin graphs in the fields \(X=x/L,\ Y=y/L\)
of \eqref{eq:tropical-limits}. The lower panels show the affine
pieces and the central facets of areas \(4\) and \(9/2\).}
\label{fig:tropical-ronkin}
\end{figure}

For a slope in the interior of this triangle, the maximum of
the three limiting planes minus the slope's linear form is coercive.
The vertex and central bounds thus keep the maximiser in a compact
set after translation. On this set \(N_k(LX_*+y)-L\) converges
uniformly to the honeycomb profile by continuity in the
coefficients~\cite{BoydContinuity}. In barycentric coordinates
\(\mathbf{s}=\rho_1v_1+\rho_2v_2\), \(\rho_0=1-\rho_1-\rho_2\),
the translation contributes \(L(\mathbf{s}\cdot X_*-1)=-L\rho_0\).
Legendre duality therefore gives
\begin{equation}\label{eq:trop-sigma}
 \sigma_k(\mathbf{s})=-L\rho_0(\mathbf{s})
 -\frac1\pi\sum_{i=0}^2\Lambda(\pi\rho_i(\mathbf{s}))+o(1).
\end{equation}
Here \(\rho_0=\rho_\Delta(\mathbf{s})\). The height bounds control
\(\sigma_k+L\rho_\Delta\) uniformly and the edges have zero area.
By dominated convergence each of the \(2D\) triangles contributes
\(3\zeta(3)/(4\pi^2)\) to the constant term of \(U\)
(Appendix~\ref{app:critical}). With the area constant of
Appendix~\ref{app:mellin}, \(3V_{\rm abs}=\pi^2U+mA\) gives
\begin{align}
 U&=\frac{D}{3}L+\frac{3D}{2\pi^2}\zeta(3)+o(1),
 \label{eq:trop-U}\\
 V_{\rm abs}&=\frac{\alpha}{3}L^3+\frac D2\zeta(3)+o(1),\qquad
 A=\alpha L^2-\frac{\pi^2D}3+O(Lk^{-d}).\label{eq:polyvolume}
\end{align}
The linear terms in \(\pi^2U+mA\) cancel. Hence
\(\calF=mA-2(V_{\rm abs}-V_c)\) has the expansion
\[
 \calF=\frac{\alpha}{3}L^3-\frac{\pi^2D}{3}L
           +2V_c-D\zeta(3)+o(1).
\]
In Fig.~\ref{fig:tropical-ronkin} the unit-height facet meets four
planes for \(F_0\) and three for \(\PP^2\). Its projected area
\(\alpha\) fixes the leading terms of \(A\) and \(V_{\rm abs}\)
in \eqref{eq:polyvolume}.

\FloatBarrier

\subsection{The inverse mirror map and the oval in flat coordinates}
Here \(q=e^{-t}=e^{-d m}\) is the exponentiated flat coordinate.
In \((p,q)\) it denoted a slope component. With \(v=k^{-d}\),
exponentiating \eqref{eq:coefm} gives
\[
 q=v\exp\!\left(\sum_{j\geq 1}\frac{c^j\gamma_j}{j}v^j\right).
\]
Since \(q'(0)=1\), the inverse is analytic and
\(v=q-c_1q^2+O(q^3)\). In \(A-\alpha m^2\) the terms
linear in \(L\) cancel by \(2\alpha=d\nu\).
Substitution in \eqref{eq:coefA} gives
\begin{align}
 A_{\Fz}(m)
 &=4m^2-\frac{2\pi^2}{3}
       +8q+18q^2+O(q^3),
 \label{eq:F-flat-A}\\
 A_{\PP^2}(m)
 &=\frac92m^2-\frac{\pi^2}{2}
       +9q+\frac{135}{4}q^2+O(q^3).\label{eq:P-flat-A}
\end{align}
\begingroup
\setlength{\abovedisplayskip}{7pt plus 2pt minus 2pt}
\setlength{\belowdisplayskip}{7pt plus 2pt minus 2pt}
\setlength{\belowdisplayshortskip}{5pt plus 1pt minus 1pt}
\section{Modularity, arithmetic and special functions}\label{sec:arithmetic}
The ratio \(H=\ddp A/\ddp m\) supplies a coordinate in which the
two periods admit convergent series on the whole open path.
The same Dirichlet characters that occur at the node in
\eqref{eq:nodalheights} determine the coefficients of both series.

\subsection{Elliptic curves and four-dimensional Seiberg--Witten periods}\label{sec:ellipticcurves}
We use \(z,w\) as Laurent coordinates and \(X,Y\) as Weierstrass
coordinates, distinct from the rescaled fields in Section~\ref{sec:tropical}.
Put \(X=-zw\) and \(Y=zw(w\partial_w P_k-z\partial_z P_k)\).
Differentiating \(P_k=0\) along either curve in \eqref{eq:curves} gives
\(\ddp X/Y=-\ddp z/(zw\,\partial_w P_k)=\omega_k\).
The sum \(z+w\) is \(-kX/(1-X)\) for the square and \(k+1/X\)
for the triangle. Since \((z-w)^2=(z+w)^2+4X\), we obtain
\begin{equation}\label{eq:elliptic-models}
 \begin{aligned}
 E_{F_0,k}\colon\quad &Y^2=4X^3+(k^2-8)X^2+4X,
     &\qquad Y&=(1-X)(z-w),\\
 E_{\PP^2,k}\colon\quad &Y^2=4X^3+(kX+1)^2,
     &Y&=-X(z-w).
 \end{aligned}
\end{equation}
The sum and difference recover \(z,w\) rationally. The cubics in
\(X\) have discriminants \(16k^2(k^2-16)\) and \(16(k^3-27)\).
For \(k>k_c\) their smooth projective models, with origin at infinity,
are the compactified mirror curves with primitive period ratio \(\tau_E\).

\paragraph{The square and pure \(SU(2)\) theory.}
We compare the first cubic in \eqref{eq:elliptic-models} with pure
four-dimensional \(\mathcal N=2\) \(SU(2)\) Yang--Mills theory.
The adjoint scalar \(\Phi\) defines the Coulomb modulus
\(u_{\rm SW}=\langle\operatorname{Tr}\Phi^2\rangle\), distinct from
\(u=1-16/k^2\). For \(\Lambda=1\) the Seiberg--Witten curve and its
meromorphic differential are~\cite[\S6]{SW}
\[
 y_{\rm SW}^2=(x_{\rm SW}^2-1)(x_{\rm SW}-u_{\rm SW}),\qquad
 \lambda_{\rm SW}=\frac{\sqrt2}{2\pi}(x_{\rm SW}-u_{\rm SW})
                       \frac{\ddp x_{\rm SW}}{y_{\rm SW}} .
\]
The residues vanish. At fixed \(x_{\rm SW}\) the variation
\(\omega_{\rm SW}:=\partial_{u_{\rm SW}}\lambda_{\rm SW}
=-\tfrac{\sqrt2}{4\pi}\,\ddp x_{\rm SW}/y_{\rm SW}\) is holomorphic.

For \(u_{\rm SW}>1\) take cycles \(\gamma_e^{\rm SW},\gamma_m^{\rm SW}\)
around the cuts \([-1,1]\) and \([1,u_{\rm SW}]\), oriented as
in~\cite[Eqs.~(6.21)--(6.23)]{SW}, with
\(\gamma_e^{\rm SW}\cdot\gamma_m^{\rm SW}=1\).
Transport the cycles locally over the smooth locus of the
\(u_{\rm SW}\)-plane. Here \(a\) denotes the electric period,
whereas in Table~\ref{tab:parameters} it denotes a Gauss parameter.
The two periods and their effective coupling are
\[
 a=\oint_{\gamma_e^{\rm SW}}\lambda_{\rm SW},\qquad
 a_D=\oint_{\gamma_m^{\rm SW}}\lambda_{\rm SW},\qquad
 \tau_{\rm SW}=\frac{\ddp a_D}{\ddp a}
 =\frac{\partial_{u_{\rm SW}}a_D}{\partial_{u_{\rm SW}}a}
 =\frac{\oint_{\gamma_m^{\rm SW}}\omega_{\rm SW}}
        {\oint_{\gamma_e^{\rm SW}}\omega_{\rm SW}} .
\]
The electric and magnetic charges \(n_e,n_m\in\Z\) specify
\(\gamma=n_e\gamma_e^{\rm SW}+n_m\gamma_m^{\rm SW}\) with central charge
\(Z_\gamma=\oint_\gamma\lambda_{\rm SW}=n_e a+n_m a_D\).
Under monodromy the charge row transforms by the inverse of the
matrix acting on the period column, preserving this pairing.

The isogeny below relates \(\omega_{\rm SW}\) to \(\omega_k\) in
\eqref{eq:holomorphic-period}. It therefore compares the derivatives
of \(a,a_D\) with those of the logarithmic periods \(m,A\).
\begin{proposition}[Four-dimensional Seiberg--Witten periods, cf.~{\cite[\S6]{SW}} and {\cite[\S11.1]{SWQCD}}]\label[proposition]{prop:SW4}
For diagonal \(F_0\), take \mbox{\(k>4\)} and set \(u_{\rm SW}=k^2/8-1\).
In the above cycle basis, with \(\Lambda=1\), the periods satisfy
\[
 \partial_{u_{\rm SW}}a=2m'_{F_0}(k),\qquad
 \partial_{u_{\rm SW}}a_D=\frac{i}{2\pi}A'_{F_0}(k).
\]
Here primes denote \(k\)-derivatives. The effective gauge coupling is
\[
 \tau_{\rm SW}=\frac{\ddp a_D}{\ddp a}
   =\frac{\partial_{u_{\rm SW}}a_D}{\partial_{u_{\rm SW}}a}
   =\frac{i}{4\pi}\frac{A'_{F_0}(k)}{m'_{F_0}(k)}
   =\frac{\tau_E}{2}.
\]
\end{proposition}

The degree-two isogeny \(\varphi\) from the square curve
in \eqref{eq:elliptic-models} to the Seiberg--Witten curve is given by
\[
 x_{\rm SW}=-\tfrac12(X+X^{-1}),\qquad
 y_{\rm SW}=\frac{iY}{4\sqrt2}(1-X^{-2}).
\]
Indeed, \(x_{\rm SW}^2-1=(X-X^{-1})^2/4\) and
\(x_{\rm SW}-u_{\rm SW}=-Y^2/(8X^2)\) give the
Seiberg--Witten cubic. The equation \(X^2+2x_{\rm SW}X+1=0\)
gives two preimages of a generic point, and infinity maps to
infinity. Seiberg and Witten~\cite[\S11.1, Eq.~(11.7)]{SWQCD}
describe this degree-two isogeny and give the alternative pure
\(SU(2)\) curve \(\eta^2=\xi^3-u_{\rm SW}\xi^2+\xi/4\) at
\(\Lambda=1\), obtained from the square curve in
\eqref{eq:elliptic-models} by \(\xi=-X/2\) and \(\eta=iY/(4\sqrt2)\).

The holomorphic variation of the differential in~\cite[Eq.~(6.19)]{SW} pulls back to
\[
 \varphi^*\omega_{\rm SW}
 =-\frac{\sqrt2}{4\pi}\,\varphi^*\!\left(\frac{\ddp x_{\rm SW}}{y_{\rm SW}}\right)
 =\frac{1}{\pi i}\frac{\ddp X}{Y}=\frac{\omega_k}{\pi i}.
\]
On the electric and magnetic cuts, substituting
\(x_{\rm SW}=-1+2\sin^2\theta\) and
\(x_{\rm SW}=u_{\rm SW}-(u_{\rm SW}-1)\sin^2\theta\),
respectively, gives
\[
 (\partial_{u_{\rm SW}}a,\partial_{u_{\rm SW}}a_D)
 =\frac4{\pi k}\bigl(\mathbf K(p),i\mathbf K(1-p)\bigr),
 \qquad p=\frac2{u_{\rm SW}+1}=\frac{16}{k^2}.
\]
Comparison with \eqref{eq:oval-F-K} and \eqref{eq:m-master} gives
the stated derivatives. Integration of a nonzero holomorphic
form embeds the integral homology of a smooth elliptic curve in
\(\C\) as a lattice. Hence the pullback and \eqref{eq:electricmagnetic}
give \(\varphi_*\gamma_e=\gamma_e^{\rm SW}\) and
\(\varphi_*\gamma_o=2\gamma_m^{\rm SW}\). The oval covers the
magnetic cycle twice, giving \(\tau_{\rm SW}=\tau_E/2\).
Since \(\ddp u_{\rm SW}/\ddp k=k/4\), the
four-dimensional periods themselves obey
\(\ddp a/\ddp k=k\,m'/2\) and
\(\ddp a_D/\ddp k=i k\,A'/(8\pi)\).
At the conifold \(k=4\), corresponding to the
monopole point \(u_{\rm SW}=1\), both \(A\) and \(a_D\) vanish.

\paragraph{The modular parameter.}
We return to the primitive period ratio \(\tau_E\) of the two
mirror curves. In the modular formulas \(\ell\) is the negative logarithm of
the nome, distinct from the sum in Section~\ref{sec:genkernel}. With
\(\nu=4,3\) from Table~\ref{tab:parameters} put
\begin{equation}\label{eq:tauhat}
 \widehat\tau=\frac{\tau_E}{\nu},\qquad
 q_\tau=e^{2\pi i\widehat\tau},\qquad
 \ell=-\log q_\tau=\frac{H}{\nu}.
\end{equation}
The nome \(q_\tau\) and \(q=e^{-d m}\) are distinct, although
both have leading term \(k^{-d}\) by \eqref{eq:coefm}--\eqref{eq:coefA}.

The symbol \(\eta\) now denotes a function, distinct from the
coordinate \(\eta=iY/(4\sqrt2)\) in the isogeny.
Write \(\eta(\tau)=e^{\pi i\tau/12}\prod_{r\ge1}(1-e^{2\pi ir\tau})\)
for the Dedekind eta function, \(\Im\tau>0\). Inserting the two
Gauss ratios of \eqref{eq:tauE} into the classical inverse maps
\cite[Lemmas~2.2 and~2.3]{SamartTao} gives
\begin{equation}\label{eq:uniformise}
 k_{\Fz}^{\,2}=\frac{\eta(2\widehat\tau)^{24}}
 {\eta(\widehat\tau)^8\eta(4\widehat\tau)^{16}},\qquad
 k_{\PP^2}^{\,3}=27+\left(\frac{\eta(\widehat\tau)}
 {\eta(3\widehat\tau)}\right)^{12}.
\end{equation}
In each case \(k^d\) generates the field of modular functions
for \(\Gamma_0(\nu)\), the subgroup of \(\mathrm{SL}_2(\Z)\)
whose lower left entry is divisible by \(\nu\).
The Laurent curve has period ratio \(\nu\widehat\tau\).

For the arithmetic examples \eqref{eq:reg24}--\eqref{eq:reg20}
we use \(u,v\) as affine coordinates on models over \(\Q\).
In the period formulas \(u=1-z\) and \(v=k^{-d}\).
At \(k=8\) in the square take
\((u,v)=(X+5,Y/2)\). At \(k=\sqrt[3]{32}\) in the triangle,
the change \((u,v)=(1+kX/2,Y)\) is defined over \(\Q(k)\)
and exhibits a model over \(\Q\). The resulting equations are
\[
 E_{24}\colon\ v^2=u^3-u^2-64u+220,\qquad
 E_{20}\colon\ v^2=u^3+u^2-u ,
\]
with LMFDB labels
\href{https://www.lmfdb.org/EllipticCurve/Q/24/a/2}{24.a2}
and \href{https://www.lmfdb.org/EllipticCurve/Q/20/a/3}{20.a3},
respectively.

\subsection{The height and the area as modular series}
With \(z=(k_c/k)^d\), the Wronskian gives the Jacobian of \eqref{eq:uniformise}.
Indeed \(D_k H=2\alpha/[(1-z)M^2]\) by \eqref{eq:Wronskian}.
Using \(2\alpha=d\nu\) and \(D_k z=-d z\), we obtain
\[
 D_k\ell=\frac{d}{(1-z)M^2},\qquad
 q_\tau\partial_{q_\tau}z=z(1-z)M^2 .
\]
Hence \(\partial_\ell(d\,m)=(1-z)M^3=2\alpha/\mathcal Y\).
This fixes the normalisation of the Mahler derivative in the
Yukawa relation of \cite{BHZ2}. The weight-three Eisenstein
series for the two pencils~\cite[Examples~3 and~4]{StienstraVariations} is
\begin{equation}\label{eq:weightthree}
 \frac{2\alpha}{\mathcal Y}
 =1-d^2\sum_{r\ge1}r^2\chi_{-\nu}(r)
                  \frac{q_\tau^r}{1-q_\tau^r}.
\end{equation}
Here \(\chi_{-\nu}\) is the character defined in
Section~\ref{sec:arithheight}. Integration from the tropical cusp
fixes the constant by \(m-\ell/d\to0\). For the area, write
\(\ddp A=\nu\ell\,\ddp m\) and integrate by parts. Since
\(\partial_\ell\Li_2(e^{-r\ell})=r\log(1-e^{-r\ell})\),
each logarithm in the height gives a dilogarithm in the area.
The constant follows from \(A-\nu\ell^2/(2d)\to-\nu\pi^2/6\)
in \eqref{eq:coefA}. Exponential decay justifies both integrations
on \(\ell\geq\ell_0>0\).

\begin{proposition}[Modular series for the two periods, cf.~{\cite{StienstraVariations,Stienstra}}]\label[proposition]{prop:modseries}
For \(k>k_c\),
\begin{align}
 m&=\frac{\ell}{d}-d\sum_{r\ge1}r\chi_{-\nu}(r)
                     \log(1-q_\tau^r),\label{eq:modheight}\\
 A&=\nu\ell m-\frac{\nu}{2d}\ell^2-\frac{\nu\pi^2}{6}
       +d\nu\sum_{r\ge1}\chi_{-\nu}(r)\Li_2(q_\tau^r).
       \label{eq:modarea}
\end{align}
\end{proposition}

\subsection{The Fricke fixed point and complex multiplication}
Interchanging the two Gauss arguments exchanges \(M\) and \(B/C\).
Since \(C=2\pi\sqrt\nu\), this induces the Fricke involution
\begin{equation}\label{eq:fricke}
 z\longmapsto1-z,\qquad
 \widehat\tau\longmapsto-\frac{1}{\nu\widehat\tau},\qquad
 \tau_E\longmapsto-\frac{\nu}{\tau_E}.
\end{equation}
The unique fixed point on this real interval is \(z=u=1/2\).
There \(\tau_E=i\sqrt\nu\), and multiplication by \(\tau_E\)
preserves the lattice \(\Z+\tau_E\Z\) since \(\tau_E^2=-\nu\).
This endomorphism is not an integer multiplication. Thus the
smooth fibre has complex multiplication (CM).

The elliptic invariant \(j\), normalised by \(j(i)=1728\),
classifies the complex elliptic curve up to isomorphism.
To compute it on the primitive lattice, apply
\cite[Lemma~2.4]{SamartTao} at the transformed argument
\(-1/(\nu\widehat\tau)\). By \eqref{eq:fricke} this replaces
\(k^d\) by \(c/(1-z)\). Using \(j(-1/\tau_E)=j(\tau_E)\)
gives the same invariants as the cubics in \eqref{eq:elliptic-models},
\begin{equation}\label{eq:laurentj}
 j_{\Fz}=\frac{(k^4-16k^2+16)^3}{k^2(k^2-16)},\qquad
 j_{\PP^2}=\frac{k^3(k^3-24)^3}{k^3-27}.
\end{equation}
Gauss's second summation formula~\cite[Eq.~15.4.28]{DLMF}
evaluates \(M_{\rm CM}=\phi_a(1/2)\). Together with
\eqref{eq:yukawa} this gives \(B_{\rm CM}=C M_{\rm CM}\),
\(H_{\rm CM}=C\), \(\mathcal Y_{\rm CM}=4\alpha/M_{\rm CM}^3\) and
\begin{equation}\label{eq:CMdata}
 \begin{array}{@{}lccccc@{}}
 \toprule
 S & k_{\rm CM}&\tau_E&\widehat\tau&j(\tau_E)&M_{\rm CM}\\ \midrule
 \Fz&4\sqrt2&2i&i/2&66^3&\Gamma(1/4)^2/(2\pi^{3/2})\\[2pt]
 \PP^2&3\sqrt[3]2&i\sqrt3&i/\sqrt3&54000&
 \sqrt\pi/[\Gamma(2/3)\Gamma(5/6)]\\
 \bottomrule
 \end{array}
\end{equation}

The Hasse--Weil \(L\)-function depends on the twist over \(\Q\).
To specify it, put \(b=k^d\) and use the Weierstrass models
of \cite[\S1, Eqs.~(1.6)--(1.8)]{SamartTao}
\begin{align*}
 \mathscr E_b:\quad Y^2&=X^3+b(b-8)X^2+16b^2X,\\
 \mathscr C_b:\quad Y^2&=X^3-27b^2X^2+216b^3(b-27)X-432b^4(b-27)^2 .
\end{align*}
The square sign change and the cubic cover \eqref{eq:Hesse-cover}
identify the two Mahler measures with the known CM evaluations
\cite[\S1]{SamartTao},
\begin{equation}\label{eq:CMheight}
 m_{\Fz}(4\sqrt2)=L'(\mathscr E_{32},0),\qquad
 m_{\PP^2}(3\sqrt[3]2)=\tfrac32 L'(\mathscr C_{54},0).
\end{equation}
Here the subscripts \(32,54\) are values of \(b\), whereas
the subscripts in \eqref{eq:reg24}--\eqref{eq:reg20} are conductors.
Substituting \(\ell=2\pi/\sqrt\nu\) in \eqref{eq:modarea} now
expresses the companion period in the same normalisation,
\begin{equation}\label{eq:CMarea}
 A_{\rm CM}=C m_{\rm CM}
 -\pi^2\left(\frac{2}{d}+\frac{\nu}{6}\right)
 +d\nu\sum_{r\ge1}\chi_{-\nu}(r)\Li_2(e^{-2\pi r/\sqrt\nu}).
\end{equation}
The areas are approximately \(4.74292750\) and \(2.71285541\),
respectively. Setting \(z=1/2\) in \eqref{eq:A-Meijer} gives the same
values, while \cref{prop:closedvolume} at this argument fixes
\(V_{\rm CM}\).

\section{The flow of the Mahler measure and the oval area}\label{sec:flows}
Vary the interior coefficient \(k\) with the boundary coefficients
fixed. The Mahler flow of \cite[Eq.~(3.4)]{BHZ1} measures how fast
the facet rises. Its boundary moves outwards at the same time.
The area flow measures the resulting change in the size of the facet. We use
\(L=\log k\) for both, so that equal increments of \(L\)
multiply \(k\) by the same factor. The rates \(M=\partial_Lm=k m'\)
and \(B=\partial_L A=k A'\) are taken in \(L\), while primes refer
to \(k\). Specifying
both rates and the initial fibre determines the full trajectory,
\begin{equation}\label{eq:flow-integrals}
 m(k)=m_c+\int_{k_c}^k M(s)\,\frac{\ddp s}{s},\qquad
 A(k)=\int_{k_c}^k B(s)\,\frac{\ddp s}{s}.
\end{equation}
By \eqref{eq:m-con-series} the logarithmic singularity of \(M\)
at \(k_c\) is integrable. The initial heights \(m_c\) are given
in \eqref{eq:nodalheights}, while \(A(k_c)=0\) because the oval
contracts to a point.

\Needspace{16\baselineskip}
\subsection{The two flow equations}\label{sec:twoflows}
Since \(|Q|\le k_c<k\) on \(\TT^2\), we can differentiate
\eqref{eq:earlymahler} on the fixed torus. Expanding the integrand
as in \eqref{eq:CT} gives
\begin{equation}\label{eq:flow-height}
 M=\frac{\dd m}{\dd L}
  =\Re\int_{\TT^2}\frac{k}{k-Q(Z,W)}\,\ddp\mu
  =\sum_{n\ge0}\frac{\CT(Q^n)}{k^n}.
\end{equation}
For the area, put \(Q_{\R}(x,y)=Q(e^x,e^y)\). The oval is the regular
level \(Q_{\R}=k\) by \eqref{eq:F-hole}--\eqref{eq:P-hole}.
Differentiating \(Q_{\R}(X(L))=e^L\) gives
\(\nabla Q_{\R}\cdot\partial_L X=k\), so the outward normal
velocity is \(k/|\nabla Q_{\R}|\). The coarea formula gives
\begin{equation}\label{eq:flow-oval}
 B=\frac{\dd A}{\dd L}
   =k\oint_{\partial\calH_k}\frac{\dd s}{|\nabla Q_{\R}|},
\end{equation}
where \(\ddp s\) is Euclidean arc length. On each graph \(y_\pm(x)\),
\(\ddp s/|\nabla Q_{\R}|=|\ddp x|/|\partial_y Q_{\R}|\),
recovering Section~\ref{sec:oval-boundary}.

By \cref{prop:master} the two rates are positive multiples of
the same Gauss function at complementary arguments.
Its coefficients are positive. As \(L\) increases, \(z=(k_c/k)^d\)
decreases and \(u=1-z\) increases, so \(M\) decreases and \(B\) increases.

\begin{proposition}[Mahler and oval area flows, cf.~{\cite[Prop.~3.3]{BHZ1}} and {\cite[\S4.5]{KO}}]\label[proposition]{prop:twoflows}
For \(k>k_c\) both the Mahler measure and the area of the oval
increase strictly from their initial values \(m_c\) and \(0\).
As functions of \(\log k\), they are strictly concave and strictly
convex, respectively. Explicitly,
\begin{equation}\label{eq:two-flows}
\begin{array}{@{}lcc@{}}
\toprule
  S & \ddp m/\ddp\log k & \ddp A/\ddp\log k \\ \midrule
 \Fz &\phi_{1/2}(16/k^2)&4\pi\,\phi_{1/2}(1-16/k^2)\\[2pt]
 \PP^2 &\phi_{1/3}(27/k^3)&2\pi\sqrt3\,\phi_{1/3}(1-27/k^3)\\
\bottomrule
\end{array}
\end{equation}
Eliminating \(L\) gives the slope of the period curve,
\begin{equation}\label{eq:flow-ratio}
 \frac{\dd A}{\dd m}=\frac{B}{M}=2\pi\Im\tau_E .
\end{equation}
It increases strictly from zero to infinity.
\end{proposition}

At the node \(M\) diverges logarithmically and \(B\to C\).
At the tropical end \(M\to1\) and \(B\sim2\alpha L\)
by Section~\ref{sec:allorders}, so \(M/k,B/k\to0\).

\subsection{The flow through the CM fibre}
Diagram~\ref{diag:flow} compares the logarithmic periods \(m,A\)
with the normalised holomorphic periods \(M,B/C\). At the CM
fibre \(u=1/2\) the arguments in \eqref{eq:two-flows} coincide,
giving \(M=B/C\). With \(h=\log(k/k_{\rm CM})\) we have
\(z=\tfrac12 e^{-dh}\). The complementary arguments in
\eqref{eq:m-master}--\eqref{eq:A-master} give opposite first
variations. By \eqref{eq:Wronskian},
\begin{equation}\label{eq:middleflow}
 M=M_{\rm CM}-\beta_*h+O(h^2),\qquad
 B/C=M_{\rm CM}+\beta_*h+O(h^2),\qquad
 \beta_*=\frac{2\alpha}{C M_{\rm CM}} .
\end{equation}
Thus \(H\) crosses \(C\) with positive derivative. For
\(\delta f=f(k)-f(k_{\rm CM})\), integration gives
\[
 \delta m=M_{\rm CM}h-\tfrac12\beta_* h^2+O(h^3),\qquad
 \delta A=C M_{\rm CM}h+\tfrac12 C\beta_*h^2+O(h^3).
\]
The opposite quadratic terms cancel in \(\delta m+\delta A/C\).
For the logarithmic periods, \eqref{eq:m-master}--\eqref{eq:A-master}
and Table~\ref{tab:parameters} give
\(m_{\rm CM}<\log k_{\rm CM}<C\log(k_{\rm CM}/k_c)<A_{\rm CM}\),
since \(m<L\) and \(B>C\) on the open path.
The last five signs in Table~\ref{tab:flow} follow from
\eqref{eq:flow-ratio} and \cref{prop:flow}.

\begin{center}
\begin{minipage}{.99\linewidth}
{\centering
\begin{tikzpicture}[x=1pt,y=1pt,font=\small,inner sep=1pt,
    line cap=round,line join=round,>=Stealth,
    guide/.style={draw=black!36,line width=.38pt,dash pattern=on 1.2pt off 2pt},
    heightcurve/.style={draw=deep,line width=1.1pt},
    areacurve/.style={draw=ocean!85!black,line width=1.12pt,dash pattern=on 4pt off 2pt},
    forward/.style={postaction={decorate},decoration={markings,
      mark=at position #1 with {\arrow{Stealth[length=4.8pt,width=4.4pt]}}}},
    cmmark/.style={fill=copper,draw=white,line width=.65pt},
    cmvalue/.style={fill=white,draw=copper,line width=1pt}]
 \path[use as bounding box] (0,0) rectangle (432,135);
 \foreach \offset in {0,224}{
  \begin{scope}[shift={(\offset,0)}]
   \draw[guide] (20,22)--(20,112);
   \draw[guide] (102,22)--(102,112);
   \draw[guide] (184,22)--(184,112);
   \draw[black!75,line width=.55pt,-{Stealth[length=4.6pt,width=4pt]}] (20,22)--(200,22);
   \filldraw[cmmark] (102,25.7)--(105.7,22)--(102,18.3)--(98.3,22)--cycle;
   \fill[deep] (20,22) circle (2.15pt);
   \draw[deep,fill=white,line width=.72pt] (184,22) circle (2.2pt);
   \node[font=\footnotesize] at (20,8) {Conifold};
   \node[font=\footnotesize] at (102,8) {CM};
   \node[font=\footnotesize] at (184,8) {Tropical};
   \node at (205,22) {$u$};
  \end{scope}
 }
 \draw[black!23,line width=.42pt] (216,2)--(216,132);
 \node[font=\small\bfseries] at (102,127) {(a) Logarithmic periods};
 \node[font=\small\bfseries] at (326,127) {(b) Holomorphic periods};
 \draw[heightcurve,forward=.62] (20,38)
   .. controls (20.5,40.5) and (71,42) .. (102,45)
   .. controls (147,49.35) and (181,56) .. (183,102);
 \draw[areacurve,forward=.66] (20,22)
   .. controls (46,30.5) and (77,44.25) .. (102,58)
   .. controls (139,78.35) and (173,100) .. (181,113);
 \fill[deep] (20,38) circle (1.95pt);
 \node[anchor=east] at (16,38) {$m_c$};
 \node[deep] at (46,51) {$m$};
 \node[ocean!85!black] at (130,86) {$A$};
 \foreach \y in {45,58} {\draw[cmvalue] (102,\y) circle (2.05pt);}
 \begin{scope}[shift={(224,0)}]
  \draw[heightcurve,forward=.36] (22,111)
    .. controls (25,79) and (65,61) .. (102,54)
    .. controls (139,47) and (166,42) .. (184,40);
  \draw[areacurve,forward=.67] (20,40)
    .. controls (38,42) and (65,47) .. (102,54)
    .. controls (139,61) and (179,79) .. (182,111);
  \node[deep] at (45,92) {$M$};
  \node[ocean!85!black] at (152,92) {$B/C$};
  \node[fill=white,inner sep=2pt] at (102,76) {$M=B/C$};
  \filldraw[cmmark] (102,58.25)--(106.25,54)--(102,49.75)--(97.75,54)--cycle;
 \end{scope}
\end{tikzpicture}
\par}
\diagramcaption{diag:flow}{Period flow along a real path in the moduli
space of genus-one Harnack curves at fixed boundary coefficients.
Both panels use \(u=1-(k_c/k)^d\) and schematic vertical scales.
The logarithmic periods cross before the CM point. The normalised
holomorphic periods cross at it.}
\par\smallskip
\begingroup
\small
\setlength{\tabcolsep}{3pt}
\renewcommand{\arraystretch}{1.00}
\noindent\begin{tabular*}{\linewidth}{@{\extracolsep{\fill}}lcccc@{}}
\toprule
Quantity \(f\) & \(\operatorname{sgn}(\partial_L f)\) & Conifold & CM fibre & Tropical limit\\
\midrule
Height \(m\) & \(+\) & \(m_c\) & \(m_{\rm CM}\) & \(\sim L\)\\
Oval area \(A\) & \(+\) & \(0\) & \(A_{\rm CM}\) & \(\sim\alpha L^2\)\\
Height rate \(M\) & \(-\) & \(+\infty\) & \(M_{\rm CM}\) & \(1\)\\
Area rate \(B\) & \(+\) & \(C\) & \(C\,M_{\rm CM}\) & \(\sim 2\alpha L\)\\
\addlinespace[1.5pt]
Volume \(V\) & \(+\) & \(0\) & \(V_{\rm CM}\) & \(\sim\alpha L^3/3\)\\
Prepotential \(\calF\) & \(+\) & \(0\) & \(m_{\rm CM}A_{\rm CM}-2V_{\rm CM}\) & \(\sim\alpha L^3/3\)\\
Euler component \(\Psi\) & \(-\) & \(0\) & \(m_{\rm CM}A_{\rm CM}-4V_{\rm CM}\) & \(\sim-\alpha L^3/3\)\\
\(\Im\tau_E\) & \(+\) & \(0\) & \(C/(2\pi)\) & \(\sim\alpha L/\pi\)\\
Yukawa coupling \(\mathcal Y\) & \(-\) & \(+\infty\) & \(4\alpha/M_{\rm CM}^3\) & \(2\alpha\)\\
\bottomrule
\end{tabular*}\par
\endgroup
\setlength{\abovecaptionskip}{5pt}
\captionof{table}{Signs of variation for \(k>k_c\) and tropical asymptotics in \(L=\log k\)}\label{tab:flow}
\end{minipage}
\end{center}

\subsection{An exact relation between flat length and oval area}

We use the full height \(m\) in place of the gas contribution in \cite[\S5]{Genetic}.
By convexity, the polygon \(m\Delta^\circ\) in \eqref{eq:roof-volume}
contains \(\calH\) with excess area
\begin{equation}\label{eq:gas-deficit}
 g=\alpha m^2-A .
\end{equation}
\Needspace{16\baselineskip}
With \(a\) again the Gauss parameter of Table~\ref{tab:parameters},
put \(r=a(1-a)\). The recurrence \((n+1)\gamma_{n+1}=(n+r/(n+1))\gamma_n\)
for the Gauss coefficients gives
\[
 (1-z)\partial_zM=r\sum_{n\ge0}\frac{\gamma_n z^n}{n+1}\le rM.
\]
Taking the logarithmic derivative in \eqref{eq:yukawa} therefore gives
\[
 (1-z)\partial_z\log \mathcal Y
 =1-3(1-z)\frac{\partial_zM}{M}\ge 1-3r>0.
\]
As \(z\to0\), \(\mathcal Y\) decreases to \(2\alpha\), so
\(\partial_m^2 g=2\alpha-\mathcal Y<0\). By \eqref{eq:F-flat-A}--\eqref{eq:P-flat-A},
\(\partial_m g\to0\) and \(g\to\pi^2D/3\). Thus \(\partial_m g>0\)
and \eqref{eq:roof-variation} gives \(\ddp E_{\rm exc}/\ddp m<0\).
The endpoint values follow from \(A(k_c)=0\), \eqref{eq:polyvolume}
and \(m=L+O(k^{-d})\).

\begin{proposition}[Finite-modulus tropical deficit]\label[proposition]{prop:deficit}
For both families, with \(E_{\rm exc}\) as in \eqref{eq:roof-volume},
\begin{align}
 \alpha m_c^2&\leq g<\frac{\pi^2D}{3},&
 \frac{\dd g}{\dd m}&>0,&
 \frac{\dd^2g}{\dd m^2}&<0,\label{eq:deficit}\\
 \frac D2\zeta(3)&<E_{\rm exc}\leq
 V_c-\frac{\alpha m_c^3}{3},&
 \dd E_{\rm exc}&=-\frac m2\dd g<0 .\label{eq:excess}
\end{align}
The differential inequalities hold for \(k>k_c\). The minimum of \(g\)
and the maximum of \(E_{\rm exc}\) occur only at the node. By \eqref{eq:amoeba-area},
\begin{equation}\label{eq:area-length-bound}
 \alpha m^2-\frac{|\calA|}{3}<A<\alpha m^2
 \qquad(k>k_c).
\end{equation}
\end{proposition}

\Needspace{13\baselineskip}
\subsection{Consequences for the volume and the prepotential}
The two flows of \cref{prop:twoflows} determine the derivatives
of \(V,\calF\) and \(U\). In \eqref{eq:schlafli} take
\(\ddp m=M\ddp L\) and \(\ddp A=B\ddp L\), then solve
\eqref{eq:general-volume} for \(\ddp U\). This gives
\begin{equation}\label{eq:flows}
 \frac{\dd V}{\dd L}=\frac{mB}{2},\quad
 \frac{\dd\calF}{\dd L}=AM,\quad
 \frac{\dd U}{\dd L}=\frac{mB/2-AM}{\pi^2}.
\end{equation}

Dividing the last equation by \(M>0\) yields
\[
 \pi^2\partial_m U=mH/2-A=g-\tfrac12 m\,\partial_m g,\qquad
 2\pi^2\partial_m^2 U=\partial_m g-m\,\partial_m^2g>0
\]
by \eqref{eq:deficit}. Since \(H\to0\) and \(A\to0\) at the node,
\(\partial_m U\) increases from zero. By \eqref{eq:Psi} and
\eqref{eq:schlafli}, \(\partial_m\Psi=A-mH<0\), since
\(\partial_m H=\mathcal Y>0\) and \(A(m_c)=0\) imply \(A<(m-m_c)H\).
Finally, \eqref{eq:flow-ratio} gives the strict increase of \(\Im\tau_E\).

\Needspace{31\baselineskip}
\begin{proposition}[Volume flow]\label[proposition]{prop:flow}
Along the path of \cref{prop:twoflows}, \(V,\calF,U\) increase
strictly, while \(\mathcal Y,\Psi\) decrease strictly. The liquid area
stays equal to \(\pi^2D\). The ratio \(A/m^2\) increases
strictly from \(0\) to \(\alpha\), since
\[
 \frac{\dd}{\dd m}\left(\frac{A}{m^2}\right)
    =\frac{mH-2A}{m^3}=\frac{2\pi^2}{m^3}\frac{\dd U}{\dd m}>0
\]
and \eqref{eq:area-length-bound} fixes the limit.
\end{proposition}
Figure~\ref{fig:flow} shows both flows and their relative slope.
The CM fibres lie at \(\log(k/k_c)=(\log 2)/d\).
The asymptote \(H\sim2\alpha m=\nu t\) follows from
\eqref{eq:F-flat-A}--\eqref{eq:P-flat-A}.
\begin{figure}[!ht]
\centering\includegraphics[width=.98\linewidth]{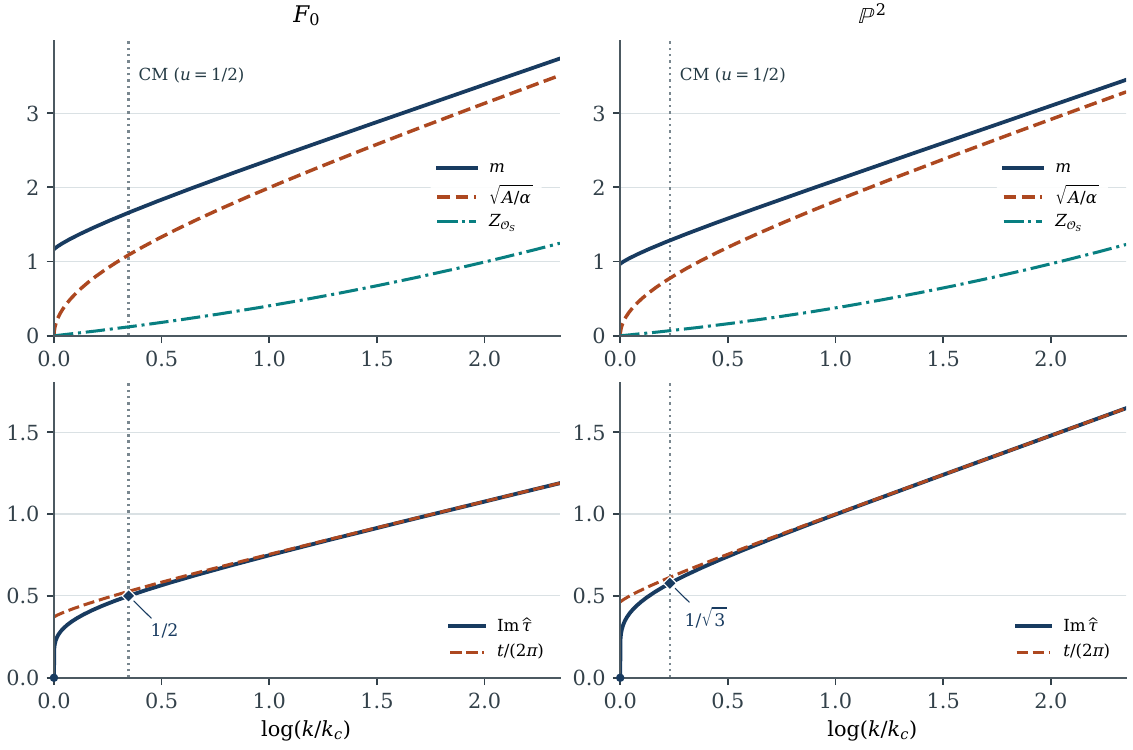}
\caption{Flow of the Mahler measure and the oval area. The upper panels include
the compact charge \(Z_{\mathcal O_S}=A/(4\pi^2)\). Below,
\(\Im\widehat\tau=B/(2\pi\nu M)\) is compared with \(t/(2\pi)\)
in the units of \eqref{eq:chargecoupling}. Diamonds mark the CM
values \(1/2\) and \(1/\sqrt3\) at \(u=1/2\).}
\label{fig:flow}
\end{figure}

\clearpage
\endgroup
\begingroup
\setlength{\abovedisplayskip}{7pt plus 2pt minus 2pt}
\setlength{\belowdisplayskip}{7pt plus 2pt minus 2pt}
\setlength{\belowdisplayshortskip}{5pt plus 1pt minus 1pt}
\chapter{Ising phases, compact periods and Seiberg--Witten geometry}\label{chap:physics}

Which physical observables measure the height and the area of
a facet? For the square lattice the spectral polynomial of the
Ising model at zero field is, up to a scalar, the mirror polynomial
of local \(F_0\). Hence the pressure probes the same logarithmic
singularity that governs the rise of the facet. For compact branes
on either surface the two periods enter a single complex central
charge. The integral charge lattice fixes their relative units.
We first identify the thermal branches, then use the charge
lattice to relate the oval area to a magnetic string tension.

\section{The real Calabi--Yau moduli space as an Ising phase diagram}\label{chap:ising}

\subsection{Two thermal branches over the real mirror path}
Here \(K\) is the Ising coupling, \(k\) the mirror coefficient and
\(\mathbf K(p)\) the elliptic integral. The Kramers--Wannier
invariant \(k\) fixes \(u=1-16/k^2\). The choice of sign in
\(\xi=\pm\sqrt{u}\) distinguishes the two phases.
Consider a square lattice with no external field. At a site
\(i\) the spin \(\varsigma_i\) takes values \(+1,-1\). For a
finite box \(\Lambda\) with \(|\Lambda|\) sites, let
\[
 Z_\Lambda(K)=\sum_{\{\varsigma_i\}}
     \exp\!\left(K\sum_{\langle i,j\rangle}
                         \varsigma_i\varsigma_j\right).
\]
The inner sum includes each nearest-neighbour bond once.
Here \(K=\beta J>0\) is the dimensionless product of inverse
temperature \(\beta\) and ferromagnetic coupling \(J\).
Write \(s=\sinh(2K)\) and \(h=\log s\). These are thermal
variables, distinct from the dimer slope \(\mathbf{s}\) and crystal height. The Kramers--Wannier dual coupling \(K^*\)
satisfies \(\sinh(2K^*)=s^{-1}\)~\cite{KW}. Thus duality changes
the sign of \(h\). The invariant combination appearing in the
Ising determinant is
\begin{equation}\label{eq:isingpath}
 k=2(s+s^{-1})=4\cosh h,\qquad
 u=1-\frac{16}{k^2}=\xi^2,\qquad
 \xi=\tanh h=\frac{s^2-1}{s^2+1}.
\end{equation}
Indeed, solving the quadratic for \(s\) gives
\(s_\pm(k)=(k\pm\sqrt{k^2-16})/4\), with \(s_+s_-=1\).
At \(k=4\) the roots coincide at \(s=1\), so the self-dual
coupling is \(K_c=\tfrac12\log(1+\sqrt2)\).

Cooling increases \(K\) and moves \(\xi\) from \(-1\) to \(1\).
The high-temperature disordered phase follows \(s_-\) from the
tropical end to the node. The low-temperature ordered phase follows
\(s_+\) back out to the same tropical end. Thus the real moduli
interval is the phase diagram modulo duality. Retaining
\(\xi=\pm\sqrt u\) restores the two phases, joined at the conifold.

Let \(\mathcal M_+\) denote the spontaneous magnetisation per spin
with positive boundary conditions. We reserve \(M\) for the Mahler
flow. In Yang's formula
\cite{YangIsing} the ordered value is \((1-s^{-4})^{1/8}\).
Substituting \(s^2=(1+\xi)/(1-\xi)\) gives
\begin{equation}\label{eq:isingmag}
 \mathcal M_+(\xi)=
 \begin{cases}
 0,&-1<\xi\leq0,\\[2pt]
 \bigl[4\xi/(1+\xi)^2\bigr]^{1/8},&0<\xi<1 .
 \end{cases}
\end{equation}
At the square CM fibre, \eqref{eq:isingpath} gives
\(\xi=\pm1/\sqrt2\) and \(s_\pm=\sqrt2\pm1\).
These two temperatures have equal periods and distinct
magnetisations by \eqref{eq:isingmag}.

\begin{figure}[!htbp]
\centering\includegraphics[width=\linewidth]{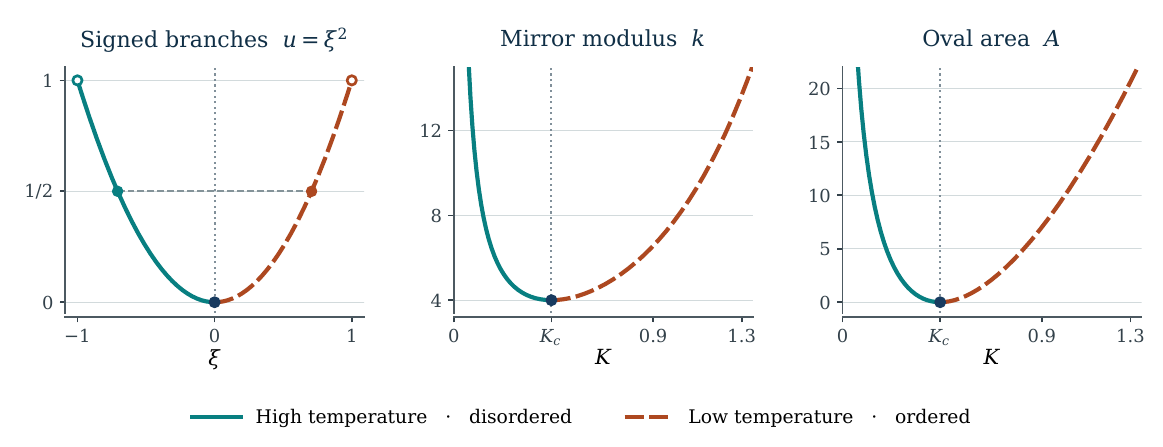}
\caption{The square Ising phase diagram over the real mirror path.
The two filled points at the CM value \(u=1/2\) are exchanged by duality. As the
system cools, the modulus reaches its minimum at \(K_c\) and
the oval contracts to a point. The area on the right is obtained
by integrating \(B\,\mathrm d\log k\) from the node.}
\label{fig:ising}
\end{figure}

\subsection{The pressure and the conifold singularity}
The pressure measures the Mahler flow, while the area records
how the two thermal branches meet. Let
\(f_{\rm bulk}=\lim_{\Lambda\uparrow\Z^2}|\Lambda|^{-1}
\log Z_\Lambda\) denote the reduced pressure. The free energy
per site is \(-f_{\rm bulk}/\beta\).
The argument of the logarithm in Onsager's angular integral
\cite{Onsager} factors as
\[
 \cosh^2(2K)-s(\cos\theta+\cos\phi)
    =\tfrac{s}{2}P_{F_0,k}(e^{i\theta},e^{i\phi}).
\]
Here \(sk/2=1+s^2\) by \eqref{eq:isingpath}. Substitution of
the torus average \eqref{eq:earlymahler} leaves the factor \(1/2\)
from the Ising determinant. This gives the Mahler representation
\cite{IsingHyper,IsingMahler}
\begin{equation}\label{eq:Ising}
 f_{\rm bulk}(K)=\log2+\tfrac12[\log(s/2)+m_{\Fz}(k)]
    =\tfrac12[\log2+h+m_{\Fz}(4\cosh h)] .
\end{equation}
In particular the even part as a function of \(h\) gives the
electric period up to scale and an additive constant. The odd
part gives \(f_{\rm bulk}(K)-f_{\rm bulk}(K^*)=h\).
The even part can be differentiated along either thermal
branch. Since \(\partial_h L=\xi\), the change of variable
in \eqref{eq:two-flows} gives
\begin{equation}\label{eq:thermalflow}
 \frac{\dd m}{\dd h}=\xi M,\qquad
 \frac{\dd A}{\dd h}=\xi B .
\end{equation}
Both rates change sign under duality. At the critical point
\(\xi\) vanishes, \(B\) stays finite and \(M\) diverges only
logarithmically. Thus both first derivatives vanish there.
For the internal energy per site, \(-J\partial_K f_{\rm bulk}\),
use \(\partial_K h=2\coth(2K)\) in \eqref{eq:Ising} to obtain
\begin{equation}\label{eq:isingenergy}
 \partial_K f_{\rm bulk}=\coth(2K)\,[1+\xi M].
\end{equation}
At the self-dual point put \(\epsilon=K-K_c\). Expansion of
\eqref{eq:isingpath} gives \(h=2\sqrt2\,\epsilon+O(\epsilon^2)\)
and hence
\[
 \delta=k-4=16\epsilon^2+O(|\epsilon|^3),\qquad
 A(k(K))=16\pi\epsilon^2+O(|\epsilon|^3),
\]
where the second relation follows from \eqref{eq:morse}.
At the node \eqref{eq:nodalheights} and \eqref{eq:Ising}
give \(f_{\rm bulk}(K_c)=\tfrac12\log 2+2G/\pi\).
In \eqref{eq:area-nodal-height} the logarithm of \(A\)
contains twice the logarithm of \(|\epsilon|\). This factor
cancels the \(1/2\) in \eqref{eq:Ising}, giving
\[
 f_{\rm bulk}(K)=f_{\rm bulk}(K_c)+\sqrt2\,\epsilon+
       \frac4\pi\epsilon^2\log(1/|\epsilon|)+O(\epsilon^2).
\]
In \eqref{eq:isingenergy} the product \(\xi M\) tends to zero
from opposite sides. The energy is continuous. Differentiating
the convergent logarithmic expansion \eqref{eq:m-con-series}
on each side gives \(\partial_K^2 f_{\rm bulk}=(8/\pi)\log(1/|\epsilon|)+O(1)\).
Multiplication by \(K^2\) gives the specific heat per spin
in units of Boltzmann's constant.

\FloatBarrier
\section{Quivers and the compact charge lattice}\label{sec:physics}
Here \(\gamma\) is a brane charge and \(Z_\gamma\) its central
charge. In Section~\ref{sec:ellipticcurves} the same notation refers to a
cycle of the pure \(SU(2)\) curve and its period.
The central charge is additive. In our units its modulus gives the
mass of a BPS state, and its
argument gives the phase relevant to stability~\cite{SW,CDZ}. To compare these phases
along the flow we must identify which integral charges multiply
the two periods.
\subsection{Compact periods and central charges}
The directed graph of Chapter~\ref{chap:foundations} has two
geometric uses. A brane tiling of a toric singularity encodes the
four-dimensional \(\mathcal N=1\) quiver and superpotential on a
D3-brane probe. For compact branes on the resolved threefold, the
arrows of a charge quiver encode the antisymmetric Dirac pairing
in a chosen basis~\cite{CDZ}. The central charges of these branes
belong to a four-dimensional \(\mathcal N=2\) theory, which also
arises by compactification of a five-dimensional theory on a circle.
\par
In the type IIA description, a D4-brane wraps the compact
surface \(S\), a D2-brane wraps a curve in \(S\), and a D0-brane
is supported at a point. A sheaf may carry
several of these charges~\cite{CDZ,DendroF,DendroP}.\par
In the Chern character conventions of \cite{DendroF,DendroP},
we write a compact charge on \(S\) as
\(\gamma=(r,d_1,d_2,\operatorname{ch}_2)\) for
\(\Fz\) and
\(\gamma=(r,b,\operatorname{ch}_2)\) for \(\PP^2\).
Here \(r\) is the rank, \(d_1,d_2\) are the two ruling degrees and
\(b\) in the plane case is the degree against a line. We use
\(b=d_1+d_2\) on the diagonal square. The constant \(d=2,3\) in
\(t=d\,m\) always denotes the mirror-map factor. If \(E\) is the
class on \(S\), write \(c_1(E),c_2(E)\) for its first two Chern
classes. Our scalar \(\ch_2\) is the integral of the degree-four
part of its Chern character,
\[
 \ch_2(E)=\int_S\!\left(\tfrac12 c_1(E)^2-c_2(E)\right).
\]
For example, the structure sheaf \(\mathcal O_S\), the trivial line
bundle on \(S\), has rank one, zero degrees and \(\ch_2=0\).
The skyscraper sheaf \(\mathcal O_p\) of a reduced point has rank
and degrees zero and \(\ch_2=1\). More generally, the integrated
second Chern character of a zero-dimensional sheaf equals its length.
Integral classes may have fractional \(\ch_2\).

The integral structure is an additional input of local mirror
symmetry~\cite{Iritani,Wang,Han}. We distinguish the compact periods
\(T,T_D\) from the real coordinates \(t,t_D\). In the large-radius
frame we take \(T=i\,t/(2\pi)\) as the dimensionless electric period.
On the square diagonal \(T_1=T_2=T\).
For the triangular toric coordinate \(-v=-k^{-3}\) we take
\(\log(-v)=\log v+i\pi\). In the compact frame the half-unit
shift \(T=\log(-v)/(2\pi i)-1/2+O(v)\) gives \(e^{2\pi iT}\sim v\)
\cite[Eqs.~(A.22)--(A.24)]{DendroP}.

The polynomial part of the dual period \(T_D\) is \(T^2/2+\epsilon_S\), with
\(\epsilon_S=1/12\) on the square~\cite[Eq.~(A.33)]{DendroF}
and \(1/8\) on the triangle~\cite[Eq.~(A.24)]{DendroP}.
By \eqref{eq:F-flat-A}--\eqref{eq:P-flat-A}, multiplying \(A\)
by \(-d^2/(8\pi^2\alpha)\) gives the same quadratic term \(T^2/2\),
no linear term and constant \(d^2D/(24\alpha)=\epsilon_S\).

The compact periods satisfy the same Picard--Fuchs equation as
the logarithmic periods of \cref{prop:master}. Indeed, for local
\(F_0\), setting the exponentiated mass parameter \mbox{\(\lambda=z_1/z_2=1\)}
and the algebraic coordinate \(z_{\rm alg}=k^{-2}\) in
\cite[Eq.~(A.26)]{DendroF} gives \eqref{eq:PF} with \(z=16k^{-2}\).
Here \(\lambda\) is the mass parameter of the cited equation,
whereas \(\lambda\) in \eqref{eq:introperiod} is a one-form.
For local \(\PP^2\), the substitution \(z_{\rm alg}=-k^{-3}\) in
\cite[Eq.~(A.8)]{DendroP} gives \eqref{eq:PF} with \(z=27k^{-3}\).
In both cases \(z_{\rm alg}\partial_{z_{\rm alg}}=z\partial_z\).
Since \(1,m,A\) have distinct logarithmic degrees at large radius,
their polynomial asymptotics uniquely determine the compact periods.

\begin{proposition}[Compact periods in the charge conventions of {\cite{DendroF,DendroP}}]
\label[proposition]{prop:physicalperiods}
Choose the conifold frame in which the central charge of
\(\mathcal O_S\) vanishes at \(k=k_c\). The periods are
\begin{equation}\label{eq:physicalT}
\begin{array}{c|cc}
 &T&T_D\\ \hline
 \rule{0pt}{17pt}\Fz\text{, diagonal }T_1=T_2=T&
      \displaystyle\frac{i m}{\pi}&
      \displaystyle-\frac{A}{8\pi^2}\\[10pt]
 \PP^2&
      \displaystyle\frac{3i m}{2\pi}&
      \displaystyle-\frac{A}{4\pi^2}.
\end{array}
\end{equation}

The charge pairings \cite[Eq.~(2.18)]{DendroF} and
\cite[Eq.~(2.26)]{DendroP} give
\begin{align}
 Z_{\Fz}(\gamma)
 &=-2rT_D+(d_1+d_2)T-\operatorname{ch}_2
 =\frac{rA}{4\pi^2}
       +\frac{i(d_1+d_2)m}{\pi}-\operatorname{ch}_2,
 \label{eq:ZF}\\
 Z_{\PP^2}(\gamma)
 &=-rT_D+bT-\operatorname{ch}_2
 =\frac{rA}{4\pi^2}
       +\frac{3ibm}{2\pi}-\operatorname{ch}_2.
 \label{eq:ZP}
\end{align}
\end{proposition}

For example \eqref{eq:reg24} and \eqref{eq:reg20} fix the
electric periods on two smooth fibres,
\[
 T_{F_0}(8)=\frac{4i}{\pi}L'(E_{24},0),\qquad
 T_{\PP^2}(\sqrt[3]{32})=\frac{4i}{\pi}L'(E_{20},0).
\]
In particular the real and imaginary parts of \(Z_\gamma\)
separate the area and height contributions to the mass.
\begin{corollary}[Classical masses in period units, using {\cite{SW,CDZ}}]\label[corollary]{cor:masses}
In the frame of \cref{prop:physicalperiods}, for a stable object of charge \(\gamma\), omitting a
common compactification-dependent mass scale,
\begin{equation}\label{eq:mass}
 |Z_\gamma|^2=\left(\frac{rA}{4\pi^2}-\ch_2\right)^2
       +\beta_\gamma^2m^2,\qquad \beta_\gamma=\frac{db}{2\pi}.
\end{equation}
\end{corollary}
At fixed charge, \eqref{eq:two-flows} gives the trajectory
\begin{equation}\label{eq:Zflow}
 \frac{\dd Z_\gamma}{\dd L}
      =\frac{rB}{4\pi^2}+i\beta_\gamma M.
\end{equation}
For the point class \(Z=-1\) is constant. For \(\mathcal O_S\) we have \(Z=A/(4\pi^2)\), so
the central charge vanishes linearly at the node by \eqref{eq:morse}.
If \(b\ne0\), the imaginary part tends to \(\beta_\gamma m_c\ne0\).
These conclusions concern the periods. The existence of a stable
state with a given charge is a separate question.
\subsection{The pairing and the quiver}
The charge pairing recovers the arrow multiplicities in
Fig.~\ref{fig:bg-models} and identifies the direction lost on
the square diagonal.
Here \(i:S\hookrightarrow X\) denotes the zero section, whereas
\(i\) in \(T=i\,t/(2\pi)\) is the imaginary unit.
The pushforward \(i_*E\) is a sheaf on \(X\) supported on \(S\). For \(Y=S,X\) the Euler form is the
alternating sum
\(\chi_Y(E,F)=\sum_j(-1)^j\dim\operatorname{Ext}^j_Y(E,F)\)
of the dimensions of the derived morphism spaces. The normal
bundle \(K_S\) and Serre duality give
\(\chi_X(i_*E,i_*F)=\chi_S(E,F)-\chi_S(F,E)\).
In Hirzebruch--Riemann--Roch the antisymmetric term comes
from the product of \(r c_1(F)-r'c_1(E)\) and the Todd
class term \(c_1(S)/2\). With \(r,r'\) the two ranks and the
dot denoting intersection on \(S\), subtraction gives,
up to an overall orientation,
\[
 \langle\gamma,\gamma'\rangle
 =c_1(S)\cdot\{r c_1(F)-r' c_1(E)\}.
\]
The anticanonical class has bidegree \((2,2)\) on \(F_0\)
and degree three on \(\PP^2\). Writing \(b,b'\) for the respective
total electric degrees of the two charges reduces the pairing to
\(d(rb'-r'b)\). Its radical, the subgroup pairing to zero
with every charge, is generated by the point class and, on
the square, also by the difference of the rulings. The latter
has zero period on the diagonal.

Set \(u_A=A/(4\pi^2)\), the rescaled area. It differs from the
bounded modulus \(u=1-z\). For \(\PP^2\) the node classes
in the order of the cycle, up to reversal~\cite{DendroP}, are
\[
 (1,-1,\tfrac12),\qquad
 (-2,1,\tfrac12),\qquad
 (1,0,0).
\]
They sum to the point class \((0,0,1)\) and have
cyclic Dirac pairing of magnitude \(3\).
The periods \(u_A-T-\tfrac12,\ -2u_A+T-\tfrac12,\ u_A\)
sum to the point period \(-1\). For \(F_0\) the corresponding
basis~\cite{DendroF} is
\[
 (1,0,0,0),\quad(-1,1,0,0),\quad
 (-1,-1,1,1),\quad(1,0,-1,0).
\]
The classes sum to \((0,0,0,1)\). Adjacent pairs have
pairing of magnitude two and opposite nodes have zero pairing.
The periods are \(u_A,\ -u_A+T,\ -u_A-1,\ u_A-T\).
The second and fourth sum to zero because the corresponding
classes add to the difference of the rulings.

The pairing gives the net arrows and hence the multiplicities in
these quivers, which have no two-cycles. There is a separate
restriction on their use as stability chambers~\cite{DendroF,DendroP}.
In both bases one node has \(Z_{\mathcal O_S}=u_A>0\), whereas
the sum of all node charges has \(Z_{\rm pt}=-1\). No rotation
puts all the node periods in a common half-open half-plane through
the origin, since their sum would have to lie there too.
Thus these bases reproduce the charge lattice and the quiver arrow
multiplicities, but the corresponding nodes cannot simultaneously
serve as elementary BPS constituents in a common quiver stability
chamber along the open real path.
\subsection{Relative phases and the area of the oval}
A two-particle decay can reach the supersymmetric mass
threshold only when \(|Z_1+Z_2|=|Z_1|+|Z_2|\). For two nonzero
central charges this requires a common phase. It is a necessary condition
for a wall of marginal stability~\cite{DendroF,DendroP}.
For charge \(\gamma_i\), put \(h_i=\ch_2(\gamma_i)\) and
\(\beta_i=\beta_{\gamma_i}\) as in \eqref{eq:mass}. These are charge
components, distinct from the thermal variables \(h,\beta\).
The central charge
is \(Z_i=r_i u_A-h_i+i\beta_i m\), with \(u_A=A/(4\pi^2)\).
Two nonzero period vectors are collinear precisely when the oriented
area of their parallelogram vanishes. Set \(D_{12}=\beta_1r_2-\beta_2r_1\)
and \(E_{12}=\beta_2h_1-\beta_1h_2\). In the order \((Z_2,Z_1)\)
this area is
\begin{equation}\label{eq:phase-test}
 \Im(Z_1\overline{Z_2})=m(D_{12}u_A+E_{12}).
\end{equation}
The positive factor \(m\) can be divided out. The function \(u_A\)
increases strictly and takes all positive real values, by
\eqref{eq:A-master} and \eqref{eq:polyvolume}. At a zero the derivative
with respect to \(L\) equals \(mD_{12}B/(4\pi^2)\).
For nonzero periods and \(D_{12}\ne0\) its sign gives the crossing direction.
With the orientation above,
\(D_{12}=-\langle\gamma_1,\gamma_2\rangle/(2\pi)\).
At a zero with \(b_1 b_2\ne0\), the real ratio \(Z_2/Z_1\)
equals \(b_2/b_1\) by comparison of the imaginary parts.
\Needspace{8\baselineskip}
\begin{proposition}[Relative phases]\label[proposition]{prop:alignment}
If \(D_{12}\ne0\), \eqref{eq:phase-test} has a zero on the open
path precisely when \(u_*=-E_{12}/D_{12}>0\). It is unique,
transverse and located by \(A(k_*)=4\pi^2u_*\). If \(D_{12}=0\), the left-hand side of \eqref{eq:phase-test}
vanishes identically for \(E_{12}=0\) and nowhere otherwise.
At a zero, \(\Re(Z_1\overline{Z_2})>0\) gives equal phases
and \(\Re(Z_1\overline{Z_2})<0\) gives opposite phases.
If either period vanishes, the relative phase is undefined.
\end{proposition}
For example, take \(\mathcal L=\mathcal O(1,0)\) on \(F_0\)
or \(\mathcal L=\mathcal O(1)\) on \(\PP^2\).
Write \(\rho=\int_S c_1(\mathcal L)^2\), equal to \(0\) or \(1\),
respectively. Compare \(\mathcal L\) with
\(\mathcal L^{\otimes2}\otimes\mathcal I_P\), where
\(\mathcal I_P\) is the ideal sheaf of \(1+\rho\) distinct points.
Each point subtracts one from \(\ch_2\), so the two values
of \(\ch_2\) are \(\rho/2\) and \(2\rho-(1+\rho)=\rho-1\).
Their electric degrees are \(1,2\). Denoting the respective
central charges by \(Z_1,Z_2\), we find
\[
 Z_2-2Z_1=1-u_A,\qquad
 Z_2=2Z_1\quad\Longleftrightarrow\quad A=4\pi^2 .
\]
The imaginary parts are nonzero and in the ratio \(1:2\), so
this is the unique alignment. The area integral in
\eqref{eq:flow-integrals} locates it at \(k\simeq29.82165\)
and \(k\simeq23.14383\), respectively. Deciding whether there
is a physical decay also requires stability of the constituents.
\Needspace{10\baselineskip}
\section{Five-dimensional Seiberg--Witten theory}\label{sec:quivers}

The compact brane periods of Section~\ref{sec:physics} describe the
four-dimensional Kaluza--Klein theory obtained by compactifying a
five-dimensional theory on a circle. Their logarithmic differential
is inherited from the toric mirror curve. For diagonal \(F_0\), the
comparison with pure four-dimensional \(SU(2)\) theory in
Section~\ref{sec:ellipticcurves} exploits a degree-two isogeny between
elliptic curves. This comparison concerns holomorphic period
derivatives and is independent of the field-theory scaling limit.

In five dimensions an M2-brane on a compact curve gives a particle,
while an M5-brane on \(S\) gives a string. Winding the string around
the circle turns it into a particle carrying the magnetic charge of
the compact surface~\cite[\S2]{CDZ}. The two masses can then be
compared in the same four-dimensional units.

\Needspace{5\baselineskip}
Both five-dimensional theories have rank one, with a single
independent Coulomb parameter.
The labels \(E_1\) and \(E_0\) refer to the five-dimensional fixed
points associated with the two compact surfaces~\cite{CM,IMS}.
M-theory on local \(F_0\) engineers the rank-one
\(E_1\) system, with a pure \(SU(2)\) gauge-theory
description and vanishing discrete theta angle.
The difference of its two Kähler parameters is a
mass or inverse bare coupling. Our diagonal
slice fixes this difference to zero. Local \(\PP^2\)
engineers the \(E_0\) theory, which has no corresponding
weakly coupled pure-\(SU(2)\) description~\cite{CDZ,CM,DendroF}.

\subsection{The circle periods and the magnetic string}
For the five-dimensional theory on a circle the mirror curve
supplies the logarithmic differential \(\lambda=\log w\,\ddp\log z\)
up to an overall factor~\cite[Eqs.~(2.79)--(2.80)]{CM}.
For radius \(R\) choose the central-charge unit \(1/R\).
The subscript \(R\) distinguishes the primitive circle periods
from \(a,a_D\) of Section~\ref{sec:ellipticcurves}. By \eqref{eq:introperiod},
\[
 \lambda_R=\frac{\lambda}{2\pi iR},\qquad
 a_R=\oint_{\gamma_e}\lambda_R=\frac{m}{R},\qquad
 a_{D,R}=\oint_{\gamma_o}\lambda_R=\frac{iA}{2\pi R}.
\]
At fixed \(R\) and masses, variation in the Coulomb modulus gives
a holomorphic differential modulo exact forms~\cite{SW,CM}.
Indeed, with the boundary coefficients fixed,
\(\omega_k=\partial_k\lambda|_z\) is independent of the branch
of \(\log w\) by \eqref{eq:holomorphic-period}. Its periods on
\(\gamma_e,\gamma_o\) are \(2\pi i\,m'(k)\) and \(-A'(k)\)
by \eqref{eq:electricmagnetic}. Hence
\(\partial_k\lambda_R=\omega_k/(2\pi iR)\) has periods \(m'/R\)
and \(iA'/(2\pi R)\). Dividing by \(m'/R\) normalises the electric
period to one and gives the effective coupling in the primitive basis,
\begin{equation}\label{eq:SW-holomorphic}
 \partial_{a_R}\lambda_R\equiv\frac{\omega_k}{2\pi i\,m'(k)},
 \qquad
 \frac{\partial a_{D,R}}{\partial a_R}
 =\frac{i}{2\pi}\frac{A'(k)}{m'(k)}=\tau_E .
\end{equation}
The periods of the logarithmic differential \(\lambda_R\) are thus
proportional to \(m,A\) themselves. For the square, the isogeny of
Section~\ref{sec:ellipticcurves} maps the oval to twice the magnetic cycle.
The ratio of period derivatives for the meromorphic differential
\(\lambda_{\rm SW}\) is therefore \(\tau_{\rm SW}=\tau_E/2\).

In the compact charge basis \eqref{eq:physicalT} gives
\[
 \frac{T}{R}=\frac{i d}{2\pi}\,a_R,\qquad
 \frac{T_D}{R}=\frac{i d}{2\pi\nu}\,a_{D,R}.
\]
For the structure sheaf the magnetic term is \(-2T_D\) on
the square and \(-T_D\) on the triangle. We define the effective
tension by dividing the corresponding BPS bound by \(2\pi R\).
When a stable singly wrapped state of this charge exists, the bound
is its mass. By \eqref{eq:ZF}--\eqref{eq:ZP},
\begin{equation}\label{eq:stringT}
  2\pi R\,\mathcal T_{\rm eff}=\frac{|Z_{\mathcal O_S}|}{R}
       =\frac{A}{4\pi^2 R},\qquad
  \mathcal T_{\rm eff}=\frac{A}{8\pi^3 R^2}.
\end{equation}
This is a finite-radius observable in the specified charge units
\cite{CM,DendroF,DendroP}. At fixed \(R\), \eqref{eq:flow-oval}
gives \(\partial_L\mathcal T_{\rm eff}=B/(8\pi^3R^2)>0\).
The effective tension vanishes at the node, while the electric
scale \(m_c/R\) remains finite and positive.
\Needspace{12\baselineskip}
\subsection{Prepotential and charge response}
In special geometry the variation of the magnetic period
with the electric one determines the effective coupling
\cite{SW,CM}. Its numerical value depends on the charge basis.
A constant shift of the magnetic period drops out of this
derivative, but its multiplicative normalisation remains. With the conventions of
\cite{DendroF,DendroP}, \(T=i\,d\,m/(2\pi)\) implies
\(\partial_T=2\pi\partial_m/(i\,d)\). Applying this operator
and \(\partial_m\calF=A\) to the two normalisations gives
\begin{equation}\label{eq:Fphys}
\begin{array}{c|cc}
 &\calF_{\rm phys}\text{ up to a constant}
       &\text{special-geometry derivative}\\ \hline
 \Fz&-i\calF/(8\pi^3)&\partial_T\calF_{\rm phys}=T_D\\
 \PP^2&i\calF/(8\pi^3)&-3\partial_T\calF_{\rm phys}=T_D .
\end{array}
\end{equation}
Equivalently \(T_D=-d\,A/(4\pi^2\nu)\) for both surfaces.
Using \(\partial_m A=B/M\) and \eqref{eq:tauE} gives
\begin{equation}\label{eq:chargecoupling}
 \frac{\partial T_D}{\partial T}
   =\widehat\tau=\frac{\tau_E}{\nu}.
\end{equation}
Thus the modular variable of \eqref{eq:tauhat} is the response
in compact charge units. At the Fricke fixed point it equals
\(i/2\) for \(F_0\) and \(i/\sqrt3\) for \(\PP^2\).

For \(\PP^2\), \eqref{eq:weightthree} with \(q=e^{2\pi iT}=e^{-3m}\)
gives, in the conventions of \cite[Eqs.~(A.13), (A.14), (A.24)]{DendroP},
\(\ddp T/\ddp\widehat\tau=1-9q_\tau+O(q_\tau^2)\) and
\(T-\widehat\tau\to0\). Hence
\(q=q_\tau-9q_\tau^2+O(q_\tau^3)\) and
\(\widehat\tau-T=9q/(2\pi i)+O(q^2)\).
Integrating \eqref{eq:chargecoupling} gives
\((2\pi i)^2(T_D-T^2/2-1/8)=9q+O(q^2)\), in agreement with
\eqref{eq:P-flat-A} and \eqref{eq:physicalT}.\footnote{Here
\(q_\tau,q\) denote respectively \(q,Q\) of \cite{DendroP}.
The modular equations give \(+9q\) above and \(-9q_\tau^2\)
in the mirror map. The corresponding terms in Eqs.~(A.28) and
(A.29) of arXiv version~3 have the opposite signs.}
\subsection{A uniform bound at finite radius}
The tropical approximation replaces the oval by a polygon.
It is useful to know how accurately its area predicts the tension
at finite \(R\), including near the conifold. In the electric
coordinate \(a_R=m/R\) define the real primitive \(\mathscr W_R\)
by the following normalisation.
Primes on \(\mathscr W_R\) denote \(a_R\)-derivatives at fixed \(R\),
while those on \(m,A\) denote \(k\)-derivatives. Using \(\partial_{a_R}=R\partial_m\) in \eqref{eq:schlafli} and \eqref{eq:stringT} gives
\[
 \mathscr W_R(a_R)=\frac{\calF(Ra_R)}{8\pi^3R^3},\quad
 \mathscr W_R'=\mathcal T_{\rm eff},\quad
 \mathscr W_R''=\frac{H}{8\pi^3 R},\quad
 \mathscr W_R'''=\frac{\mathcal Y}{8\pi^3}.
\]
The primitive \(\mathscr W_R\) has mass dimension three. As
\(Ra_R\to\infty\), its third derivative tends to
\(2\alpha/(8\pi^3)\), in accord with the chamberwise cubic law
of five-dimensional geometric engineering~\cite{IMS}.
For \(Ra_R\ge m_c\), \eqref{eq:deficit} and
\eqref{eq:stringT} give the uniform estimate
\begin{equation}\label{eq:5bound}
 0<\frac{\alpha a_R^2}{8\pi^3}-\mathcal T_{\rm eff}
   =\frac{g(m)}{8\pi^3R^2}<\frac{D}{24\pi R^2}.
\end{equation}
At fixed \(a_R>0\), substituting \(t=d\,m=dRa_R\) in
\eqref{eq:F-flat-A} and \eqref{eq:P-flat-A} gives the
large-\(R\) correction to the quadratic tension,
\[
 8\pi^3R^2\mathcal T_{\rm eff}
       -\alpha R^2a_R^2+\frac{\pi^2D}{3}
   =\begin{cases}
        8 e^{-2Ra_R}+O(e^{-4Ra_R}),& F_0,\\
        9 e^{-3Ra_R}+O(e^{-6Ra_R}),& \PP^2 .
     \end{cases}
\]
In fact \(\mathcal T_{\rm eff}=a_R^2(A/m^2)/(8\pi^3)\).
At fixed \(a_R>0\), \cref{prop:flow} shows that the effective
tension increases strictly from zero at \(R=m_c/a_R\) to
\(\alpha a_R^2/(8\pi^3)\) as \(R\to\infty\).
The leading deficit \(D/(24\pi R^2)\) makes the upper bound
in \eqref{eq:5bound} sharp.
\clearpage
\chapter{Future directions}\label{chap:outlook}
\linespread{.98}\selectfont

\noindent\textit{The sixteen reflexive polygons.}
The first question is which boundary data suffice to reconstruct
the prepotential from a single facet. The sixteen reflexive
polygons give a finite collection of genus-one families on which
to test this question \cite{BHZ1,BHZ2}. We propose to fix the
boundary coefficients of each polynomial, follow the oval from
its first appearance and compare its action with a period in
the integral charge lattice. Repeating the calculation while
varying one boundary coefficient should isolate the contribution
from the unbounded components of the complement of the amoeba.
This would give a criterion for when subtraction at the node
suffices to define the volume.

\smallskip
\noindent\textit{Curves of genus zero and higher genus.}
For the resolved conifold there is no compact oval. A possible
replacement is a path between two punctures of the rational
mirror curve. One can truncate the ends of the path using the
same planes that regularise the crystal and compare its finite
action with the known mirror coordinate. In higher genus the hole
areas \(A_i\) are coordinates at fixed boundary~\cite{KO,Olarte}.
Write \(b_i\) for the intercept of the affine piece of slope \(\mathbf{s}_i\).
Under the same regularity and integrability hypotheses, the
comparison in \eqref{eq:fixed-slope} would give
\(\ddp(V-\pi^2 U)=\sum_i A_i\,\ddp b_i\), and hence a symmetric
matrix \((\partial A_i/\partial b_j)\) in intercept coordinates.
The next problem is to identify this matrix in an integral cycle
basis and analyse its limit as a single oval contracts.

\smallskip
\noindent\textit{Fano periods and compact geometry.}
Mutations of Laurent polynomials provide pairs of models with
the same classical period \cite{Coates}. Comparing their real
ovals would test how much information about the area is lost
when one retains only the constant terms of powers of the
polynomial. For a compact Calabi--Yau threefold a complementary
problem is to follow the integral cycles through a local limit.
The cycles that leave the local surface should identify the data
needed to fix the remaining period normalisations.

\smallskip
\noindent\textit{BPS counting and asymptotics.}
In a fixed stability chamber, the melting crystal encodes indices of BPS states of the framed
quiver~\cite{OYcrystal,ZahabiBPS}. We propose to extract the
large-charge asymptotics of these indices first at fixed D2 charge
and then with D2 and D0 charges growing together. The question is
which combinations of the facet height, oval area and volume
determine the dominant contribution to the coefficient integral.
Following this contribution across a wall of marginal stability
would distinguish the effect of the chamber from the variation
of the central charges.

\smallskip
\noindent\textit{Quantum periods.}
Quantising the logarithmic coordinates of the mirror curve
turns its equation into a difference equation~\cite{HW}.
For each pencil we would like to compute the first quantum
corrections to the two periods in the cycle basis fixed here.
The classical oval gives a reference for the quantum action.
Its contraction provides a test of whether the expansion at
fixed modulus remains uniform near the conifold.

\smallskip
\noindent\textit{Fluctuations and the strong Szeg\H{o} theorem.}
The limit shape determines the leading free energy. To isolate
the first finite-size correction, one can start with a crystal
slice admitting a Toeplitz determinant representation. For a
smooth positive symbol the strong Szeg\H{o} theorem~\cite{Simon}
expresses the constant term through the Fourier coefficients
of its logarithm. The next question is how this term changes
as a zero approaches the integration circle. Taking the
large-size and nodal limits together could determine the scale
at which an emerging facet is resolved above the fluctuations
of the surrounding liquid.
\par\medskip
\phantomsection\addcontentsline{toc}{part}{Acknowledgement}
\begingroup\small
\noindent\textbf{Acknowledgement.}
The author thanks Jiakang Bao and Yang-Hui He for their
earlier collaboration on the Mahler flow~\cite{BHZ1,BHZ2}.
The author was assisted by OpenAI's GPT models in ChatGPT to search
the literature, develop and check computations, write and edit the
manuscript, and write code for figures and numerical tests.
The ideas, results and conclusions are the author's own, and he
takes responsibility for the content of this paper.
\par\endgroup
\clearpage
\endgroup
\phantomsection
\addcontentsline{toc}{part}{Appendices}
\addtocontents{toc}{\protect\setcounter{tocdepth}{-1}}
\appendix

\chapter{Convergence and boundary terms}\label{app:boundary}

We verify the two analytic assumptions of
Section~\ref{sec:volumes} for the pencils in \eqref{eq:curves}.
Choose a primitive outward normal to an edge of $\Delta$, and choose
integral logarithmic coordinates $(R,s)$ with $R$ increasing along
the corresponding tentacle, the narrowing end of the amoeba attached to this edge.
Here \(R,s\) are longitudinal and transverse coordinates.
In Section~\ref{sec:quivers} \(R\) is the circle radius, and in
\(\sigma_k(\mathbf{s})\) the vector \(\mathbf{s}\) denotes the slope. Factoring out a monomial
leaves the leading edge polynomial $1+\xi$, where
$|\xi|=e^s$. The other exponents lie strictly below the supporting
edge, so their relative contributions are $O(e^{-\epsilon R})$
for some \(\epsilon>0\), uniformly for bounded \(s\) and
\(k\in[k_c,K]\) for each finite \(K\). The edge root is simple.
Solving for its modulus and applying the one-variable Jensen formula
shows that the transition from the two exterior affine pieces lies
in a transverse strip of width $O(e^{-\epsilon R})$.
Within that strip, $N-h_\Delta=O(e^{-\epsilon R})$.
Away from the strip the corresponding frozen affine piece is exact.

Implicit differentiation at the simple root gives
\(\partial_k N=O(e^{-\epsilon R})\) in the same strip,
uniformly on compact intervals of \(k>k_c\). The strip width
and \(N=O(1+R)\) give integrable tails for \(N\) on the liquid
and for \(N-h_\Delta,\partial_kN\) on the plane.

On a compact set of fields retain both angles before averaging.
Near \(P_{k_0}=0\), \(k_0>k_c\), smoothness makes
\(\zeta=P_{k_0}\) a local complex coordinate. The singular term
is \(\log|\zeta+k-k_0|\), whose real translation derivative
at zero shift is \(\Re(1/\zeta)\). Both are locally integrable
in two real dimensions. Continuity of translations in \(L^1\)
therefore gives continuous \(L^1\) differentiation, preserved by
angular averaging. At the node, continuity of Mahler measure
in the coefficients~\cite{BoydContinuity} on compact sets
and the same uniform tail estimate give the \(L^1\) limit.
For \(k>k_c\) the series \eqref{eq:CT} and the regular level sets
\eqref{eq:F-hole}--\eqref{eq:P-hole} give smooth \(m,A\).
At a fixed smooth fibre, a liquid point persists by transversality
of the conjugate preimages, and a complement point persists by
compactness of the angular torus. Only the boundary, of area zero,
is excluded. To see continuity of \(U\) down to \(k_c\), note that
\(h_\Delta\le N_k\le h_\Delta+\log(K+k_c)\) for \(k\in[k_c,K]\).
For each interior slope \(\mathbf{s}\), \(h_\Delta(x)-\mathbf{s}\cdot x\) is coercive,
so the supremum defining \(\sigma_k(\mathbf{s})\) is attained in a common
compact set. Local uniform convergence of \(N_k\) and the bound
\(-\log(K+k_c)\le\sigma_k\le0\) give the claim by dominated convergence.

Now use \(R\) as a cutoff radius. Take smooth cutoffs supported
in \(|x|<2R\) and equal to one on
$|x|<R$. The boundary terms in the dilation identity are supported
in the tentacle tails and tend to zero by the preceding estimates.
For \(\mathbf{s}\) on an edge of \(\Delta\), \(N\ge h_\Delta\)
gives \(\sigma(\mathbf{s})\le0\). Along the corresponding normal ray
\(\mathbf{s}\cdot x=h_\Delta(x)\) and \(N-h_\Delta\to0\), so
\(\sigma(\mathbf{s})=0\). Convexity and lower semicontinuity give
zero boundary trace. The boundary integral of \(\mathbf{s}\sigma\)
therefore vanishes as well.
\chapter{Mellin transforms, Meijer--G and endpoint residues}
\label{app:mellin}
The complex variable \(s\) is now a Mellin argument. The functions
\(Z_S(s)\) below are phase-space integrals, whereas \(Z_S(\gamma)\)
in Section~\ref{sec:physics} are central charges.
For \(Q=k-P_k\) as in \eqref{eq:CT} define
\[
 Z_{\rm cl}(s)=\int_{\R^2}Q(e^x,e^y)^{-s}\dd x\dd y,
 \qquad \Re s>0.
\]
Write \({\bf1}_{Q<k}\) for the indicator of the positive sublevel
set in \eqref{eq:F-hole} or \eqref{eq:P-hole}. Its area is
\(A(k)=\int_{\R^2}{\bf1}_{Q<k}\ddp^2x\). For \(Q>0\),
\(\int_Q^\infty k^{-s-1}\,\ddp k=Q^{-s}/s\). Integration over
the field plane therefore gives \(Z_{\rm cl}(s)/s\) as the
transform of \(A\) in this convention. Inverting on the upward
vertical line \(\Re s=\epsilon\), with \(\epsilon>0\), gives
\begin{equation}\label{eq:MBarea}
 A(k)=\frac1{2\pi i}\int_{\Re s=\epsilon>0}
                       \frac{k^s}{s}Z_{\rm cl}(s)\dd s.
\end{equation}

For \(F_0\), set \(u=(x+y)/2,v=(x-y)/2\).
Then \(Q=4\cosh u\cosh v\) and
\(\dd x\dd y=2\dd u\dd v\).
The substitution \(t=\tanh u\) gives \(\int_{\R}(\cosh u)^{-s}\ddp u=\sqrt{\pi}\,\Gamma(s/2)/\Gamma((1+s)/2)\). Applying this to both variables and using gamma duplication gives
\[
 Z_{\Fz}(s)=\frac{\Gamma(s/2)^4}{2\Gamma(s)^2}.
\]
For \(\PP^2\), introduce a positive Laplace variable \(t\)
through \(\Gamma(s)Q^{-s}=\int_0^\infty t^{s-1}e^{-tQ}\,\ddp t\)
and set
\(a=t e^x,\ b=t e^y,\ c=t e^{-x-y}\).
Since \(t^3=abc\), the logarithmic Jacobian
has absolute determinant \(3\). The three
independent gamma integrals give
\[
 Z_{\PP^2}(s)=\frac{\Gamma(s/3)^3}{3\Gamma(s)}.
\]
Return to the constants \(a,c,C\) of Table~\ref{tab:parameters}.
In \(s=d\,v\), \(v\) is a rescaled Mellin variable, distinct
from \(k^{-d}\). With \(B=k\partial_kA\), integration by parts
and \(z=(k_c/k)^d\) give
\(\int_0^1z^{v-1}B(z)\dd z=d\,c^v Z_{\rm cl}(d\,v)\).
By gamma multiplication this is
\(C\Gamma(v)^2/[\Gamma(v+a)\Gamma(v+1-a)]\). Thus \eqref{eq:MBarea} becomes
\[
 A=\frac Cd\frac1{2\pi i}\int_{\Re v>0}
 z^{-v}\frac{\Gamma(v)^3}
 {\Gamma(1+v)\Gamma(a+v)\Gamma(1-a+v)}\dd v .
\]
This is exactly \eqref{eq:A-Meijer}.
The area vanishes for \(k\) below the minimum of
\(Q\). The branch on \(0<z<1\) is positive
and tends to zero at \(z=1\).

To read off the finite contribution, expand
\(\log\Gamma(1+t)=-\gamma_{\rm E}t+
 \sum_{n\ge2}(-1)^n\zeta(n)t^n/n\) at \(t=0\)~\cite[Eq.~5.7.3]{DLMF}, where
\(\gamma_{\rm E}\) is Euler's constant. The linear terms cancel
in each gamma ratio. Exponentiating gives
\[
 Z_{\Fz}(s)=\frac8{s^2}-\frac{2\pi^2}{3}+O(s),
 \qquad
 Z_{\PP^2}(s)=\frac9{s^2}-\frac{\pi^2}{2}+O(s).
\]
Thus the residue of \(k^s Z_{\rm cl}(s)/s\) at zero is
\(\alpha L^2-\pi^2D/3\), with no linear term in \(L\).
The remaining poles are at negative multiples of \(d\).
Moving the contour past the first of them gives an
\(O(Lk^{-d})\) correction. On a fixed vertical line away
from poles, Stirling's formula gives
\(Z_{\rm cl}(s)/s=O(|s|^{-2})\), justifying the shift.
This fixes the constant in \eqref{eq:coefA}.
\chapter{Critical volumes and a direct volume check}
\label{app:critical}
\paragraph{Honeycomb.}
Write \(U_H,V_H\) for the slope integral and absolute volume
of \(1+Z+W\), and \(V_D\) for the absolute domino volume.
As in Section~\ref{sec:critical-tension}, the subscripts \(H,D\) label the models.
On the triangle \(p,q\ge0,\ p+q\le1\), the three terms in
\(-\sigma_H\) from Section~\ref{sec:critical-tension}
have equal integrals by symmetry.
The Fourier expansion
\(\Lambda(\theta)=\frac12\sum_{n\geq1}\sin(2n\theta)/n^2\)
gives
\begin{align*}
 U_H&=\frac3\pi\int_0^1(1-p)\Lambda(\pi p)\dd p\\
 &=\frac3{2\pi}\sum_{n\geq1}\frac1{n^2}
                 \int_0^1(1-p)\sin(2\pi np)\dd p
 =\frac{3\zeta(3)}{4\pi^2}.
\end{align*}
There is no gas component for this primitive
genus-zero model, so the same dilation proof as
in \cref{thm:three} gives
\[
 V_H=\frac{\pi^2}{3}U_H=\frac{\zeta(3)}4.
\]
\paragraph{Domino.}
For \(P_D=1+Z+W-ZW\) let \(\langle\cdot\rangle_\theta\) denote the uniform angular average and put
\[
 a(x,\theta)=\log|1+e^{x+i\theta}|,\qquad
 b(x,\theta)=\log|1-e^{x+i\theta}|.
\]
Jensen's formula gives
\[
 N_D(x,y)=\left\langle\max\{a,y+b\}\right\rangle_\theta .
\]
The frozen reference is
\(h_D(x,y)=\max(0,x)+\max(0,y)\), and
\(\langle a\rangle=\langle b\rangle=\max(0,x)\).
Integrate first over \(-R\le y\le R\). The terms linear in \(R\)
cancel after averaging.
The remaining integrand is
\(\tfrac12[(a-b)^2-(|a-b|-R)_+^2]\).
Monotone convergence as \(R\to\infty\) gives
\[
 \int_\R(N_D-h_D)\dd y
          =\frac12\langle(a-b)^2\rangle_\theta.
\]
For \(x<0\),
\[
 a-b=2\sum_{\substack{n\geq1\\n\ {\rm odd}}}
                     \frac{e^{nx}}{n}\cos n\theta .
\]
For \(x>0\) replace \(x\) by \(-x\). Orthogonality
and integration in \(x\) now give
\begin{equation}\label{eq:VDproof}
 V_D=\sum_{\substack{n\ge1\\n\ {\rm odd}}}\frac1{n^3}
     =\frac78\zeta(3).
\end{equation}
The positive terms justify the final interchange
by monotone convergence.

\paragraph{An independent integral for the volume.}
At fixed \(x\) take the larger logarithmic root modulus \(l(\theta)\)
of Section~\ref{sec:endpoint}. The threshold \(H_x\) below depends on
the field \(x\), whereas \(H=B/M\) depends on \(k\). For the square set
\((y_0,H_x)=(0,|x|)\), and for the triangle put
\((y_0,H_x)=(-x/2,\max(3x/2,0))\).
The Jensen integrand and the support function are respectively
\[
 y_0+\max\{|y-y_0|,l(\theta)-y_0\},\qquad
 y_0+\max\{|y-y_0|,H_x\}.
\]
The root product gives \(l(\theta)\ge y_0\), and \(H_x\ge0\) by definition. At fixed
\(x\) both are bounded uniformly in \(\theta\), so the two
maxima agree for sufficiently large \(|y|\). Since
\(\int_{\R}(a-|v|)_+\,\ddp v=a^2\) for \(a\ge0\), integration
in \(y\) before angular averaging gives
\[
 V_{\rm abs}(k)=\int_{\R}\left[
 \frac1\pi\int_0^\pi(l(\theta)-y_0)^2\,\ddp\theta-H_x^2
 \right]\ddp x .
\]
The outer integral converges by Appendix~\ref{app:boundary}.
This checks the volumes directly from the roots, independently
of the period identity \eqref{eq:schlafli}.
\clearpage
\chapter{Notation}\label{sec:notation}
A subscript \(c\) denotes a conifold value, with \(V_c=V_{\rm abs}(k_c)\)
and \(V(k_c)=0\). The cycle labels A and B refer to \(\gamma_e,\gamma_o\).
In particular, the area \(A\) is the vanishing B-period and \(B=kA'\)
is its derivative with respect to \(\log k\).
\par\medskip
\begingroup
\setlength{\tabcolsep}{3pt}
\renewcommand{\arraystretch}{1.27}
\small
\noindent\begin{tabularx}{\linewidth}{@{}p{.235\linewidth}X@{}}
\toprule
\textbf{Fields and slopes}&\textbf{Convention}\\
\midrule
\(S,\ X,\ \Sigma_k\)& Compact surface, total space of \(K_S\), curve \(P_k=0\).\\
\(Z,W\) or \(z,w\)& Multiplicative curve coordinates in \eqref{eq:curves}.\\
\(x,y,\ \theta,\phi\)& Fields and angles, \(Z=e^{x+i\theta}, W=e^{y+i\phi}\).\\
\(N_k,\ \mathbf{s},\ \sigma_k\)& Pressure, slope \(\nabla N_k\), tension \(N_k^*\) in \eqref{eq:pressure}.\\
\(\Delta,\ \Delta^\circ\)& Newton polygon and its polar, of areas \(D,\alpha\).\\
\(\calA_k,\ \calH_k\)& Amoeba and bounded hole, of areas \(\pi^2D,A\).\\
\(\MA_\sigma\)& Measure of supporting fields, with atom \(A\,\delta_0\).\\
\bottomrule
\end{tabularx}
\par\medskip
\noindent\begin{tabularx}{\linewidth}{@{}p{.235\linewidth}X@{}}
\toprule
\textbf{Periods and flow}&\textbf{Convention}\\
\midrule
\(a,\ c,\ C\)& Gauss parameter, \(c=k_c^d\) and \(C=\lim_{k\downarrow k_c}B(k)\) in Table~\ref{tab:parameters}.\\
\(L,\ D_k,\ v,\ z,\ u\)& \(L=\log k,\ D_k=\partial_L,\ v=k^{-d},\ z=k_c^d v,\ u=1-z\).\\
\(\eta(z,w)\)& Real regulator form in \eqref{eq:regform}, integrated on \(\gamma_e\) in \eqref{eq:regmahler}.\\
\(m,\ A\)& Facet height and projected area in \eqref{eq:introperiod}.\\
\(\lambda,\ \omega_k\)& \(\log w\,\ddp\log z\) and its holomorphic variation \(\omega_k=\partial_k\lambda|_z\) in \eqref{eq:holomorphic-period}.\\
\(\mathbf K(p)\)& Complete elliptic integral of the first kind, parameter \(p\) (Section~\ref{sec:oval-boundary}).\\
\(t,\ t_D,\ q\)& \(t=d\,m,\ t_D=A/d,\ q=e^{-t}\), with \(d=2,3\).\\
\(M,\ B,\ H,\ \mathcal Y\)& \(M=D_km,\ B=D_kA,\ H=B/M,\ \mathcal Y=\partial_m H\), see \eqref{eq:yukawa}.\\
\(V_{\rm abs},\ V,\ U\)& \(V_{\rm abs}=\int (N_k-h_\Delta)\,\ddp^2x,\ V=V_{\rm abs}-V_c,\ U=-\int_\Delta\sigma_k\,\ddp^2\mathbf{s}\).\\
\(\calF,\ \Psi\)& Prepotential \(mA-2V\) and Euler component \(mA-4V\).\\
\(g,\ E_{\rm exc}\)& Area deficit \(\alpha m^2-A\) and excess \(V_{\rm abs}-\alpha m^3/3\).\\
\(K,\ s,\ \xi\)& Ising coupling, \(s=\sinh(2K)\), signed root \(\xi=\tanh(\log s)\).\\
\(T,\ T_D,\ Z_\gamma\)& Compact periods and central charge in \eqref{eq:physicalT}--\eqref{eq:ZP}.\\
\(\tau_E,\ \widehat\tau\)& Primitive period ratio and modular parameter, \(\tau_E=\nu\widehat\tau\).\\
\(q_\tau,\ \ell\)& Modular nome \(q_\tau=e^{2\pi i\widehat\tau}\) and \(\ell=-\log q_\tau=H/\nu\).\\
\(k_{\rm CM}\)& Value \(2^{1/d}k_c\) at the Fricke fixed point \(z=u=1/2\).\\
\(u_{\rm SW},\ \tau_{\rm SW}\)& Coulomb modulus \(k^2/8-1\) and coupling \(\tau_E/2\) for diagonal \(F_0\) (Section~\ref{sec:ellipticcurves}).\\
\(a_R,\ a_{D,R}\)& Circle periods \(m/R,\ iA/(2\pi R)\) in Section~\ref{sec:quivers}, with \(\partial_{a_R}a_{D,R}=\tau_E\).\\
\(R,\ \mathcal T_{\rm eff}\)& Circle radius and effective tension \(A/(8\pi^3R^2)\).\\
\bottomrule
\end{tabularx}
\par\medskip
\noindent\textbf{Differentiation and charge conventions.}
Primes on \(m,A\) denote derivatives with respect to \(k\).
For \(H=A'/m'\), the following ratios refer to the indicated bases.
\par\smallskip
\noindent\begin{tabularx}{\linewidth}{@{}Xp{.157\linewidth}p{.158\linewidth}p{.193\linewidth}@{}}
\toprule
\textbf{Frame} & \textbf{Electric} & \textbf{Magnetic} & \textbf{Derivative ratio}\\
\midrule
Real flat coordinates & \(t=d\,m\) & \(t_D=A/d\) & \(H/d^2\)\\
Primitive circle periods & \(a_R\) & \(a_{D,R}\) & \(\tau_E=iH/(2\pi)\)\\
Compact charges & \(T\) & \(T_D\) & \(\widehat\tau=\tau_E/\nu\)\\
Pure \(SU(2)\) in four dimensions & \(a\) & \(a_D\) & \(\tau_{\rm SW}=\tau_E/2\)\\
\bottomrule
\end{tabularx}
\par\smallskip
\noindent The last row applies only to the square. There
\(\partial_{u_{\rm SW}}a=2m'\) and
\(\partial_{u_{\rm SW}}a_D=iA'/(2\pi)\).
The parameters \((d,\nu)\) are \((2,4)\) for \(F_0\)
and \((3,3)\) for \(\PP^2\).
\endgroup
\clearpage

\FloatBarrier

\end{document}